\documentclass[12pt]{article}
\usepackage[T1]{fontenc}
\usepackage{lmodern}

\usepackage{sectsty}
\allsectionsfont{\textsf}
\sectionfont{\centering\sffamily}
\subsectionfont{\centering\sffamily}
\subsubsectionfont{\centering\sffamily}

\usepackage{etoolbox}
\usepackage{mathptmx}
\patchcmd{\abstract}{\sfshape\abstractname}{{\sf \abstractname}}{}{}

\usepackage{amssymb}
\usepackage{bm}
\usepackage[cmex10]{amsmath}
\usepackage{empheq}
\usepackage{amsthm}
\usepackage{mathtools}
\usepackage[longnamesfirst]{natbib}
\usepackage{xcolor}
\usepackage[%
 setpagesize=false,%
 bookmarks=true,%
 bookmarksdepth=tocdepth,%
 bookmarksnumbered=true,%
 colorlinks=true,
 citecolor=black,
 urlcolor=blue,
 linkcolor=blue,%
 pagebackref=true, %
 backref=page,
 pdftitle={},%
 pdfsubject={},%
 pdfauthor={},%
 pdfkeywords={}%
]{hyperref}
\usepackage{hypernat}
\usepackage[margin= 1in]{geometry}
\usepackage{latexsym}
\usepackage[hiresbb]{graphicx}
\usepackage[utf8]{inputenc}
\usepackage{booktabs}
\usepackage{array}
\usepackage{tikz}
\usetikzlibrary{arrows.meta,positioning}
\usepackage{pgfplots}
\pgfplotsset{compat=1.18}
\usepgfplotslibrary{groupplots}
\usepackage{multirow}
\def\qed{\hfill $\Box$}
\theoremstyle{plain}

\theoremstyle{plain}
\newtheorem{proposition}{Proposition}[section]
\theoremstyle{plain}
\newtheorem{lemma}{Lemma}[section]
\theoremstyle{plain}

\theoremstyle{plain}

\theoremstyle{plain}
\newtheorem{corollary}{Corollary}[section]
\theoremstyle{definition}
\newtheorem{remark}{Remark}[section]
\theoremstyle{definition}
\newtheorem{definition}{Definition}[section]
\theoremstyle{definition}
\newtheorem{assumption}{Assumption}[section]
\theoremstyle{definition}

\theoremstyle{definition}
\newtheorem{example}{Example}[section]
\theoremstyle{plain}

\renewcommand*{\backref}[1]{}
\renewcommand*{\backrefalt}[4]{[%
    \ifcase #1 Not cited.%
          \or Cited on p.~#2.%
          \else Cited on pp. #2.%
    \fi%
    ]}
\newif\ifarxiv
\arxivtrue
\ifarxiv\else\renewcommand*{\backrefalt}[4]{}\fi

\newcommand{\1}{\mbox{1}\hspace{-0.25em}\mbox{l}}

\begin{document}
\title{\textsf{Whose Threshold? Ambiguity Aversion, Medical Testing, and Preventive Care under Health Insurance}\thanks{First Draft: February 13, 2023. A previous version of this paper was circulated under the title ``Market Participation and Information Structures under Ambiguity.'' The code that reproduces the numbers and figures of the running example, and the data of Figure~\ref{fig:intro}(a), are available as ancillary files of the arXiv version of this paper. We thank Niklas Ha\"{u}sle, Jialing Lin, and Richard Peter, as well as audiences at APRIA 2023 and ARIA 2023, for their helpful comments and suggestions. This work was supported by JSPS KAKENHI Grant Numbers JP21K01393 (Fujii) and JP20K13457 (Hashidate), and a grant-in-aid from the Zengin Foundation for Studies on Economics and Finance (Hashidate). We declare that we have no known competing financial interests or personal relationships that could have appeared to influence the work reported in this paper. All remaining errors are ours.}}
\author{\textsc{Yoichiro Fujii}\thanks{Affiliation: School of Commerce, Meiji University; Address: 1-1 Kanda-Surugadai, Chiyoda-ku, Tokyo, 101-8301, Japan; Email: \texttt{fujii@meiji.ac.jp}}
\and \textsc{Yosuke Hashidate}\thanks{Affiliation: Faculty of Economics, Sophia University; Address: 7-1, Kioi-cho, Chiyoda-ku, Tokyo 102-8554, Japan; Email: \texttt{hashidate@sophia.ac.jp}}}
\date{Current Draft: \today} 
\maketitle

\begin{abstract}
Clinicians evaluate diagnostic and predictive tests through a treatment threshold: a patient should be treated when the probability that treatment works exceeds it. We ask how this approach changes when patients are averse to ambiguity about how well a treatment works. In our model, a test tells the patient which model of efficacy is correct. We show that ambiguity enters the evaluation of a test only through an ambiguity-adjusted treatment threshold: the value of testing is governed by the net benefit of the test, as used in decision curve analysis, evaluated at that threshold. Ambiguity-averse patients therefore need stricter positivity cutoffs and prefer more specific tests. With binary outcomes, patients who share beliefs disagree about tests only because their ambiguity attitudes differ. A positive result at a common cutoff moves only the patients whose thresholds lie below the probability of efficacy it conveys, so a lenient cutoff leaves the most ambiguity-averse patients with no value from testing. Reporting the score restores this value, whereas lowering copayments, as insurers may do, raises follow-up without letting each patient act at her own threshold. Low follow-up after screening can thus be an optimal response of ambiguity-averse patients to a lenient common cutoff.
\end{abstract}

\section{Introduction}
\label{introduction}

Medical decision making evaluates diagnostic and predictive tests by a normative criterion built on a single number, the treatment threshold: the probability of efficacy above which treatment is worthwhile. A patient should be treated when the probability that treatment works exceeds a threshold that balances the benefit of treating a patient who needs it against the harm of treating one who does not \citep{PK_1975,PK_1980,DHMEG_2019}. For a test that reports a continuous score, the optimal positivity cutoff is the point on the receiver operating characteristic (ROC) curve at which the post-test probability equals this threshold \citep{M_1978}, and decision curve analysis compares tests by their net benefit, the rate of true positives minus the rate of false positives weighted by the odds of the threshold \citep{VE_2006}. Under expected utility the threshold depends only on the benefits and harms of treatment, so patients who share beliefs about a binary outcome, such as recovery or survival, agree on which test and which cutoff are best.

Much of the uncertainty in medicine, however, concerns how well a treatment works, and we do not know whether these threshold criteria remain valid for patients who are averse to this ambiguity, or how a test whose result is reported as positive or negative at a common cutoff serves patients who differ in their attitude toward it. Evidence on the effectiveness of new therapies, preventive programs, and predictive biomarkers often comes from competing studies rather than from a single agreed probability. Aversion to ambiguity about medical tests and treatments varies across people \citep{HRMK_2009}, and experiments find ambiguity aversion for health losses, though not for pure health gains \citep{ABL_2018}.

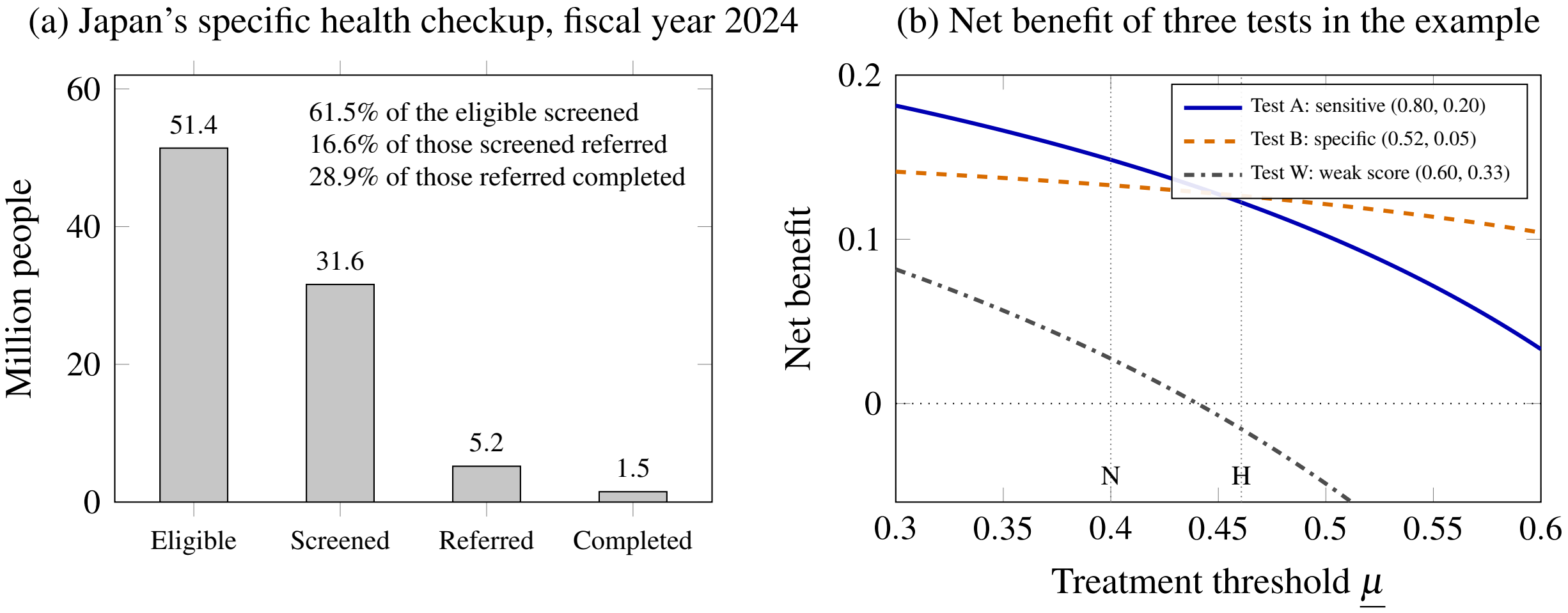
\begin{figure}[htbp]
\centering
\begin{tikzpicture}
\begin{groupplot}[group style={group size=2 by 1, horizontal sep=1.9cm}, height=6cm, label style={font=\small}, tick label style={font=\footnotesize}, title style={font=\small}]
\nextgroupplot[title={(a) Japan's specific health checkup, fiscal year 2024}, width=0.47\textwidth, ybar, bar width=0.7cm, ymin=0, ymax=62, ylabel={Million people}, symbolic x coords={Eligible,Screened,Referred,Completed}, xtick=data, x tick label style={font=\scriptsize}, nodes near coords, nodes near coords style={font=\scriptsize}, enlarge x limits=0.18]
\addplot[fill=gray!45] coordinates {(Eligible,51.4) (Screened,31.6) (Referred,5.2) (Completed,1.5)};
\node[font=\scriptsize, align=left, anchor=north east] at (rel axis cs:0.98,0.97) {61.5\% of the eligible screened\\16.6\% of those screened referred\\28.9\% of those referred completed};
\nextgroupplot[title={(b) Net benefit of three tests in the example}, width=0.5\textwidth, xmin=0.3, xmax=0.6, ymin=-0.06, ymax=0.2, xtick={0.3,0.35,0.4,0.45,0.5,0.55,0.6}, xticklabel style={/pgf/number format/fixed, /pgf/number format/precision=2}, xlabel={Treatment threshold $\underline\mu$}, ylabel={Net benefit}, legend style={font=\tiny, at={(0.98,0.98)}, anchor=north east, fill=white, fill opacity=0.9, text opacity=1}, legend cell align=left, scaled y ticks=false, yticklabel style={/pgf/number format/fixed, /pgf/number format/precision=2}]
\addplot[black, dotted, forget plot, domain=0.3:0.6, samples=2] {0};
\addplot[blue!70!black, very thick, domain=0.3:0.6, samples=80] {0.2407 - 0.1384*x/(1-x)}; \addlegendentry{Test A: sensitive (0.80, 0.20)}
\addplot[orange!85!black, very thick, dashed, domain=0.3:0.6, samples=80] {0.1560 - 0.0346*x/(1-x)}; \addlegendentry{Test B: specific (0.52, 0.05)}
\addplot[gray!60!black, very thick, dashdotted, domain=0.3:0.6, samples=80] {0.1796 - 0.2284*x/(1-x)}; \addlegendentry{Test W: weak score (0.60, 0.33)}
\addplot[gray, densely dotted, forget plot] coordinates {(0.4000,-0.06) (0.4000,0.2)};
\node[font=\scriptsize, anchor=south] at (axis cs:0.4000,-0.058) {N};
\addplot[gray, densely dotted, forget plot] coordinates {(0.4607,-0.06) (0.4607,0.2)};
\node[font=\scriptsize, anchor=south] at (axis cs:0.4607,-0.058) {H};
\end{groupplot}
\end{tikzpicture}
\caption{Screening in Japan and the Net Benefit of Three Tests}
\label{fig:intro}
\begin{minipage}{\textwidth}
\vspace{0.2cm}
\footnotesize \textit{Notes:} Panel (a): adults eligible for the specific health checkup, examinees, examinees referred to specific health guidance, and those who completed it, fiscal year 2024 \citep{MHLW_2024}. Panel (b): net benefit $p\,a - (1-p)\,b\,\underline\mu/(1-\underline\mu)$ of the three tests of the running example (Example~\ref{ex:running}) against the treatment threshold $\underline\mu$; the vertical lines mark the thresholds of patients N (0.40) and H (0.46). By Proposition~\ref{prop:reduction}, a patient's utility gain from a test is proportional to its net benefit at her threshold when that net benefit is positive, and zero otherwise.
\end{minipage}
\end{figure}

Japan's national health checkup program shows why the question matters for policy. Insured adults aged 40 to 74 are eligible for an annual checkup, and those whose biomarkers exceed fixed thresholds are referred to specific health guidance; in fiscal year 2024, 61.5 percent of eligible adults were screened, and only 28.9 percent of those referred completed the guidance (Figure~\ref{fig:intro}(a); \citealp{MHLW_2024}). \citet{INCE_2021} show that the value of these health signals depends on where the warning thresholds are set and on targeting the individuals most likely to benefit, and \citet{FIIT_2020} find that the guidance improved obesity only slightly and was not associated with changes in blood pressure, HbA1c, or LDL cholesterol, so that the efficacy of the follow-up intervention is itself uncertain. The checkup combines two sources of ambiguity, one about a person's risk and one about the efficacy of the intervention that a positive result triggers; this paper isolates the second. The same structure arises in any screening program that reports a positive or negative result at a common cutoff and refers patients with a positive result to an intervention whose efficacy is uncertain.

The difficulty is that existing models of ambiguity in medical decisions ask whether to treat \citep{BBE_2013}, when to test before treating \citep{SF_2022}, or whether to take a test \citep{HPR_2014,FS_2024}, and in models of test take-up a costless test can be worth less than nothing because ambiguity attitudes also apply to the uncertainty that the test result creates. When the value of a test can be negative for this reason, the design of the test cannot be separated from aversion to the test itself. The clue is that if a test informs the patient only about which efficacy model is correct, and ambiguity attitudes apply to the efficacy models rather than to the test result, then testing is never harmful, and the patient's problem becomes a threshold problem on the space of efficacy models.

In this paper, we show that ambiguity about efficacy enters the evaluation of medical tests only through an ambiguity-adjusted treatment threshold, and that when health outcomes are binary, patients who share beliefs differ in this threshold only through their ambiguity attitudes. The value of testing to an ambiguity-averse patient is governed by the net benefit of decision curve analysis evaluated at her ambiguity-adjusted threshold, so the classical criteria carry over once the threshold is raised. Ambiguity-averse patients therefore need stricter positivity cutoffs and prefer more specific tests, and because risk attitudes drop out when outcomes are binary, disagreement about tests among patients who share beliefs is a signature of ambiguity attitudes. A screening program that reports results at a common cutoff cannot serve all patients at once: a positive result moves exactly the patients whose thresholds lie at or below the post-test probability it conveys, so a lenient cutoff moves only the least ambiguity-averse and leaves the others with no value from testing, and even the best common cutoff is a compromise among the patients' own cutoffs. Reporting the score instead restores the value of testing for every patient. Figure~\ref{fig:intro}(b) illustrates these results with three tests of a single example. Tests should therefore be evaluated over a range of threshold probabilities that includes ambiguity-adjusted ones, and low follow-up after a positive result can be the optimal response of ambiguity-averse patients to a lenient common cutoff rather than a sign of information avoidance. Section~\ref{sec:insurance} reads the common cutoff as an insurer's referral cutoff: lowering copayments raises follow-up but, in the running example, shifts all patients' thresholds almost in parallel, so the value of screening to ambiguity-averse patients depends on how results are reported rather than on what follow-up costs.

This paper makes three contributions. First, it shows that the threshold criteria of medical decision making survive ambiguity about efficacy: the value of a test is governed by its net benefit at an ambiguity-adjusted threshold (Proposition~\ref{prop:reduction}), and this single threshold determines the optimal cutoff (Proposition~\ref{prop:cutoff}), the ranking of tests (Proposition~\ref{prop:test_ranking}), and which small changes in a test raise its value (Appendix~\ref{app:improvements}). Unlike \citet{SF_2022}, whose test is informative about the patient's outcome given the efficacy model, our test is informative only about which model is correct, which keeps testing weakly valuable and makes decision curves usable at the adjusted threshold. Second, it identifies what is specific to ambiguity: more ambiguity-averse patients prefer more specific tests (Proposition~\ref{prop:test_ranking}), and with binary outcomes, risk attitudes affect neither the threshold, nor the cutoff, nor the ranking of tests, so differences among patients who share beliefs come only from ambiguity attitudes (Proposition~\ref{prop:risk_drops_out}). Third, it measures what a common cutoff costs when ambiguity attitudes differ: a positive result moves only the patients whose thresholds lie below the post-test probability it conveys (Corollary~\ref{cor:who_follows}), so a lenient cutoff leaves the most ambiguity-averse with nothing; even the best common cutoff is a compromise among the patients' own cutoffs (Proposition~\ref{prop:uniform_cutoff}); and reporting the score restores the value of testing for every patient (Corollary~\ref{cor:report_score}). This gives an alternative to information avoidance as an explanation of low follow-up after a positive result.

\subsection{Related Literature}
\label{literature}

The paper connects the threshold-based evaluation of medical tests with the economics of ambiguity in medical decisions. \citet{PK_1975,PK_1980} introduced the treatment and testing thresholds, \citet{M_1978} the optimal operating point of the ROC curve, and \citet{VE_2006} decision curve analysis, which evaluates a test by its net benefit over a range of threshold probabilities that reflect patients' preferences; all three are derived under expected utility. Our reduction shows that ambiguity aversion is one reason why the relevant thresholds differ across patients who share the same evidence. \citet{BBE_2013} use the smooth ambiguity model to show that ambiguity aversion raises the propensity to treat when the diagnosis is ambiguous and lowers it when the effectiveness of treatment is ambiguous; our treatment threshold restates the second case. \citet{SF_2022} use the same model to derive the thresholds at which a patient tests before treating; under therapeutic ambiguity their test is informative about the patient's outcome given the efficacy model, whereas our test is informative only about which efficacy model is correct. \citet{FO_2019} study the willingness to pay for health improvement when the risk of comorbidity is ambiguous. \citet{HPR_2014} explain low take-up of genetic tests by ambiguity aversion, and \citet{FS_2024} show that ambiguity aversion can raise the demand for genetic tests at low priors and that it produces information avoidance when it applies only after the information arrives. \citet{CP_2021} show that ambiguity about a vaccine's efficacy or side effects lowers vaccination, whereas ambiguity about the disease can raise or lower it, a distinction that mirrors our focus on ambiguity about efficacy. \citet{OSD_2013} document limited testing for Huntington disease and explain it by optimal expectations. \citet{M_2013} studies testing and treatment when the clinician has partial knowledge of the patient's health status and treatment response, using alternative decision criteria, and \citet{M_2018} compares decentralized clinical decisions with care that adheres to clinical practice guidelines; our comparison of a common cutoff with reporting the score asks a related question for patients who differ in ambiguity attitudes. These papers study whether to test or treat; we keep testing weakly valuable and ask how a test should be evaluated, where its cutoff should be, and how its result should be reported.

Our analysis builds on the smooth ambiguity model of \citet{KMM_2005}, which separates ambiguity attitudes from beliefs over models, and on experimental evidence that ambiguity attitudes are heterogeneous and, on average, about as strong as risk attitudes \citep{CKM_2018}. A large literature studies the value of information in risk and ambiguity settings \citep{S_2010, LZ_2016, N_2018}; under expected utility, the value of information need not be monotone in risk aversion \citep{H_1981}. Work on updating under ambiguity typically revises first-order beliefs or relaxes Bayesian updating \citep{HK_2009,GM_2016}; we restrict updating to second-order beliefs, which isolates the role of ambiguity attitudes and keeps the model consistent with Blackwell's ordering \citep{B_1951,B_1953,dO_2018,LZ_2020}. In finance, ambiguity has been used to explain limited stock market participation \citep{CWZ_2005}, and \citet{EO_2009} argue that disclosure can reduce participation when it makes investors aware of bad outcomes they had not considered; our results on common cutoffs give a similar warning for screening within a single Bayesian model. Finally, the paper builds on our companion work. \citet{FH_2026a} characterize for which decision makers information has positive value: in a two-action problem, the value of information is strictly positive exactly when risk aversion, or ambiguity aversion under multiplier preferences, lies between the switching thresholds of the most and the least favorable posteriors. Corollary~\ref{cor:who_follows} is the counterpart of this interval for medical tests with a genuine second-order belief over efficacy models, a case that \citet{FH_2026a} leave open, and here we study how such tests should be evaluated, where their cutoffs should be, and how their results should be reported. \citet{FH_2026b} show that when beliefs are updated by the smooth rule of \citet{HK_2009}, the order in which information arrives changes beliefs and choices.

The rest of the paper is organized as follows. Section~\ref{sec:model} presents the example and the model, and Section~\ref{sec:threshold} derives the ambiguity-adjusted treatment threshold. Section~\ref{sec:value} shows that testing is never harmful and that the value of a test is governed by its net benefit at this threshold. Section~\ref{sec:cutoff} derives the optimal positivity cutoff and compares tests. Section~\ref{sec:flags} shows that with binary outcomes only ambiguity attitudes separate patients who share beliefs, and studies who acts on a positive result at a common cutoff and what such a cutoff costs. Section~\ref{sec:discussion} discusses the assumptions, the implications for health insurance and preventive care, and the closest literature, and Section~\ref{sec:conclusion} concludes. Appendix~\ref{app:proofs} contains the proofs, Appendix~\ref{app:improvements} the marginal effects of changes in a test, Appendix~\ref{app:robustness} their robustness to general tests, Appendix~\ref{app:blackwell} the consistency with Blackwell's ordering, and Appendix~\ref{app:calibration} the sensitivity of the running example to ambiguity aversion.

\section{Model}
\label{sec:model}

A patient chooses between a treatment whose efficacy is uncertain and no treatment, whose health consequences are known. We use the smooth ambiguity model of \citet{KMM_2005} and add a test that informs the patient about which model of efficacy is correct.\footnote{For a more recent axiomatic approach to the smooth ambiguity model, see \citet{DP_2022}.} Throughout, ``treatment'' stands for any intervention whose benefit is uncertain: a therapy, a vaccine, or the follow-up care triggered by a screening result.

\subsection{An Example}
\label{sec:example}

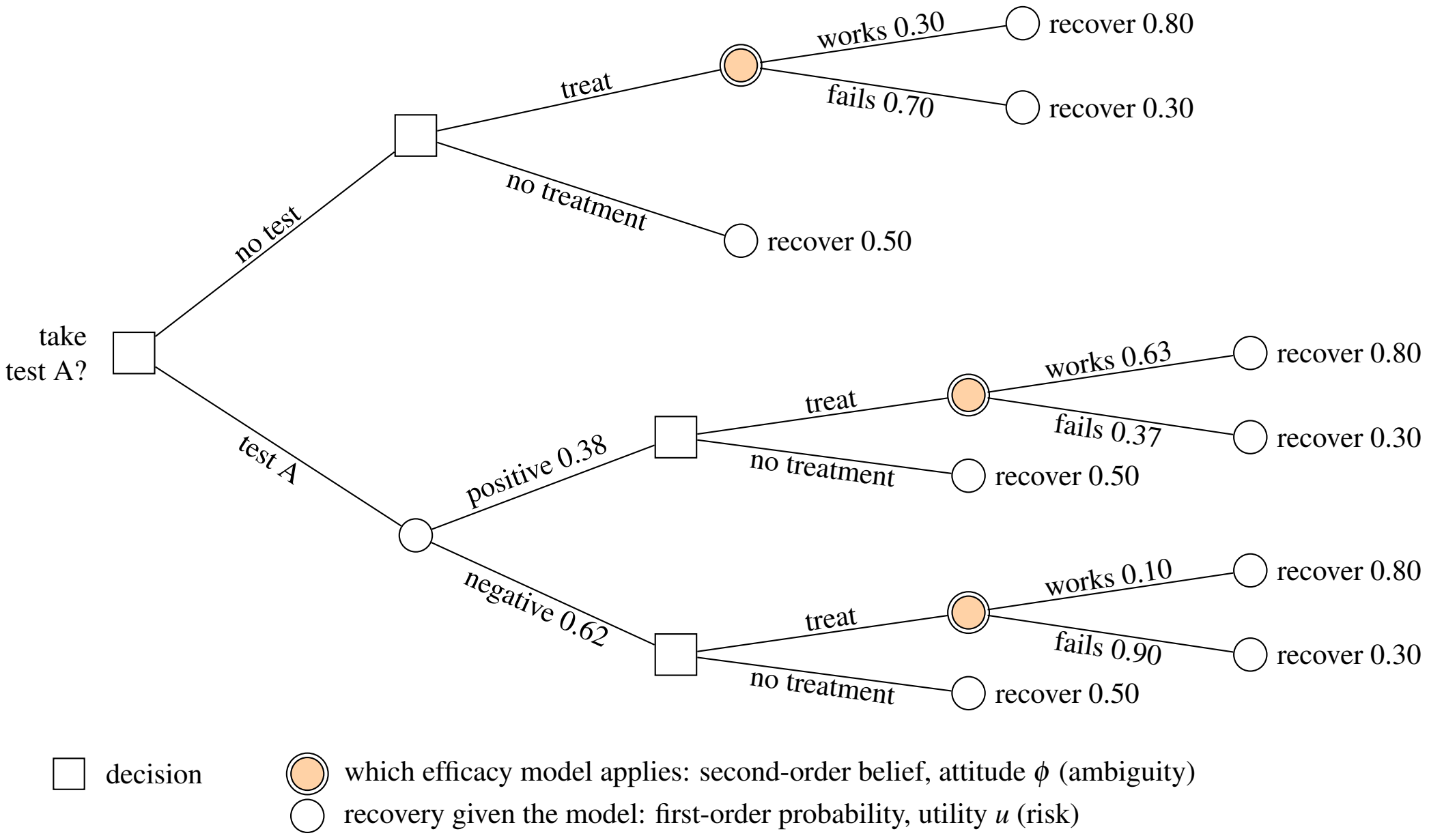
\begin{figure}[htbp]
\centering
\begin{tikzpicture}[x=1.05cm,y=0.68cm,
  dec/.style={draw, rectangle, minimum size=4mm, fill=white},
  chance/.style={draw, circle, minimum size=3.2mm, inner sep=0pt, fill=white},
  chance2/.style={draw, circle, double, double distance=0.8pt, minimum size=3.6mm, inner sep=0pt, fill=orange!35},
  lbl/.style={font=\scriptsize, inner sep=1pt},
  leaf/.style={font=\scriptsize, anchor=west, inner sep=1pt}]
\node[dec] (root) at (0,0) {};
\node[font=\scriptsize, left=0.1cm of root, align=right] {take\\test A?};
\node[dec] (nt) at (2.6,3.1) {};
\node[chance] (res) at (2.6,-2.6) {};
\draw (root) -- node[lbl, above, sloped] {no test} (nt);
\draw (root) -- node[lbl, below, sloped] {test A} (res);
\node[chance] (ntc) at (5.6,1.6) {};
\draw (nt) -- node[lbl, below, sloped] {no treatment} (ntc);
\node[leaf, right=0.05cm of ntc] {recover 0.50};
\draw (nt) -- node[lbl, above, sloped] {treat} (5.6,4.1);
\node[chance2] (am) at (5.6,4.1) {};
\node[chance] (aw) at (8.2,4.699999999999999) {};
\node[chance] (af) at (8.2,3.4999999999999996) {};
\draw (am) -- node[lbl, above, sloped] {works 0.30} (aw);
\draw (am) -- node[lbl, below, sloped] {fails 0.70} (af);
\node[leaf, right=0.05cm of aw] {recover 0.80};
\node[leaf, right=0.05cm of af] {recover 0.30};
\node[dec] (pos) at (5.0,-1.2) {};
\node[dec] (neg) at (5.0,-4.3) {};
\draw (res) -- node[lbl, above, sloped] {positive 0.38} (pos);
\draw (res) -- node[lbl, below, sloped] {negative 0.62} (neg);
\draw (pos) -- node[lbl, above, sloped] {treat} (7.7,-0.6);
\node[chance] (posc) at (7.7,-1.75) {};
\draw (pos) -- node[lbl, below, sloped] {no treatment} (posc);
\node[leaf, right=0.05cm of posc] {recover 0.50};
\draw (neg) -- node[lbl, above, sloped] {treat} (7.7,-3.7);
\node[chance] (negc) at (7.7,-4.85) {};
\draw (neg) -- node[lbl, below, sloped] {no treatment} (negc);
\node[leaf, right=0.05cm of negc] {recover 0.50};
\node[chance2] (bm) at (7.7,-0.6) {};
\node[chance] (bw) at (10.3,0.0) {};
\node[chance] (bf) at (10.3,-1.2) {};
\draw (bm) -- node[lbl, above, sloped] {works 0.63} (bw);
\draw (bm) -- node[lbl, below, sloped] {fails 0.37} (bf);
\node[leaf, right=0.05cm of bw] {recover 0.80};
\node[leaf, right=0.05cm of bf] {recover 0.30};
\node[chance2] (cm) at (7.7,-3.7) {};
\node[chance] (cw) at (10.3,-3.1) {};
\node[chance] (cf) at (10.3,-4.3) {};
\draw (cm) -- node[lbl, above, sloped] {works 0.10} (cw);
\draw (cm) -- node[lbl, below, sloped] {fails 0.90} (cf);
\node[leaf, right=0.05cm of cw] {recover 0.80};
\node[leaf, right=0.05cm of cf] {recover 0.30};
\node[dec, minimum size=3mm] (k1) at (-0.6,-6.0) {}; \node[leaf] at (-0.3,-6.0) {decision};
\node[chance2] (k2) at (1.6,-6.0) {}; \node[leaf] at (1.9,-6.0) {which efficacy model applies: second-order belief, attitude $\phi$ (ambiguity)};
\node[chance] (k3) at (1.6,-6.6) {}; \node[leaf] at (1.9,-6.6) {recovery given the model: first-order probability, utility $u$ (risk)};
\end{tikzpicture}
\caption{The Example as a Decision Tree}
\label{fig:tree}
\begin{minipage}{\textwidth}
\vspace{0.2cm}
\footnotesize \textit{Notes:} Squares are decisions. Double circles are chance nodes for which efficacy model applies, evaluated with the second-order belief and the ambiguity attitude $\phi$; plain circles are chance nodes for recovery given the model, evaluated with first-order probabilities and the utility $u$. After a positive or a negative result of test A, the weights on the two models are the posterior second-order beliefs.
\end{minipage}
\end{figure}

A patient with a condition considers a new drug. Without treatment, she recovers with probability $0.5$. If the drug works for her, that is, if she is a responder, it raises her probability of recovery to $0.8$; if it does not, its side effects lower that probability to $0.3$. Her physician judges, from the evidence on similar patients, that the probability that she is a responder is $0.3$. The decision tree in Figure~\ref{fig:tree} separates the two layers of uncertainty in this decision. Whether she recovers, given that the drug works or fails, is a risk with known probabilities, $0.8$ and $0.3$; these are first-order probabilities. Whether the drug works for her is uncertain in a different way: the probability $0.3$ is a judgment based on limited evidence rather than a known frequency, and it is a second-order belief. A patient who is neutral to this ambiguity combines the two layers and finds that treatment yields recovery with probability $0.3 \times 0.8 + 0.7 \times 0.3 = 0.45 < 0.5$, so she does not treat; she would treat if the probability that the drug works were at least $(0.5 - 0.3)/(0.8 - 0.3) = 0.4$, the treatment threshold of \citet{PK_1980}. A patient who is averse to the ambiguity requires more.

A predictive test, such as a biomarker, is more likely to be positive if the drug works. Test A in Figure~\ref{fig:tree} is positive with probability $0.80$ for a responder and $0.20$ for a non-responder. A positive result, which occurs with probability $0.38$, raises the probability that the drug works from $0.3$ to $0.63$, and a negative result lowers it to $0.10$. The test changes only the second-order belief: given that the drug works or fails, the probabilities of recovery stay at $0.8$ and $0.3$. The rest of the paper formalizes this structure and uses the example throughout, with two further tests: test B, which is more specific than test A, and test W, which relies on a weaker biomarker (Example~\ref{ex:running}).

\subsection{Setup}
\label{overview}

Let $X = [l, m]$ ($l < m$) be a set of health outcomes measured on a cardinal scale, for example quality-adjusted life years (QALYs), with generic element $x \in X$. Let $\Omega$ be a finite state space with generic element $\omega \in \Omega$. An act $f: \Omega \rightarrow X$ maps states to outcomes, and $\mathcal{F}$ denotes the set of all acts. The treatment is an act $f \in \mathcal{F}$, and not treating is the constant act that yields the outcome $c \in X$ in every state; its consequences do not depend on which model of efficacy is correct. Remark~\ref{rem:risky_status_quo} below allows the outcome of not treating to be risky.

Let $\pi \in \Delta(\Omega)$ denote a probability over $\Omega$, and let $\Pi \subseteq \Delta(\Omega)$ be a non-empty closed set of such probabilities. We call each $\pi \in \Pi$ an \textit{efficacy model}: it describes the probability of each health outcome under treatment, for instance the probability of recovery for a patient who responds to the therapy and for one who does not. Let $\mu \in \Delta(\Pi)$ be a second-order belief over efficacy models; it describes how much weight the patient, or the physician acting on her behalf, places on each model. We write $\mu_0$ for the prior before a test and $\mu(\cdot \mid s)$ for the posterior after the result $s$; statements that hold for any second-order belief are written with $\mu$.

\paragraph*{\textsf{Smooth Ambiguity Model}}
The model is described by a quadruple $(u, \phi, \Pi, \mu)$. The function $u: X \rightarrow \mathbb{R}$ is a continuous and strictly increasing von Neumann--Morgenstern (vNM) utility, called the first-order utility. Let $\mathcal{U} = \lbrace u(x) \mid x \in X \rbrace$ be its range. The function $\phi: \mathcal{U} \rightarrow \mathbb{R}$ is continuous and strictly increasing; it is called the second-order utility and captures the patient's attitude toward ambiguity about efficacy. A smooth ambiguity model evaluates an act $f$ by
\begin{equation}
W(f) = \int_{\Pi} \phi (\mathbb{E}_{\pi} [u \circ f]) \, d\mu(\pi),
\end{equation}
where $u \circ f := (u(f(\omega)))_{\omega \in \Omega}$. The patient first computes the expected utility of the treatment under each efficacy model, $\mathbb{E}_{\pi}[u \circ f]$, and then aggregates these values across models with weights $\mu$ after transforming them by $\phi$. If $\phi$ is concave, the patient is averse to ambiguity about efficacy; if $\phi$ is affine, she is ambiguity neutral and the model reduces to expected utility with the averaged probability. When $\mu = \delta_\pi$ for some $\pi$, $W$ reduces to expected utility under $\pi$ \citep[see, for example,][]{N_2010}.

\paragraph*{\textsf{Tests}}
Let $\mathcal{S}$ be a finite set of test results and $\sigma: \Pi \rightarrow \Delta(\mathcal{S})$ a stochastic map that gives the probability of each result under each efficacy model. We call the pair $(\mathcal{S}, \sigma)$ a \textit{test}. A test is informative about efficacy because the distribution of its result depends on which efficacy model is correct, as with a biomarker whose distribution differs between patients who respond to a therapy and patients who do not.\footnote{More generally, signals could be informative about the state $\omega$ as well. We focus on information about efficacy models, which is the information that predictive tests and clinical evidence provide.} The patient holds a prior $\mu$, observes the result $s$, updates to the posterior $\mu(\cdot \mid s)$ by Bayes' rule, and then chooses between treatment and no treatment.\footnote{The literature on updating ambiguous beliefs usually updates first-order probabilities; see \citet{GM_2016}.} Figure~\ref{fig:tree} shows the timing in the example.
\subsection{Bayesian Smooth Ambiguity Model}
\label{source-sensitive}

We use the smooth ambiguity model of \citet{KMM_2005} and let the test update only the second-order belief, by Bayes' rule. Given a test $(\mathcal{S}, \sigma)$, acts are evaluated after the result is observed.

\begin{definition}[\textsf{Bayesian Smooth Ambiguity Model}]
\label{smooth_model}
We say that a function $W: \mathcal{F} \rightarrow \mathbb{R}$ is a \textit{Bayesian smooth ambiguity model} if, given a test $(\mathcal{S}, \sigma)$, there exists a quadruple $(u, \phi, \Pi, \mu)$, where $u: X \rightarrow \mathbb{R}$ is a vNM utility, $\phi: \mathcal{U} \rightarrow \mathbb{R}$ is a second-order utility, $\Pi$ is a non-empty closed subset of $\Delta(\Omega)$, and $\mu$ is a probability distribution over $\Pi$, such that for each result $s \in \mathcal{S}$
\begin{equation}
W(f \mid s) = \int_{\Pi} \phi (\mathbb{E}_{\pi} [u \circ f]) \, d\mu(\pi \mid s),
\end{equation}
where $\mu(\cdot \mid s)$ is the posterior induced by the test $(\mathcal{S}, \sigma)$.
\end{definition}

The test changes only the weights on efficacy models; the attitude $\phi$ and each model's outcome probabilities stay fixed.\footnote{\citet{S_2010} studies the willingness to pay to remove or reduce ambiguity without belief updating, and \citet{LZ_2016} study informativeness rankings for ambiguity-averse decision makers.} The model therefore has two ambiguity components: the attitude $\phi$, which is a stable trait of the patient, and the second-order belief $\mu$, which depends on the evidence available and is revised by tests.

\subsection{Why Update Only Second-Order Beliefs?}
\label{sec:why_second_order}

A test result is informative about which efficacy model is correct, but it does not change what each model says about the outcome of treatment: given that a patient responds to a therapy, her probability of recovery is a property of the disease and the therapy, not of the test. Updating only the second-order belief is therefore not an approximation in this setting but a description of how predictive information works. It also isolates the role of ambiguity attitudes, since information affects choices only through the weights on competing efficacy models.

The second-order belief $\mu$ is the patient's subjective probability that a given efficacy model applies to her, for instance that she is a responder; it is formed from the clinical evidence, her physician's judgment, or expert advice, and it is not a known frequency. If the share of responders among patients like her were known and she regarded herself as a random draw from them, the uncertainty about her type would be a compound risk, and a patient who reduces compound lotteries would evaluate treatment by expected utility, so that $\phi$ would play no role. Experiments find that subjects who reduce compound lotteries tend to be ambiguity neutral \citep{H_2007}, although the link is weaker than first reported \citep{AKP_2015}. Our results therefore apply most directly to new or contested treatments and to patients for whom the evidence on similar patients is thin. If instead each efficacy model specified an uncertain share of responders, a test on the patient would inform both the share and her own type, and first-order beliefs would be updated as well; we do not study this case. The same structure also describes a decision maker who weighs competing estimates of a treatment's effect, from trials or experts, and receives new evidence about which estimate is right; there, updating only the second-order belief holds by construction.

The second requirement is that the test is predictive rather than prognostic: given the efficacy model, its result carries no further information about the patient's health outcome. A biomarker that also predicts the course of the disease without treatment violates this requirement and Remark~\ref{rem:risky_status_quo}, and belongs to the case of ambiguity about the patient's own risk discussed in Section~\ref{sec:conclusion}.

\begin{remark}[Risky Outcome without Treatment]
\label{rem:risky_status_quo}
The outcome without treatment need not be riskless. All results continue to hold if not treating is a risky act $g$ whose expected utility $\bar u \equiv \mathbb{E}_\pi[u\circ g]$ is the same for every efficacy model $\pi \in \Pi$. Then $W(g) = \phi(\bar u)$ under every belief, so $g$ is evaluated exactly like the constant act $c = u^{-1}(\bar u) \in X$, and every statement below holds with $u(c)$ replaced by $\bar u$. This is the typical case of ambiguity about efficacy: the untreated course of the disease is risky, but it does not depend on how well the treatment works.
\end{remark}

Vaccination is a leading example. Uncertainty about a vaccine's efficacy or side effects changes the outcome of vaccinating but not the risk faced by an unvaccinated person, so it satisfies Remark~\ref{rem:risky_status_quo}; \citet{CP_2021} show that ambiguity of this kind lowers vaccination under ambiguity aversion, whereas ambiguity about the disease itself can raise or lower it. A predictive biomarker that indicates whether a patient will respond to a therapy is a second example, and it is the one we use for tests with a cutoff (Section~\ref{sec:cutoff}).

\paragraph*{\textsf{Binary Health Outcomes}}
Many treatment decisions concern a binary outcome, such as recovery, survival, or the onset of a disease. The example and Section~\ref{sec:flags} use the following special case.

\begin{definition}[Binary Health Outcomes]
\label{def:binary}
Health outcomes are \textit{binary} if every act takes values in $\{x_0, x_1\}$ with $x_0 < x_1$, where $x_1$ denotes success. Write $q_\pi(f)$ for the probability of success of act $f$ under model $\pi$, and suppose that not treating has the same probability of success $q_0$ under every model. The patient's \textit{second-order utility over success probabilities} is $\psi(q) \equiv \phi\big(u(x_0) + (u(x_1) - u(x_0))\,q\big)$ for $q \in [0,1]$, where $\phi$ is defined on $[u(x_0), u(x_1)]$.
\end{definition}

With binary outcomes, $\mathbb{E}_\pi[u\circ f] = u(x_0) + (u(x_1)-u(x_0))\,q_\pi(f)$, so the smooth ambiguity evaluation becomes $W(f) = \int_\Pi \psi(q_\pi(f))\,d\mu(\pi)$. The patient's preferences therefore depend on the pair $(u,\phi)$ only through $\psi$, and she is ambiguity neutral if and only if $\psi$ is affine. With binary outcomes we normalize $u(x_0) = 0$ and $u(x_1) = 1$, so that $\psi = \phi$ on $[0,1]$ and values are measured in units of the probability of success.

\begin{example}[Running Example]
\label{ex:running}
In the example of Section~\ref{sec:example}, outcomes are binary, $\Pi = \{\pi_R, \pi_N\}$ with $q_{\pi_R}(f) = 0.8$ and $q_{\pi_N}(f) = 0.3$, not treating succeeds with probability $q_0 = 0.5$ under both models, and $\mu_0(\{\pi_R\}) = 0.3$. We use the constant-ambiguity-aversion index $\psi_\alpha(q) = (1 - e^{-\alpha q})/\alpha$, with $\psi_0(q) = q$. Three patients differ only in $\alpha$: patient N is ambiguity neutral ($\alpha = 0$), patient M is moderately ambiguity averse ($\alpha = 0.28$), and patient H is more ambiguity averse ($\alpha = 1$); Section~\ref{sec:threshold} explains the calibration. Biomarker scores are distributed $N(0,1)$ for non-responders and, for responders, $N(1.7,1)$ for a strong biomarker and $N(0.7,1)$ for a weak one. Tests A and B are positive when the strong score exceeds $0.85$ and $1.65$, and test W is positive when the weak score exceeds $0.45$, so that their sensitivities and false-positive rates are $(0.80, 0.20)$, $(0.52, 0.05)$, and $(0.60, 0.33)$.
\end{example}

\section{Ambiguity Aversion Raises the Treatment Threshold}
\label{sec:threshold}

How strong must the evidence of efficacy be before an ambiguity-averse patient chooses treatment? This section answers the question with a single threshold, which organizes all later results.

\begin{definition}[Models Favoring Treatment]
\label{def:pi_f}
The set of efficacy models under which treatment is at least as good as no treatment is
\begin{align*}
\Pi_f = \left\{ \pi \in \Pi \;\middle|\; \mathbb{E}_{\pi}[u \circ f] \geq u(c) \right\}.
\end{align*}
\end{definition}

Let $V^+$ and $V^-$ denote the expected second-order utilities of treatment conditional on the favorable set $\Pi_f$ and on the unfavorable set $\Pi \setminus \Pi_f$:
\begin{align*}
V^+ = \mathbb{E}_{\mu}\left[ \phi(\mathbb{E}_{\pi}[u \circ f]) \;\middle|\; \pi \in \Pi_f \right], \qquad V^- = \mathbb{E}_{\mu}\left[ \phi(\mathbb{E}_{\pi}[u \circ f]) \;\middle|\; \pi \notin \Pi_f \right].
\end{align*}

\begin{assumption}[Non-Degeneracy]
\label{ass:nondegenerate}
The prior assigns strictly positive probability to both sets: $0 < \mu(\Pi_f) < 1$.
\end{assumption}

\begin{lemma}[Favorable-Set Monotonicity]
\label{lem:v_plus_minus}
Under Assumption~\ref{ass:nondegenerate}, $V^+ \geq \phi(u(c)) > V^-$; in particular, $V^+ > V^-$.
\end{lemma}

The ordering is not an additional assumption but a consequence of Definition~\ref{def:pi_f} and the monotonicity of $\phi$ (proof in Appendix~\ref{app:proofs}). The patient's evaluation of treatment is $W(f) = \mu(\Pi_f) V^+ + (1 - \mu(\Pi_f)) V^-$, and she chooses treatment when $W(f) \geq \phi(u(c))$.

\begin{definition}[Ambiguity-Adjusted Treatment Threshold]
\label{def:mu_bar}
The probability of the favorable set at which the patient is indifferent between treatment and no treatment is
\begin{align*}
\underline{\mu} = \frac{\phi(u(c)) - V^-}{V^+ - V^-}.
\end{align*}
\end{definition}

In the running example, an ambiguity-neutral patient has
\begin{align*}
\underline\mu = \frac{q_0 - q_{\pi_N}(f)}{q_{\pi_R}(f) - q_{\pi_N}(f)} = 0.4,
\end{align*}
the harm of treating a non-responder divided by the sum of that harm and the benefit of treating a responder. This is the treatment threshold of \citet{PK_1975}. It rises to $0.417$ for patient M and to $0.461$ for patient H. The next definition and proposition show that this rise is general.

\begin{definition}[Comparative Ambiguity Aversion]
\label{def:more_concave}
Let $\phi_1, \phi_2 : \mathcal{U} \to \mathbb{R}$ be two second-order utilities. We say $\phi_2$ is \textit{more concave} than $\phi_1$ if there exists a strictly increasing and concave function $k : \phi_1(\mathcal{U}) \to \mathbb{R}$ such that $\phi_2 = k \circ \phi_1$.
\end{definition}

\begin{proposition}[Ambiguity Aversion Raises the Treatment Threshold]
\label{prop:ambiguity_aversion_threshold}
Suppose Assumption~\ref{ass:nondegenerate} holds and $\phi_2$ is more concave than $\phi_1$ via the transformation $k$. Then $\underline{\mu}(\phi_2) \geq \underline{\mu}(\phi_1)$. The inequality is strict whenever $k$ is strictly concave and $\underline{\mu}(\phi_1) < 1$; the lower bound $\underline{\mu}(\phi_1) > 0$ always holds by Lemma~\ref{lem:v_plus_minus}.
\end{proposition}

The proof (Appendix~\ref{app:proofs}) applies Jensen's inequality twice: within each set of efficacy models, and across the two sets. The second step alone delivers strictness, so the threshold rises even when every model in a set yields the same expected utility, as in the running example. A more ambiguity-averse patient therefore needs stronger evidence of efficacy before choosing treatment, which matches the finding of \citet{BBE_2013} that ambiguity about the effectiveness of treatment reduces the propensity to treat. The result relies on the consequences of not treating being independent of the efficacy model (Remark~\ref{rem:risky_status_quo}). When not treating is itself exposed to ambiguity, for example when the patient's own risk type is uncertain, treatment can act as a hedge and the direction can reverse; Section~\ref{sec:conclusion} returns to this case.

The two values of $\alpha$ are chosen with experimental evidence in mind. Consider a patient who faces an even chance between a model in which treatment cures for sure and a model in which it never cures. Her ambiguity premium, the reduction in a known probability of cure that she would accept to remove this ambiguity, is 3.5 percentage points, or 7 percent of the expected probability of cure, for $\alpha = 0.28$, and 12 points, or 24 percent, for $\alpha = 1$. In the experiment of \citet{CKM_2018}, which estimates the smooth ambiguity model subject by subject, the median ambiguity premium is about 7 percent of expected value, with large heterogeneity across subjects. Their ambiguous bet, however, wins with probability 0.7 or 0.3 rather than 1 or 0, and on an even chance between these probabilities our two values of $\alpha$ imply premia of only 1.1 and 4.0 percent; a premium of 7 percent on that bet corresponds to $\alpha \approx 1.79$, at which the treatment threshold of the running example rises to $0.51$. Measured on the first bet, patient M has median ambiguity aversion; measured on the bet of \citet{CKM_2018}, both ambiguity-averse patients lie below the median, so the magnitudes in the running example are conservative. Appendix~\ref{app:calibration} reports the example at $\alpha = 1.79$ and shows how the threshold and the value of testing vary with $\alpha$. Evidence from health decisions points in the same direction: treatment in the example is a mixed prospect, which raises the probability of recovery from $0.5$ to $0.8$ if the drug works and lowers it to $0.3$ if it does not, and \citet{ABL_2018} find ambiguity aversion for mixed health prospects, although not for pure health gains. None of the propositions depends on the size of $\alpha$.

\section{The Value of Testing Is Governed by the Net Benefit at the Ambiguity-Adjusted Threshold}
\label{sec:value}

How much is a test worth to an ambiguity-averse patient? This section shows that a costless test is never harmful and that the value of a test is governed by its net benefit at the ambiguity-adjusted threshold; Appendix~\ref{app:improvements} uses the same formula to determine which small changes in a test raise its value.

\subsection{Testing Is Never Harmful Ex Ante}
\label{sec:never_harmful}

Can an ambiguity-averse patient be made worse off, before the result is known, by taking a costless test? In our model the answer is no. For a finite set of feasible acts $F$ and a second-order belief $\nu \in \Delta(\Pi)$, define the \textit{value function}
\begin{equation}
\label{eq:vstar}
V^*(\nu) \equiv \max_{f \in F} \mathbb{E}_{\nu}\big[\phi(\mathbb{E}_\pi[u\circ f])\big].
\end{equation}

\begin{definition}[Decision Problem]
\label{def:decision_problem}
Fix $\Pi$. A \textit{decision problem relative to $\Pi$} is a triple $(F,u,\phi)$, where $F \subseteq \mathcal{F}$ is a non-empty finite set of feasible acts, $u$ is a first-order utility, and $\phi$ is a second-order utility.
\end{definition}

\begin{assumption}[Finite Model Space]
\label{ass:finite_pi}
$\Pi$ is finite.
\end{assumption}

\begin{lemma}[Convexity of the Value Function]
\label{lem:vstar_convex}
Under Assumption~\ref{ass:finite_pi}, $V^*: \Delta(\Pi) \to \mathbb{R}$ is convex.
\end{lemma}

The ex-ante value of a test $(S,\sigma)$ is the expected value of the value function at the posterior:
\begin{align*}
V((S,\sigma)) = \sum_{s \in S} V^*(\mu(\cdot\mid s))\,\sigma(s) = \mathbb{E}_s\big[V^*(\mu(\cdot\mid s))\big],
\end{align*}
where $\sigma(s)$ also denotes the unconditional probability of result $s$; a result with $\sigma(s) = 0$ induces no posterior and contributes zero to the sum.

\begin{corollary}[Testing Is Never Harmful Ex Ante]
\label{cor:jensen}
For any test $(S,\sigma)$ with induced posteriors $\{\mu(\cdot\mid s)\}_{s \in S}$,
\begin{align*}
V((S,\sigma)) = \mathbb{E}_s\big[V^*(\mu(\cdot\mid s))\big] \;\geq\; V^*(\mu_0).
\end{align*}
\end{corollary}

The corollary follows from Jensen's inequality and the martingale property $\mu_0 = \mathbb{E}_s[\mu(\cdot\mid s)]$. In the treatment problem with $F = \{f, c\}$ and a prior under which not treating is optimal, $V^*(\mu_0) = \phi(u(c))$, so the value of testing $v$ defined by $\phi(u(c) + v) = V((S,\sigma))$ is always non-negative. The corollary does not say that every result leaves the patient better off; bad news can lower an interim assessment \citep{M_1981}. The correct pointwise statement compares re-optimizing after the result with keeping the act chosen before it.

\begin{corollary}[Value of Re-Optimizing after a Test Result]
\label{cor:reoptimize}
Let $f_0 \in \arg\max_{f \in F} \mathbb{E}_{\mu_0}[\phi(\mathbb{E}_\pi[u\circ f])]$ be optimal under the prior. Then, for every result $s \in S$,
\begin{align*}
V^*(\mu(\cdot \mid s)) \;\geq\; \mathbb{E}_{\mu(\cdot\mid s)}\big[\phi(\mathbb{E}_\pi[u\circ f_0])\big].
\end{align*}
\end{corollary}

This conclusion differs from models in which ambiguity attitudes apply to the test result itself. \citet{HPR_2014} show that an ambiguity-averse individual does not take a costless genetic test that leaves her decision unchanged, and \citet{FS_2024} obtain information avoidance when ambiguity aversion operates only after the test information arrives. In our model, ambiguity attitudes apply to the efficacy models and not to the distribution of test results: the patient evaluates each result by the smooth ambiguity criterion at her posterior and averages these evaluations with the predictive probabilities of the results. This is the modeling choice behind Corollary~\ref{cor:jensen}, and the next remark shows that the corollary does not depend on whether the test is evaluated before or after its result.

\begin{remark}[Evaluating the Plan before the Test]
\label{rem:ex_ante_plan}
Let $f^*_s \in F$ be optimal at the posterior $\mu(\cdot\mid s)$ for each $s \in S$. Because the result depends only on the efficacy model, each model $\pi$ induces a joint distribution of states and results, and the smooth ambiguity criterion evaluates the contingent plan $(f^*_s)_{s\in S}$ before the test by $\sum_{\pi\in\Pi} \mu_0(\pi)\,\phi\big(\sum_{s\in S}\sigma(s\mid\pi)\,\mathbb{E}_\pi[u\circ f^*_s]\big)$. If $\phi$ is concave, Jensen's inequality applied within each $\pi$ shows that this is at least $\sum_{\pi}\mu_0(\pi)\sum_s\sigma(s\mid\pi)\,\phi(\mathbb{E}_\pi[u\circ f^*_s]) = V((S,\sigma))$, and hence at least $V^*(\mu_0)$ by Corollary~\ref{cor:jensen}, where both maxima range over the same set $F$.
\end{remark}

The value of testing is also consistent with Blackwell's ordering: for every decision problem, a test is weakly more valuable than any garbling of it (Appendix~\ref{app:blackwell}). Low take-up of testing therefore cannot come from a negative value of a costless test. If testing has a cost $\chi > 0$ in time, discomfort, or money, the patient tests if and only if $v \geq \chi$, and take-up depends on how the design of the test shapes $v$, which the rest of the paper characterizes.

\subsection{The Value of a Test Is Governed by Its Net Benefit}
\label{sec:reduction}

Most tests in clinical use report a positive or a negative result and are described by their sensitivity and specificity. Consider a binary test with results $S = \{s_{\text{pos}}, s_{\text{neg}}\}$ and a prior under which not treating is optimal, $p \equiv \mu_0(\Pi_f) < \underline{\mu}$.

\begin{assumption}[Two-Region Test]
\label{ass:two_region}
The test result depends on the efficacy model only through whether treatment works: there are $a, b \in [0,1]$ with $a \geq b$ such that $\sigma(s_{\text{pos}} \mid \pi) = a$ for every $\pi \in \Pi_f$ and $\sigma(s_{\text{pos}} \mid \pi) = b$ for every $\pi \in \Pi \setminus \Pi_f$.
\end{assumption}

Assumption~\ref{ass:two_region} says that the test has one sensitivity, $a$, for all models in which treatment works and one false-positive rate, $b$, for all models in which it does not; this is the usual description of a diagnostic test, and the running example satisfies it trivially. The inequality $a \geq b$ says that a positive result is good news about efficacy. Under the assumption, a result changes only the probability of $\Pi_f$: within $\Pi_f$ and within $\Pi\setminus\Pi_f$ the posterior is proportional to the prior, so the conditional values $V^+$ and $V^-$ stay fixed. The value of testing $v$ is defined by $\phi(u(c)+v) = V((S,\sigma))$. It is measured in units of first-order utility, as the increment to $u(c)$ that makes the patient indifferent between taking the test and not taking it; with binary outcomes and the normalization $u(x_0) = 0$ and $u(x_1) = 1$, it is the increase in the untreated probability of success that is worth as much as the test.

\begin{proposition}[The Value of a Test Is Governed by Its Net Benefit]
\label{prop:reduction}
Suppose Assumptions~\ref{ass:nondegenerate} and~\ref{ass:two_region} hold and $p < \underline\mu < 1$. Then
\begin{equation}
\label{eq:reduction}
\phi(u(c)+v) - \phi(u(c)) = \big(V^+ - \phi(u(c))\big)\,\max\big\{NB(\underline\mu),\,0\big\}, \qquad NB(\theta) \equiv p\,a - (1-p)\,b\,\frac{\theta}{1-\theta}.
\end{equation}
Consequently, two patients with the same first-order utility and the same threshold $\underline\mu$ rank all tests satisfying Assumption~\ref{ass:two_region} in the same way, whatever their ambiguity attitudes.
\end{proposition}

The term $NB(\theta)$ is the net benefit of decision curve analysis at the threshold probability $\theta$ \citep{VE_2006}: the rate of true positives, $p\,a$, minus the rate of false positives, $(1-p)\,b$, weighted by the odds of the threshold. Proposition~\ref{prop:reduction} says that, measured in second-order utility, the gain from a test to an ambiguity-averse patient is this net benefit evaluated at her ambiguity-adjusted threshold rather than at the expected-utility threshold, multiplied by a positive factor that does not affect her comparison of tests; her value of testing $v$ is therefore an increasing function of this net benefit. The proof (Appendix~\ref{app:proofs}) uses only Bayes' rule: positive results occur at rate $p\,a$ among patients for whom treatment works and at rate $(1-p)\,b$ among the others, and a negative result never changes the decision because $a \geq b$. In the running example, test W has net benefit $0.027$ at patient N's threshold of $0.40$ and $0.016$ at patient M's threshold of $0.417$, and a negative net benefit at patient H's threshold of $0.461$: it is valuable to the first two patients and worthless to the third. Figure~\ref{fig:intro}(b) plots the net benefits of tests A, B, and W against the threshold. Ambiguity therefore changes the threshold, not the logic of test evaluation, and a clinician who evaluates tests with decision curves can serve an ambiguity-averse patient by reading the curve at a higher threshold.

\section{Ambiguity-Averse Patients Need Stricter Cutoffs and More Specific Tests}
\label{sec:cutoff}

\subsection{Positivity Cutoffs}
\label{sec:cutoffs_sub}

Many tests report a continuous score, such as a biomarker level, and declare the result positive when the score exceeds a cutoff. Where should the cutoff be set? Under expected utility, the answer is classical: at the optimal operating point of the receiver operating characteristic (ROC) curve, the post-test probability of a patient whose score lies exactly at the cutoff equals the treatment threshold \citep{M_1978,PK_1980}. We show that the same rule holds with the ambiguity-adjusted threshold.

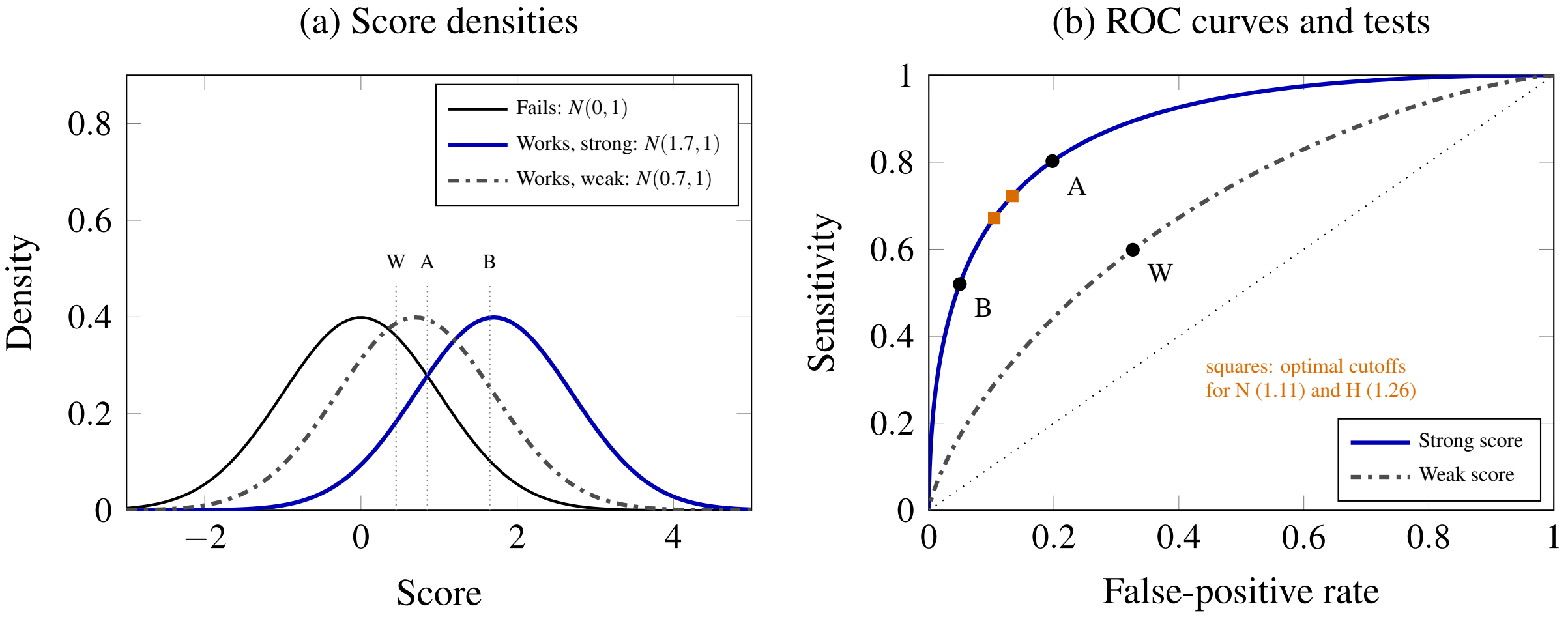
\begin{figure}[htbp]
\centering
\begin{tikzpicture}
\begin{groupplot}[group style={group size=2 by 1, horizontal sep=1.8cm}, height=6cm, label style={font=\small}, tick label style={font=\footnotesize}, title style={font=\small}, legend style={font=\tiny, fill=white, fill opacity=0.9, text opacity=1}, legend cell align=left]
\nextgroupplot[title={(a) Score densities}, width=0.48\textwidth, xmin=-3, xmax=5, ymin=0, ymax=0.9, xlabel={Score}, ylabel={Density}, legend style={at={(0.98,0.98)}, anchor=north east}]
\addplot[black, thick, domain=-3:5, samples=120] {exp(-x^2/2)/sqrt(2*pi)}; \addlegendentry{Fails: $N(0,1)$}
\addplot[blue!70!black, very thick, domain=-3:5, samples=120] {exp(-(x-1.7)^2/2)/sqrt(2*pi)}; \addlegendentry{Works, strong: $N(1.7,1)$}
\addplot[gray!60!black, very thick, dashdotted, domain=-3:5, samples=120] {exp(-(x-0.7)^2/2)/sqrt(2*pi)}; \addlegendentry{Works, weak: $N(0.7,1)$}
\addplot[gray, densely dotted, forget plot] coordinates {(0.85,0) (0.85,0.47)};
\node[font=\tiny, anchor=south] at (axis cs:0.85,0.47) {A};
\addplot[gray, densely dotted, forget plot] coordinates {(1.65,0) (1.65,0.47)};
\node[font=\tiny, anchor=south] at (axis cs:1.65,0.47) {B};
\addplot[gray, densely dotted, forget plot] coordinates {(0.45,0) (0.45,0.47)};
\node[font=\tiny, anchor=south] at (axis cs:0.45,0.47) {W};
\nextgroupplot[title={(b) ROC curves and tests}, width=0.48\textwidth, xmin=0, xmax=1, ymin=0, ymax=1, xlabel={False-positive rate}, ylabel={Sensitivity}, legend style={at={(0.98,0.02)}, anchor=south east}]
\addplot[black, dotted, forget plot, domain=0:1, samples=2] {x};
\addplot[blue!70!black, very thick] coordinates {(1.0000,1.0000) (1.0000,1.0000) (1.0000,1.0000) (0.9999,1.0000) (0.9999,1.0000) (0.9999,1.0000) (0.9999,1.0000) (0.9999,1.0000) (0.9998,1.0000) (0.9998,1.0000) (0.9998,1.0000) (0.9997,1.0000) (0.9997,1.0000) (0.9996,1.0000) (0.9995,1.0000) (0.9994,1.0000) (0.9993,1.0000) (0.9992,1.0000) (0.9990,1.0000) (0.9989,1.0000) (0.9987,1.0000) (0.9984,1.0000) (0.9981,1.0000) (0.9978,1.0000) (0.9974,1.0000) (0.9970,1.0000) (0.9965,1.0000) (0.9960,1.0000) (0.9953,1.0000) (0.9946,1.0000) (0.9938,1.0000) (0.9929,1.0000) (0.9918,1.0000) (0.9906,1.0000) (0.9893,1.0000) (0.9878,1.0000) (0.9861,1.0000) (0.9842,0.9999) (0.9821,0.9999) (0.9798,0.9999) (0.9772,0.9999) (0.9744,0.9999) (0.9713,0.9998) (0.9678,0.9998) (0.9641,0.9998) (0.9599,0.9997) (0.9554,0.9997) (0.9505,0.9996) (0.9452,0.9995) (0.9394,0.9994) (0.9332,0.9993) (0.9265,0.9992) (0.9192,0.9990) (0.9115,0.9989) (0.9032,0.9987) (0.8944,0.9984) (0.8849,0.9981) (0.8749,0.9978) (0.8643,0.9974) (0.8531,0.9970) (0.8413,0.9965) (0.8289,0.9960) (0.8159,0.9953) (0.8023,0.9946) (0.7881,0.9938) (0.7734,0.9929) (0.7580,0.9918) (0.7422,0.9906) (0.7257,0.9893) (0.7088,0.9878) (0.6915,0.9861) (0.6736,0.9842) (0.6554,0.9821) (0.6368,0.9798) (0.6179,0.9772) (0.5987,0.9744) (0.5793,0.9713) (0.5596,0.9678) (0.5398,0.9641) (0.5199,0.9599) (0.5000,0.9554) (0.4801,0.9505) (0.4602,0.9452) (0.4404,0.9394) (0.4207,0.9332) (0.4013,0.9265) (0.3821,0.9192) (0.3632,0.9115) (0.3446,0.9032) (0.3264,0.8944) (0.3085,0.8849) (0.2912,0.8749) (0.2743,0.8643) (0.2578,0.8531) (0.2420,0.8413) (0.2266,0.8289) (0.2119,0.8159) (0.1977,0.8023) (0.1841,0.7881) (0.1711,0.7734) (0.1587,0.7580) (0.1469,0.7422) (0.1357,0.7257) (0.1251,0.7088) (0.1151,0.6915) (0.1056,0.6736) (0.0968,0.6554) (0.0885,0.6368) (0.0808,0.6179) (0.0735,0.5987) (0.0668,0.5793) (0.0606,0.5596) (0.0548,0.5398) (0.0495,0.5199) (0.0446,0.5000) (0.0401,0.4801) (0.0359,0.4602) (0.0322,0.4404) (0.0287,0.4207) (0.0256,0.4013) (0.0228,0.3821) (0.0202,0.3632) (0.0179,0.3446) (0.0158,0.3264) (0.0139,0.3085) (0.0122,0.2912) (0.0107,0.2743) (0.0094,0.2578) (0.0082,0.2420) (0.0071,0.2266) (0.0062,0.2119) (0.0054,0.1977) (0.0047,0.1841) (0.0040,0.1711) (0.0035,0.1587) (0.0030,0.1469) (0.0026,0.1357) (0.0022,0.1251) (0.0019,0.1151) (0.0016,0.1056) (0.0013,0.0968) (0.0011,0.0885) (0.0010,0.0808) (0.0008,0.0735) (0.0007,0.0668) (0.0006,0.0606) (0.0005,0.0548) (0.0004,0.0495) (0.0003,0.0446) (0.0003,0.0401) (0.0002,0.0359) (0.0002,0.0322) (0.0002,0.0287) (0.0001,0.0256) (0.0001,0.0228) (0.0001,0.0202) (0.0001,0.0179) (0.0001,0.0158) (0.0000,0.0139) (0.0000,0.0122) (0.0000,0.0107) (0.0000,0.0094) (0.0000,0.0082) (0.0000,0.0071) (0.0000,0.0062) (0.0000,0.0054) (0.0000,0.0047) (0.0000,0.0040) (0.0000,0.0035) (0.0000,0.0030) (0.0000,0.0026) (0.0000,0.0022) (0.0000,0.0019) (0.0000,0.0016) (0.0000,0.0013) (0.0000,0.0011) (0.0000,0.0010) (0.0000,0.0008) (0.0000,0.0007) (0.0000,0.0006) (0.0000,0.0005) (0.0000,0.0004) (0.0000,0.0003) (0.0000,0.0003) (0.0000,0.0002) (0.0000,0.0002) (0.0000,0.0002) (0.0000,0.0001) (0.0000,0.0001) (0.0000,0.0001) (0.0000,0.0001) (0.0000,0.0001) (0.0000,0.0000) (0.0000,0.0000) (0.0000,0.0000) (0.0000,0.0000) (0.0000,0.0000) (0.0000,0.0000) (0.0000,0.0000) (0.0000,0.0000) (0.0000,0.0000)}; \addlegendentry{Strong score}
\addplot[gray!60!black, very thick, dashdotted] coordinates {(1.0000,1.0000) (1.0000,1.0000) (1.0000,1.0000) (0.9999,1.0000) (0.9999,1.0000) (0.9999,1.0000) (0.9999,1.0000) (0.9999,1.0000) (0.9998,1.0000) (0.9998,1.0000) (0.9998,1.0000) (0.9997,1.0000) (0.9997,1.0000) (0.9996,1.0000) (0.9995,1.0000) (0.9994,1.0000) (0.9993,1.0000) (0.9992,0.9999) (0.9990,0.9999) (0.9989,0.9999) (0.9987,0.9999) (0.9984,0.9999) (0.9981,0.9998) (0.9978,0.9998) (0.9974,0.9998) (0.9970,0.9997) (0.9965,0.9997) (0.9960,0.9996) (0.9953,0.9995) (0.9946,0.9994) (0.9938,0.9993) (0.9929,0.9992) (0.9918,0.9990) (0.9906,0.9989) (0.9893,0.9987) (0.9878,0.9984) (0.9861,0.9981) (0.9842,0.9978) (0.9821,0.9974) (0.9798,0.9970) (0.9772,0.9965) (0.9744,0.9960) (0.9713,0.9953) (0.9678,0.9946) (0.9641,0.9938) (0.9599,0.9929) (0.9554,0.9918) (0.9505,0.9906) (0.9452,0.9893) (0.9394,0.9878) (0.9332,0.9861) (0.9265,0.9842) (0.9192,0.9821) (0.9115,0.9798) (0.9032,0.9772) (0.8944,0.9744) (0.8849,0.9713) (0.8749,0.9678) (0.8643,0.9641) (0.8531,0.9599) (0.8413,0.9554) (0.8289,0.9505) (0.8159,0.9452) (0.8023,0.9394) (0.7881,0.9332) (0.7734,0.9265) (0.7580,0.9192) (0.7422,0.9115) (0.7257,0.9032) (0.7088,0.8944) (0.6915,0.8849) (0.6736,0.8749) (0.6554,0.8643) (0.6368,0.8531) (0.6179,0.8413) (0.5987,0.8289) (0.5793,0.8159) (0.5596,0.8023) (0.5398,0.7881) (0.5199,0.7734) (0.5000,0.7580) (0.4801,0.7422) (0.4602,0.7257) (0.4404,0.7088) (0.4207,0.6915) (0.4013,0.6736) (0.3821,0.6554) (0.3632,0.6368) (0.3446,0.6179) (0.3264,0.5987) (0.3085,0.5793) (0.2912,0.5596) (0.2743,0.5398) (0.2578,0.5199) (0.2420,0.5000) (0.2266,0.4801) (0.2119,0.4602) (0.1977,0.4404) (0.1841,0.4207) (0.1711,0.4013) (0.1587,0.3821) (0.1469,0.3632) (0.1357,0.3446) (0.1251,0.3264) (0.1151,0.3085) (0.1056,0.2912) (0.0968,0.2743) (0.0885,0.2578) (0.0808,0.2420) (0.0735,0.2266) (0.0668,0.2119) (0.0606,0.1977) (0.0548,0.1841) (0.0495,0.1711) (0.0446,0.1587) (0.0401,0.1469) (0.0359,0.1357) (0.0322,0.1251) (0.0287,0.1151) (0.0256,0.1056) (0.0228,0.0968) (0.0202,0.0885) (0.0179,0.0808) (0.0158,0.0735) (0.0139,0.0668) (0.0122,0.0606) (0.0107,0.0548) (0.0094,0.0495) (0.0082,0.0446) (0.0071,0.0401) (0.0062,0.0359) (0.0054,0.0322) (0.0047,0.0287) (0.0040,0.0256) (0.0035,0.0228) (0.0030,0.0202) (0.0026,0.0179) (0.0022,0.0158) (0.0019,0.0139) (0.0016,0.0122) (0.0013,0.0107) (0.0011,0.0094) (0.0010,0.0082) (0.0008,0.0071) (0.0007,0.0062) (0.0006,0.0054) (0.0005,0.0047) (0.0004,0.0040) (0.0003,0.0035) (0.0003,0.0030) (0.0002,0.0026) (0.0002,0.0022) (0.0002,0.0019) (0.0001,0.0016) (0.0001,0.0013) (0.0001,0.0011) (0.0001,0.0010) (0.0001,0.0008) (0.0000,0.0007) (0.0000,0.0006) (0.0000,0.0005) (0.0000,0.0004) (0.0000,0.0003) (0.0000,0.0003) (0.0000,0.0002) (0.0000,0.0002) (0.0000,0.0002) (0.0000,0.0001) (0.0000,0.0001) (0.0000,0.0001) (0.0000,0.0001) (0.0000,0.0001) (0.0000,0.0000) (0.0000,0.0000) (0.0000,0.0000) (0.0000,0.0000) (0.0000,0.0000) (0.0000,0.0000) (0.0000,0.0000) (0.0000,0.0000) (0.0000,0.0000) (0.0000,0.0000) (0.0000,0.0000) (0.0000,0.0000) (0.0000,0.0000) (0.0000,0.0000) (0.0000,0.0000) (0.0000,0.0000) (0.0000,0.0000) (0.0000,0.0000) (0.0000,0.0000) (0.0000,0.0000) (0.0000,0.0000) (0.0000,0.0000) (0.0000,0.0000) (0.0000,0.0000) (0.0000,0.0000) (0.0000,0.0000) (0.0000,0.0000) (0.0000,0.0000) (0.0000,0.0000)}; \addlegendentry{Weak score}
\addplot[only marks, mark=*, mark size=1.8pt, forget plot] coordinates {(0.1977,0.8023)};
\node[font=\scriptsize, anchor=north west] at (axis cs:0.1977,0.8023) {A};
\addplot[only marks, mark=*, mark size=1.8pt, forget plot] coordinates {(0.0495,0.5199)};
\node[font=\scriptsize, anchor=north west] at (axis cs:0.0495,0.5199) {B};
\addplot[only marks, mark=*, mark size=1.8pt, forget plot] coordinates {(0.3264,0.5987)};
\node[font=\scriptsize, anchor=north west] at (axis cs:0.3264,0.5987) {W};
\addplot[only marks, mark=square*, mark size=1.6pt, orange!85!black, forget plot] coordinates {(0.1335,0.7224)};
\addplot[only marks, mark=square*, mark size=1.6pt, orange!85!black, forget plot] coordinates {(0.1046,0.6716)};
\node[font=\tiny, orange!85!black, anchor=west, align=left] at (axis cs:0.42,0.3) {squares: optimal cutoffs\\for N (1.11) and H (1.26)};
\end{groupplot}
\end{tikzpicture}
\caption{Biomarker Scores and Tests in the Example}
\label{fig:scores}
\begin{minipage}{\textwidth}
\vspace{0.2cm}
\footnotesize \textit{Notes:} Running example (Example~\ref{ex:running}). Panel (a): densities of the score for non-responders and, for responders, of the strong and the weak biomarker; the vertical lines mark the cutoffs of tests A and B (strong score) and of test W (weak score). Panel (b): ROC curves of the two scores, the three tests, and the optimal cutoffs of patients N and H on the strong score (Proposition~\ref{prop:cutoff}).
\end{minipage}
\end{figure}

Suppose the score has a continuous and positive density $g_1$ when treatment works ($\pi \in \Pi_f$) and $g_0$ when it does not, and the test is positive when the score exceeds the cutoff $t$. Because the score distribution depends only on whether treatment works, such cutoff tests satisfy Assumption~\ref{ass:two_region}. The sensitivity is $a(t) = \int_t^\infty g_1$ and the false-positive rate is $b(t) = \int_t^\infty g_0$. Let $\ell = g_1/g_0$ be the likelihood ratio, $p = \mu_0(\Pi_f)$, and
\begin{align*}
\eta(t) = \frac{p\,\ell(t)}{p\,\ell(t) + 1 - p}
\end{align*}
the post-test probability for a patient whose score equals the cutoff, and let $\mu(t) \equiv p\,a(t)/(p\,a(t)+(1-p)\,b(t))$ be the post-test probability after a positive result. We assume from now on that $\ell$ is strictly increasing. Then $a(t) \geq b(t)$ and $\mu(t) > \eta(t)$. Let $\mu_b(t) \equiv p\,(1-a(t))/(p\,(1-a(t))+(1-p)\,(1-b(t)))$ be the post-test probability after a negative result; we say that the test changes the decision at $t$ if $\mu(t) \geq \underline\mu > \mu_b(t)$, and we write $NB(\theta; t) \equiv p\,a(t) - (1-p)\,b(t)\,\theta/(1-\theta)$ for the net benefit of the cutoff test $t$ at the threshold $\theta$. Raising the cutoff makes positive results more conclusive but negative results less reassuring, so it moves both post-test probabilities up: the rate $\kappa(t) \equiv \mu_b'(t)/\mu'(t)$ at which the post-test probability after a negative result moves with that after a positive result is positive. Figure~\ref{fig:scores} shows the score distributions and the ROC curves of the running example.

\begin{proposition}[Ambiguity-Adjusted Positivity Cutoff]
\label{prop:cutoff}
Suppose Assumptions~\ref{ass:nondegenerate} and~\ref{ass:smooth} (stated in Appendix~\ref{app:improvements}) hold, $p < \underline\mu$, and $\ell$ is strictly increasing. Then:
\begin{itemize}
\item[(i)] At any cutoff at which the test changes the decision, raising the cutoff raises the value of testing if and only if $\eta(t) < \underline\mu$, or equivalently, if and only if $\kappa(t) < \kappa^*(t)$ for the critical rate of Appendix~\ref{app:improvements}.
\item[(ii)] If $\underline\mu$ lies in the range of $\eta$, the value of testing is maximized at the cutoff $t^*$ with $\eta(t^*) = \underline\mu$, equivalently
\begin{align*}
\ell(t^*) = \frac{1-p}{p}\cdot\frac{\underline\mu}{1-\underline\mu},
\end{align*}
and the test changes the decision at $t^*$.
\item[(iii)] If $\phi_2$ is more concave than $\phi_1$, then $t^*(\phi_2) \geq t^*(\phi_1)$, strictly under the conditions for strictness in Proposition~\ref{prop:ambiguity_aversion_threshold}.
\end{itemize}
\end{proposition}

Part (ii) is Proposition~\ref{prop:reduction} applied along the ROC curve: the optimal cutoff maximizes the net benefit at the ambiguity-adjusted threshold. The term $\ell(t^*)$ is the slope of the ROC curve at the optimal operating point. For an ambiguity-neutral patient, $\underline\mu/(1-\underline\mu)$ is the ratio of the harm of treating a patient for whom treatment does not work to the benefit of treating one for whom it does, and part (ii) is the classical rule. Ambiguity aversion replaces this ratio by $(\phi(u(c))-V^-)/(V^+-\phi(u(c)))$, which is larger, so the optimal operating point moves toward higher specificity.

\begin{figure}[htbp]
\centering
\begin{tikzpicture}
\begin{groupplot}[group style={group size=2 by 1, horizontal sep=1.6cm}, width=0.5\textwidth, height=0.42\textwidth, xmin=-1, xmax=3.5, xlabel={Positivity cutoff $t$}, label style={font=\small}, tick label style={font=\footnotesize}, title style={font=\small}, legend cell align=left, grid=major, grid style={gray!20}]
\nextgroupplot[title={(a) Value of testing}, ylabel={Value of testing (points)}, ymin=0, ymax=7, legend style={font=\scriptsize, at={(0.98,0.98)}, anchor=north east, fill=white, fill opacity=0.9, text opacity=1}, scaled y ticks=false, yticklabel style={/pgf/number format/fixed, /pgf/number format/precision=1}]
\addplot[gray!80!black, solid, very thick] coordinates {(-1.0000,0.00000) (-0.9750,0.00000) (-0.9500,0.00000) (-0.9250,0.00000) (-0.9000,0.00000) (-0.8750,0.00000) (-0.8500,0.00000) (-0.8250,0.00000) (-0.8000,0.00000) (-0.7750,0.00000) (-0.7500,0.00000) (-0.7250,0.00000) (-0.7000,0.00000) (-0.6750,0.00000) (-0.6500,0.00000) (-0.6250,0.00000) (-0.6000,0.00000) (-0.5750,0.00000) (-0.5500,0.00000) (-0.5250,0.00000) (-0.5000,0.00000) (-0.4750,0.00000) (-0.4500,0.00000) (-0.4250,0.00000) (-0.4000,0.00000) (-0.3750,0.00000) (-0.3500,0.00000) (-0.3250,0.02336) (-0.3000,0.14449) (-0.2750,0.26601) (-0.2500,0.38782) (-0.2250,0.50982) (-0.2000,0.63192) (-0.1750,0.75399) (-0.1500,0.87594) (-0.1250,0.99766) (-0.1000,1.11904) (-0.0750,1.23996) (-0.0500,1.36032) (-0.0250,1.48001) (0.0000,1.59891) (0.0250,1.71691) (0.0500,1.83390) (0.0750,1.94977) (0.1000,2.06440) (0.1250,2.17768) (0.1500,2.28951) (0.1750,2.39978) (0.2000,2.50837) (0.2250,2.61519) (0.2500,2.72013) (0.2750,2.82308) (0.3000,2.92395) (0.3250,3.02264) (0.3500,3.11906) (0.3750,3.21311) (0.4000,3.30470) (0.4250,3.39375) (0.4500,3.48018) (0.4750,3.56390) (0.5000,3.64485) (0.5250,3.72294) (0.5500,3.79812) (0.5750,3.87031) (0.6000,3.93946) (0.6250,4.00552) (0.6500,4.06842) (0.6750,4.12814) (0.7000,4.18461) (0.7250,4.23781) (0.7500,4.28771) (0.7750,4.33428) (0.8000,4.37748) (0.8250,4.41732) (0.8500,4.45376) (0.8750,4.48681) (0.9000,4.51646) (0.9250,4.54271) (0.9500,4.56557) (0.9750,4.58504) (1.0000,4.60115) (1.0250,4.61392) (1.0500,4.62336) (1.0750,4.62951) (1.1000,4.63240) (1.1250,4.63207) (1.1500,4.62856) (1.1750,4.62191) (1.2000,4.61219) (1.2250,4.59943) (1.2500,4.58371) (1.2750,4.56507) (1.3000,4.54359) (1.3250,4.51933) (1.3500,4.49236) (1.3750,4.46277) (1.4000,4.43061) (1.4250,4.39598) (1.4500,4.35895) (1.4750,4.31961) (1.5000,4.27804) (1.5250,4.23433) (1.5500,4.18857) (1.5750,4.14085) (1.6000,4.09126) (1.6250,4.03990) (1.6500,3.98685) (1.6750,3.93221) (1.7000,3.87608) (1.7250,3.81856) (1.7500,3.75972) (1.7750,3.69968) (1.8000,3.63852) (1.8250,3.57635) (1.8500,3.51325) (1.8750,3.44931) (1.9000,3.38463) (1.9250,3.31930) (1.9500,3.25341) (1.9750,3.18705) (2.0000,3.12030) (2.0250,3.05324) (2.0500,2.98597) (2.0750,2.91857) (2.1000,2.85110) (2.1250,2.78366) (2.1500,2.71631) (2.1750,2.64913) (2.2000,2.58219) (2.2250,2.51556) (2.2500,2.44929) (2.2750,2.38347) (2.3000,2.31814) (2.3250,2.25337) (2.3500,2.18920) (2.3750,2.12570) (2.4000,2.06291) (2.4250,2.00088) (2.4500,1.93965) (2.4750,1.87926) (2.5000,1.81976) (2.5250,1.76118) (2.5500,1.70356) (2.5750,1.64691) (2.6000,1.59128) (2.6250,1.53669) (2.6500,1.48316) (2.6750,1.43071) (2.7000,1.37936) (2.7250,1.32912) (2.7500,1.28001) (2.7750,1.23205) (2.8000,1.18522) (2.8250,1.13955) (2.8500,1.09504) (2.8750,1.05169) (2.9000,1.00951) (2.9250,0.96848) (2.9500,0.92860) (2.9750,0.88988) (3.0000,0.85231) (3.0250,0.81587) (3.0500,0.78055) (3.0750,0.74636) (3.1000,0.71326) (3.1250,0.68126) (3.1500,0.65033) (3.1750,0.62047) (3.2000,0.59164) (3.2250,0.56385) (3.2500,0.53706) (3.2750,0.51126) (3.3000,0.48643) (3.3250,0.46254) (3.3500,0.43959) (3.3750,0.41754) (3.4000,0.39637) (3.4250,0.37607) (3.4500,0.35661) (3.4750,0.33796) (3.5000,0.32012)};
\addlegendentry{Ambiguity neutral ($\alpha=0$)}
\addplot[blue!70!black, dashed, very thick] coordinates {(-1.0000,-0.00000) (-0.9750,-0.00000) (-0.9500,-0.00000) (-0.9250,-0.00000) (-0.9000,-0.00000) (-0.8750,-0.00000) (-0.8500,-0.00000) (-0.8250,-0.00000) (-0.8000,-0.00000) (-0.7750,-0.00000) (-0.7500,-0.00000) (-0.7250,-0.00000) (-0.7000,-0.00000) (-0.6750,-0.00000) (-0.6500,-0.00000) (-0.6250,-0.00000) (-0.6000,-0.00000) (-0.5750,-0.00000) (-0.5500,-0.00000) (-0.5250,-0.00000) (-0.5000,-0.00000) (-0.4750,-0.00000) (-0.4500,-0.00000) (-0.4250,-0.00000) (-0.4000,-0.00000) (-0.3750,-0.00000) (-0.3500,-0.00000) (-0.3250,-0.00000) (-0.3000,-0.00000) (-0.2750,-0.00000) (-0.2500,-0.00000) (-0.2250,-0.00000) (-0.2000,0.04347) (-0.1750,0.17012) (-0.1500,0.29673) (-0.1250,0.42320) (-0.1000,0.54942) (-0.0750,0.67527) (-0.0500,0.80064) (-0.0250,0.92542) (0.0000,1.04949) (0.0250,1.17274) (0.0500,1.29505) (0.0750,1.41631) (0.1000,1.53641) (0.1250,1.65522) (0.1500,1.77264) (0.1750,1.88855) (0.2000,2.00285) (0.2250,2.11542) (0.2500,2.22616) (0.2750,2.33496) (0.3000,2.44172) (0.3250,2.54633) (0.3500,2.64870) (0.3750,2.74873) (0.4000,2.84633) (0.4250,2.94141) (0.4500,3.03388) (0.4750,3.12366) (0.5000,3.21067) (0.5250,3.29483) (0.5500,3.37607) (0.5750,3.45433) (0.6000,3.52954) (0.6250,3.60165) (0.6500,3.67059) (0.6750,3.73632) (0.7000,3.79879) (0.7250,3.85797) (0.7500,3.91381) (0.7750,3.96629) (0.8000,4.01538) (0.8250,4.06107) (0.8500,4.10333) (0.8750,4.14215) (0.9000,4.17753) (0.9250,4.20947) (0.9500,4.23797) (0.9750,4.26304) (1.0000,4.28470) (1.0250,4.30296) (1.0500,4.31785) (1.0750,4.32940) (1.1000,4.33763) (1.1250,4.34259) (1.1500,4.34432) (1.1750,4.34286) (1.2000,4.33826) (1.2250,4.33058) (1.2500,4.31987) (1.2750,4.30620) (1.3000,4.28963) (1.3250,4.27022) (1.3500,4.24806) (1.3750,4.22320) (1.4000,4.19574) (1.4250,4.16574) (1.4500,4.13330) (1.4750,4.09849) (1.5000,4.06140) (1.5250,4.02212) (1.5500,3.98074) (1.5750,3.93735) (1.6000,3.89204) (1.6250,3.84491) (1.6500,3.79604) (1.6750,3.74554) (1.7000,3.69350) (1.7250,3.64001) (1.7500,3.58517) (1.7750,3.52907) (1.8000,3.47182) (1.8250,3.41350) (1.8500,3.35420) (1.8750,3.29403) (1.9000,3.23307) (1.9250,3.17142) (1.9500,3.10915) (1.9750,3.04638) (2.0000,2.98316) (2.0250,2.91961) (2.0500,2.85579) (2.0750,2.79178) (2.1000,2.72768) (2.1250,2.66355) (2.1500,2.59947) (2.1750,2.53551) (2.2000,2.47174) (2.2250,2.40823) (2.2500,2.34505) (2.2750,2.28226) (2.3000,2.21992) (2.3250,2.15808) (2.3500,2.09680) (2.3750,2.03614) (2.4000,1.97614) (2.4250,1.91684) (2.4500,1.85830) (2.4750,1.80056) (2.5000,1.74365) (2.5250,1.68760) (2.5500,1.63246) (2.5750,1.57825) (2.6000,1.52501) (2.6250,1.47275) (2.6500,1.42149) (2.6750,1.37127) (2.7000,1.32209) (2.7250,1.27398) (2.7500,1.22694) (2.7750,1.18099) (2.8000,1.13613) (2.8250,1.09238) (2.8500,1.04973) (2.8750,1.00819) (2.9000,0.96777) (2.9250,0.92845) (2.9500,0.89024) (2.9750,0.85313) (3.0000,0.81711) (3.0250,0.78219) (3.0500,0.74834) (3.0750,0.71556) (3.1000,0.68384) (3.1250,0.65317) (3.1500,0.62352) (3.1750,0.59489) (3.2000,0.56726) (3.2250,0.54061) (3.2500,0.51493) (3.2750,0.49020) (3.3000,0.46639) (3.3250,0.44349) (3.3500,0.42149) (3.3750,0.40035) (3.4000,0.38006) (3.4250,0.36059) (3.4500,0.34193) (3.4750,0.32406) (3.5000,0.30695)};
\addlegendentry{Moderate ambiguity aversion ($\alpha=0.28$)}
\addplot[orange!85!black, dashdotted, very thick] coordinates {(-1.0000,0.00000) (-0.9750,0.00000) (-0.9500,0.00000) (-0.9250,0.00000) (-0.9000,0.00000) (-0.8750,0.00000) (-0.8500,0.00000) (-0.8250,0.00000) (-0.8000,0.00000) (-0.7750,0.00000) (-0.7500,0.00000) (-0.7250,0.00000) (-0.7000,0.00000) (-0.6750,0.00000) (-0.6500,0.00000) (-0.6250,0.00000) (-0.6000,0.00000) (-0.5750,0.00000) (-0.5500,0.00000) (-0.5250,0.00000) (-0.5000,0.00000) (-0.4750,0.00000) (-0.4500,0.00000) (-0.4250,0.00000) (-0.4000,0.00000) (-0.3750,0.00000) (-0.3500,0.00000) (-0.3250,0.00000) (-0.3000,0.00000) (-0.2750,0.00000) (-0.2500,0.00000) (-0.2250,0.00000) (-0.2000,0.00000) (-0.1750,0.00000) (-0.1500,0.00000) (-0.1250,0.00000) (-0.1000,0.00000) (-0.0750,0.00000) (-0.0500,0.00000) (-0.0250,0.00000) (0.0000,0.00000) (0.0250,0.00000) (0.0500,0.00000) (0.0750,0.08472) (0.1000,0.21776) (0.1250,0.34973) (0.1500,0.48051) (0.1750,0.60997) (0.2000,0.73800) (0.2250,0.86447) (0.2500,0.98928) (0.2750,1.11230) (0.3000,1.23343) (0.3250,1.35254) (0.3500,1.46954) (0.3750,1.58431) (0.4000,1.69676) (0.4250,1.80678) (0.4500,1.91427) (0.4750,2.01914) (0.5000,2.12130) (0.5250,2.22067) (0.5500,2.31715) (0.5750,2.41068) (0.6000,2.50118) (0.6250,2.58858) (0.6500,2.67281) (0.6750,2.75382) (0.7000,2.83155) (0.7250,2.90595) (0.7500,2.97698) (0.7750,3.04459) (0.8000,3.10875) (0.8250,3.16944) (0.8500,3.22663) (0.8750,3.28029) (0.9000,3.33043) (0.9250,3.37703) (0.9500,3.42009) (0.9750,3.45961) (1.0000,3.49560) (1.0250,3.52807) (1.0500,3.55705) (1.0750,3.58256) (1.1000,3.60463) (1.1250,3.62328) (1.1500,3.63857) (1.1750,3.65052) (1.2000,3.65920) (1.2250,3.66465) (1.2500,3.66693) (1.2750,3.66610) (1.3000,3.66222) (1.3250,3.65536) (1.3500,3.64558) (1.3750,3.63298) (1.4000,3.61761) (1.4250,3.59957) (1.4500,3.57893) (1.4750,3.55578) (1.5000,3.53020) (1.5250,3.50229) (1.5500,3.47213) (1.5750,3.43982) (1.6000,3.40545) (1.6250,3.36911) (1.6500,3.33091) (1.6750,3.29092) (1.7000,3.24926) (1.7250,3.20602) (1.7500,3.16130) (1.7750,3.11518) (1.8000,3.06777) (1.8250,3.01916) (1.8500,2.96946) (1.8750,2.91874) (1.9000,2.86710) (1.9250,2.81464) (1.9500,2.76145) (1.9750,2.70761) (2.0000,2.65321) (2.0250,2.59834) (2.0500,2.54308) (2.0750,2.48751) (2.1000,2.43171) (2.1250,2.37576) (2.1500,2.31973) (2.1750,2.26370) (2.2000,2.20773) (2.2250,2.15190) (2.2500,2.09626) (2.2750,2.04088) (2.3000,1.98583) (2.3250,1.93115) (2.3500,1.87690) (2.3750,1.82313) (2.4000,1.76990) (2.4250,1.71725) (2.4500,1.66522) (2.4750,1.61385) (2.5000,1.56319) (2.5250,1.51326) (2.5500,1.46411) (2.5750,1.41575) (2.6000,1.36823) (2.6250,1.32156) (2.6500,1.27577) (2.6750,1.23088) (2.7000,1.18690) (2.7250,1.14386) (2.7500,1.10176) (2.7750,1.06062) (2.8000,1.02045) (2.8250,0.98126) (2.8500,0.94305) (2.8750,0.90582) (2.9000,0.86957) (2.9250,0.83431) (2.9500,0.80004) (2.9750,0.76675) (3.0000,0.73444) (3.0250,0.70309) (3.0500,0.67271) (3.0750,0.64329) (3.1000,0.61481) (3.1250,0.58726) (3.1500,0.56064) (3.1750,0.53493) (3.2000,0.51011) (3.2250,0.48617) (3.2500,0.46309) (3.2750,0.44087) (3.3000,0.41948) (3.3250,0.39890) (3.3500,0.37912) (3.3750,0.36012) (3.4000,0.34188) (3.4250,0.32438) (3.4500,0.30761) (3.4750,0.29154) (3.5000,0.27615)};
\addlegendentry{Higher ambiguity aversion ($\alpha=1$)}
\addplot[gray!80!black, densely dotted, forget plot] coordinates {(1.1099,0) (1.1099,7)};
\addplot[blue!70!black, densely dotted, forget plot] coordinates {(1.1510,0) (1.1510,7)};
\addplot[orange!85!black, densely dotted, forget plot] coordinates {(1.2557,0) (1.2557,7)};
\nextgroupplot[title={(b) Treatment rate at each optimal cutoff}, ylabel={Probability of a positive result}, ymin=0, ymax=0.95, legend style={font=\scriptsize, at={(0.98,0.98)}, anchor=north east, fill=white, fill opacity=0.9, text opacity=1}]
\addplot[black, thick] coordinates {(-1.0000,0.88790) (-0.9750,0.88353) (-0.9500,0.87905) (-0.9250,0.87446) (-0.9000,0.86976) (-0.8750,0.86495) (-0.8500,0.86002) (-0.8250,0.85498) (-0.8000,0.84984) (-0.7750,0.84458) (-0.7500,0.83922) (-0.7250,0.83375) (-0.7000,0.82817) (-0.6750,0.82248) (-0.6500,0.81669) (-0.6250,0.81080) (-0.6000,0.80481) (-0.5750,0.79871) (-0.5500,0.79252) (-0.5250,0.78623) (-0.5000,0.77985) (-0.4750,0.77338) (-0.4500,0.76682) (-0.4250,0.76017) (-0.4000,0.75344) (-0.3750,0.74662) (-0.3500,0.73973) (-0.3250,0.73276) (-0.3000,0.72571) (-0.2750,0.71860) (-0.2500,0.71142) (-0.2250,0.70417) (-0.2000,0.69687) (-0.1750,0.68950) (-0.1500,0.68209) (-0.1250,0.67462) (-0.1000,0.66710) (-0.0750,0.65954) (-0.0500,0.65194) (-0.0250,0.64430) (0.0000,0.63663) (0.0250,0.62893) (0.0500,0.62120) (0.0750,0.61345) (0.1000,0.60568) (0.1250,0.59789) (0.1500,0.59010) (0.1750,0.58229) (0.2000,0.57448) (0.2250,0.56666) (0.2500,0.55885) (0.2750,0.55104) (0.3000,0.54324) (0.3250,0.53544) (0.3500,0.52767) (0.3750,0.51991) (0.4000,0.51216) (0.4250,0.50445) (0.4500,0.49675) (0.4750,0.48909) (0.5000,0.48146) (0.5250,0.47385) (0.5500,0.46629) (0.5750,0.45876) (0.6000,0.45128) (0.6250,0.44383) (0.6500,0.43643) (0.6750,0.42908) (0.7000,0.42178) (0.7250,0.41452) (0.7500,0.40732) (0.7750,0.40017) (0.8000,0.39308) (0.8250,0.38604) (0.8500,0.37907) (0.8750,0.37215) (0.9000,0.36529) (0.9250,0.35849) (0.9500,0.35175) (0.9750,0.34508) (1.0000,0.33847) (1.0250,0.33193) (1.0500,0.32545) (1.0750,0.31904) (1.1000,0.31269) (1.1250,0.30641) (1.1500,0.30020) (1.1750,0.29406) (1.2000,0.28799) (1.2250,0.28198) (1.2500,0.27605) (1.2750,0.27018) (1.3000,0.26439) (1.3250,0.25866) (1.3500,0.25300) (1.3750,0.24742) (1.4000,0.24190) (1.4250,0.23646) (1.4500,0.23108) (1.4750,0.22578) (1.5000,0.22054) (1.5250,0.21538) (1.5500,0.21028) (1.5750,0.20526) (1.6000,0.20031) (1.6250,0.19542) (1.6500,0.19061) (1.6750,0.18587) (1.7000,0.18120) (1.7250,0.17659) (1.7500,0.17206) (1.7750,0.16760) (1.8000,0.16320) (1.8250,0.15888) (1.8500,0.15462) (1.8750,0.15044) (1.9000,0.14632) (1.9250,0.14228) (1.9500,0.13830) (1.9750,0.13439) (2.0000,0.13055) (2.0250,0.12678) (2.0500,0.12308) (2.0750,0.11944) (2.1000,0.11588) (2.1250,0.11238) (2.1500,0.10895) (2.1750,0.10559) (2.2000,0.10229) (2.2250,0.09907) (2.2500,0.09591) (2.2750,0.09281) (2.3000,0.08978) (2.3250,0.08682) (2.3500,0.08392) (2.3750,0.08109) (2.4000,0.07833) (2.4250,0.07563) (2.4500,0.07299) (2.4750,0.07041) (2.5000,0.06790) (2.5250,0.06546) (2.5500,0.06307) (2.5750,0.06074) (2.6000,0.05848) (2.6250,0.05628) (2.6500,0.05413) (2.6750,0.05205) (2.7000,0.05002) (2.7250,0.04806) (2.7500,0.04614) (2.7750,0.04429) (2.8000,0.04249) (2.8250,0.04074) (2.8500,0.03905) (2.8750,0.03741) (2.9000,0.03583) (2.9250,0.03429) (2.9500,0.03281) (2.9750,0.03137) (3.0000,0.02999) (3.0250,0.02865) (3.0500,0.02735) (3.0750,0.02611) (3.1000,0.02490) (3.1250,0.02375) (3.1500,0.02263) (3.1750,0.02156) (3.2000,0.02052) (3.2250,0.01953) (3.2500,0.01858) (3.2750,0.01766) (3.3000,0.01678) (3.3250,0.01593) (3.3500,0.01512) (3.3750,0.01435) (3.4000,0.01361) (3.4250,0.01289) (3.4500,0.01221) (3.4750,0.01156) (3.5000,0.01094)};
\addlegendentry{$\Pr(\text{positive})$}
\addplot[only marks, mark=*, mark size=2.2pt, gray!80!black] coordinates {(1.1099,0.3102)};
\addlegendentry{$\alpha=0$: $t^*=1.11$, rate $0.31$}
\addplot[only marks, mark=*, mark size=2.2pt, blue!70!black] coordinates {(1.1510,0.3000)};
\addlegendentry{$\alpha=0.28$: $t^*=1.15$, rate $0.30$}
\addplot[only marks, mark=*, mark size=2.2pt, orange!85!black] coordinates {(1.2557,0.2747)};
\addlegendentry{$\alpha=1$: $t^*=1.26$, rate $0.27$}
\end{groupplot}
\end{tikzpicture}
\caption{The Optimal Positivity Cutoff and the Treatment Rate}
\label{fig:cutoff}
\begin{minipage}{\textwidth}
\vspace{0.2cm}
\footnotesize \textit{Notes:} Running example (Example~\ref{ex:running}) with the strong score, distributed $N(1.7,1)$ for responders and $N(0,1)$ for non-responders, and ambiguity attitudes $\psi_\alpha$ with $\alpha = 0, 0.28, 1$ (patients N, M, H). Panel (a) plots the value of testing, in percentage points of the probability of recovery, against the cutoff $t$; the vertical dotted lines mark the optimal cutoffs of Proposition~\ref{prop:cutoff}, which coincide with the numerical maxima. Panel (b) plots the probability of a positive result against the cutoff and marks each patient's optimal cutoff; it equals the treatment rate whenever the test changes the decision.
\end{minipage}
\end{figure}
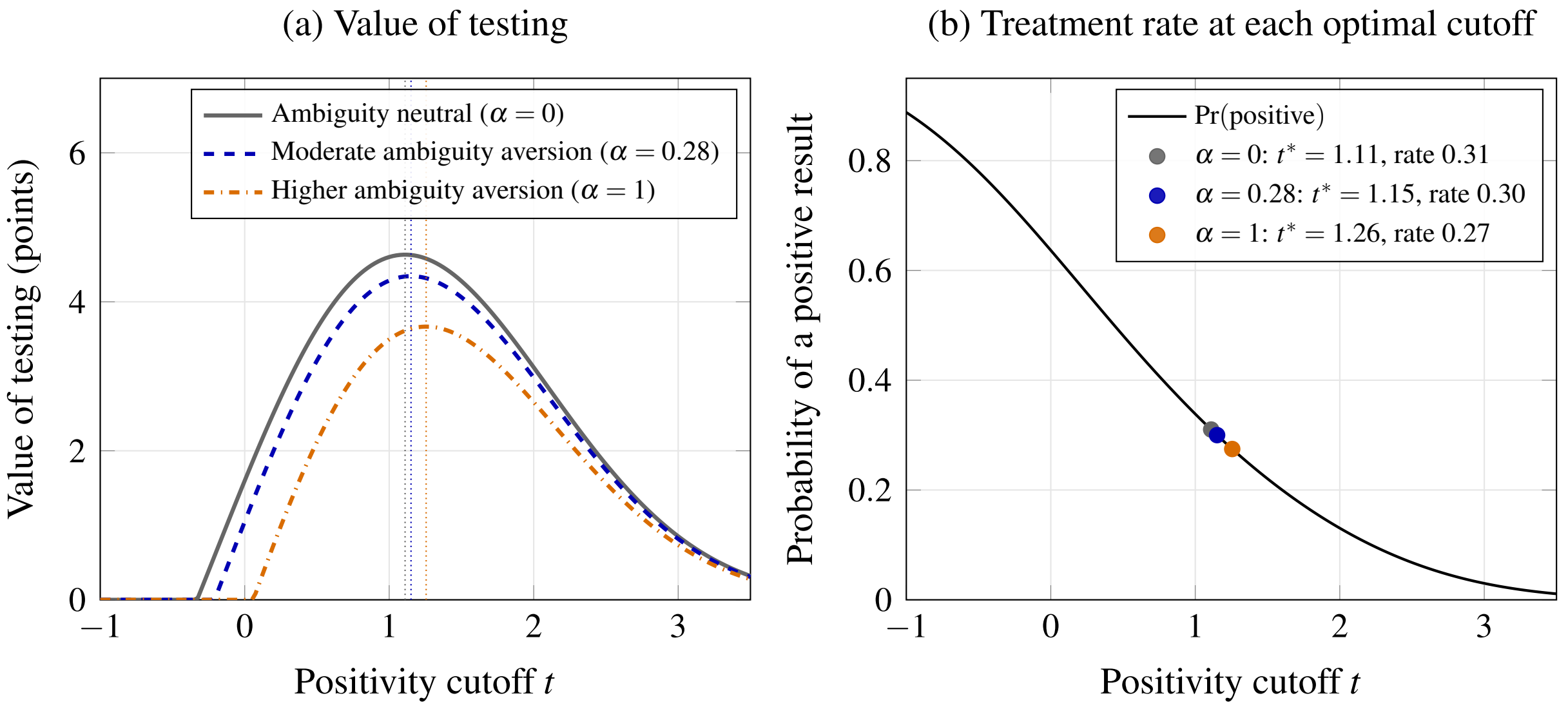

Figure~\ref{fig:cutoff}(a) plots the value of testing against the cutoff of the strong score in the running example. The optimal cutoff rises from $1.11$ for patient N to $1.15$ for patient M and $1.26$ for patient H. For the ambiguity-averse patients, low cutoffs yield no value at all: a positive result is not strong enough to raise the post-test probability above their threshold, so the result never changes their decision. A common cutoff calibrated for an ambiguity-neutral patient is therefore too lenient for ambiguity-averse ones, and for sufficiently ambiguity-averse patients a positive result at that cutoff does not lead to treatment. Section~\ref{sec:flags} asks what a common cutoff does when patients differ.

\subsection{More Ambiguity-Averse Patients Prefer More Specific Tests}
\label{sec:ranking}

\begin{proposition}[More Ambiguity-Averse Patients Prefer More Specific Tests]
\label{prop:test_ranking}
Let $A = (a_A, b_A)$ and $B = (a_B, b_B)$ be two tests that satisfy Assumption~\ref{ass:two_region}, with $a_A > a_B$ and $b_A > b_B$, so that $A$ is more sensitive and $B$ is more specific. Fix the first-order utility and the prior. Then there is $\hat\mu \in [p, 1)$ such that a patient with threshold $\underline\mu \in (p,1)$ weakly prefers $B$ to $A$ if and only if $\underline\mu \geq \hat\mu$. Consequently, if $\phi_2$ is more concave than $\phi_1$ and a patient with $\phi_1$ weakly prefers $B$ to $A$, so does a patient with $\phi_2$.
\end{proposition}

The proof is a single-crossing argument: the difference between the net benefits of $A$ and $B$ is linear and decreasing in the odds of the threshold, so a higher threshold, which puts more weight on false positives, favors the test with fewer of them. In the running example, tests A and B are two cutoffs of the same strong score (Figure~\ref{fig:scores}), A the more sensitive and B the more specific. Their net benefits cross at $\hat\mu = 0.45$ (Figure~\ref{fig:intro}(b)): patients N and M prefer test A, and patient H prefers test B. With binary outcomes and shared beliefs, Proposition~\ref{prop:risk_drops_out} below implies that expected-utility patients never disagree about the two tests, whereas patients with different ambiguity attitudes can.

\subsection{Other Changes in a Test}
\label{sec:other_changes}

Not every change in a test is a move along its ROC curve. Adding a confirmatory test or combining biomarkers changes both post-test probabilities in other ways, and Appendix~\ref{app:improvements} characterizes which such changes raise the value of testing: changes that pull the two post-test probabilities apart always do, and changes that raise both do so only below a closed-form critical rate, which rises with ambiguity aversion (Corollaries~\ref{cor:non_monotonicity_conditions} and~\ref{cor:kappa_star_aversion}). The critical rate itself does not require ambiguity aversion; ambiguity enters only through the threshold. In the running example, test A has a critical rate of $0.79$ at patient N's threshold.

\section{A Lenient Common Cutoff Moves Only the Least Ambiguity-Averse Patients}
\label{sec:flags}
\label{sec:treatment_rate}

Screening programs usually report a positive or a negative result at a single cutoff that is common to all patients, and many patients with a positive result do not follow up. This section asks what separates patients who share beliefs, who acts on a positive result at a common cutoff, and what a common cutoff costs.

\subsection{What Separates Patients Who Share Beliefs}
\label{sec:binary}

When patients share beliefs about efficacy, which differences in their preferences make them disagree about tests and cutoffs? Under expected utility with general health outcomes, risk attitudes do, because the treatment threshold depends on the utility of each outcome. This section shows that with binary outcomes risk attitudes drop out, and only ambiguity attitudes remain.

\begin{proposition}[Risk Attitudes Drop Out with Binary Outcomes]
\label{prop:risk_drops_out}
Suppose health outcomes are binary (Definition~\ref{def:binary}) and Assumption~\ref{ass:nondegenerate} holds, and let $\bar q^{+} \equiv \mathbb{E}_{\mu_0}[q_\pi(f) \mid \pi \in \Pi_f]$ and $\bar q^{-} \equiv \mathbb{E}_{\mu_0}[q_\pi(f) \mid \pi \notin \Pi_f]$. Then:
\begin{itemize}
\item[(i)] The set $\Pi_f = \{\pi \in \Pi : q_\pi(f) \geq q_0\}$ does not depend on $(u,\phi)$, and every expected-utility patient has the threshold $\underline\mu = (q_0 - \bar q^{-})/(\bar q^{+} - \bar q^{-})$, whatever her first-order utility $u$. Hence all expected-utility patients who share the prior $\mu_0$ have the same optimal cutoff and rank all tests satisfying Assumption~\ref{ass:two_region} in the same way.
\item[(ii)] The threshold, the optimal cutoff, and the ranking of such tests of a smooth ambiguity patient depend on $(u,\phi)$ only through $\psi$. If $\psi_2 = k \circ \psi_1$ for a strictly increasing and concave $k$, then $\underline\mu(\psi_2) \geq \underline\mu(\psi_1)$, strictly if $k$ is strictly concave and $\underline\mu(\psi_1) < 1$.
\end{itemize}
\end{proposition}

Part (i) holds because an expected-utility patient who faces binary outcomes cares only about the probability of success, so the curvature of $u$, which measures risk aversion over richer outcomes, has no bite. Part (ii) says that an ambiguity-averse patient is described by a single function of the probability of success and that ambiguity aversion raises her threshold. Together they imply that among patients who share beliefs about a binary outcome, any difference in thresholds, and therefore in optimal cutoffs and in the ranking of tests, comes from ambiguity attitudes. Proposition~\ref{prop:test_ranking} gives the direction of the disagreement.

Two boundaries matter. With outcomes that are not binary, the expected-utility threshold depends on $u$, so risk attitudes also separate patients; Proposition~\ref{prop:risk_drops_out}(ii) then holds for patients with a common $u$, and Proposition~\ref{prop:test_ranking} is unchanged. Patients with different priors also disagree, so the separation is specific to ambiguity attitudes only when beliefs are shared. Within these boundaries, disagreement among patients who share beliefs about a binary outcome is a signature of ambiguity attitudes, which gives a testable prediction: among patients with the same post-test probability, the decision to follow up after a positive result should vary with measured ambiguity aversion but not with measured risk aversion. The experimental finding that ambiguity attitudes are heterogeneous across subjects \citep{CKM_2018} suggests that this source of disagreement is not small.

\subsection{Who Acts on a Positive Result}
\label{sec:who_acts}

In Japan's health checkup program, 16.6 percent of examinees were referred to specific health guidance in fiscal year 2024, and 28.9 percent of those referred completed it \citep{MHLW_2024}; among working-age men in a large employment-based insurance plan who were assigned to the guidance, only 15.9 percent received it in fiscal year 2017 \citep{FIIT_2020}. Many factors contribute to these figures, including time costs, and the model does not attempt to explain them quantitatively. It identifies one mechanism, ambiguity about the efficacy of the follow-up intervention, through which a positive result can fail to move patients to act.

Consider a test that satisfies Assumption~\ref{ass:two_region} and induces a distribution of post-test probabilities $\{\mu(\Pi_f \mid s)\}_{s \in S}$ with cumulative distribution function $G$ on $[0,1]$. The distribution $G$ is a property of the test and the prior and does not depend on the patient's ambiguity attitude $\phi$. A patient with attitude $\phi$ is treated if and only if $\mu(\Pi_f \mid s) \geq \underline{\mu}(\phi)$, so the treatment rate is
\begin{equation}
\Phi(\phi) \equiv \Pr[\mu(\Pi_f \mid s) \geq \underline{\mu}(\phi)] = 1 - G(\underline{\mu}(\phi)^-).
\end{equation}

\begin{proposition}[Treatment Rate and Ambiguity Aversion]
\label{prop:participation_rate_ambiguity}
Suppose Assumptions~\ref{ass:nondegenerate} and~\ref{ass:two_region} hold. If $\phi_2$ is more concave than $\phi_1$, then $\Phi(\phi_2) \leq \Phi(\phi_1)$, with strict inequality if and only if $G$ places positive probability on $[\underline{\mu}(\phi_1), \underline{\mu}(\phi_2))$.
\end{proposition}

With heterogeneous ambiguity attitudes, the share of patients with a positive result who proceed to treatment is the share whose threshold lies at or below the post-test probability after a positive result. Figure~\ref{fig:cutoff}(b) shows the corresponding effect of the cutoff: at each patient's own optimal cutoff, the treatment rate falls from $0.31$ for patient N to $0.30$ for patient M and $0.27$ for patient H. The next corollary states which patients a positive result moves when the cutoff is common.

\begin{corollary}[Who Acts on a Positive Result]
\label{cor:who_follows}
Suppose that patients share the first-order utility, the prior, and the score densities of Section~\ref{sec:cutoff}, and that each patient $i$ has a threshold $\underline\mu_i$ with $p < \underline\mu_i < 1$. At a common cutoff $t$, patient $i$ treats after a positive result if and only if $\mu(t) \geq \underline\mu_i$, and her value of testing is zero if and only if $\mu(t) \leq \underline\mu_i$. Hence a positive result at $t$ moves exactly the patients whose thresholds do not exceed the post-test probability $\mu(t)$ that it conveys, and the share of all tested patients who are treated is the probability of a positive result times the population share of these patients.
\end{corollary}

A common cutoff therefore sorts patients by their thresholds. This is the interval of \citet{FH_2026a} read across patients: for a given test, the value of testing is positive exactly for the patients whose thresholds lie between the post-test probabilities after a negative and after a positive result. A lenient cutoff, one below the patients' own optimal cutoffs, conveys a modest post-test probability and moves only the patients with the lowest thresholds. In the running example, a positive result of test W, which uses the weak biomarker and a low cutoff, raises the probability that the drug works to $0.44$. This moves patients N and M, whose thresholds are $0.40$ and $0.42$, but not patient H, whose threshold is $0.46$; test W is worth $0.82$ and $0.47$ percentage points of recovery probability to the first two patients and nothing to the third. A program that refers patients for follow-up at a lenient common cutoff thus produces partial follow-up even when every patient acts optimally, and the patients who do not follow up are the most ambiguity averse.

\subsection{The Best Common Cutoff}
\label{sec:best_cutoff}

Suppose that patients $i = 1, \dots, n$, with population weights $w_i > 0$, share the first-order utility $u$, the prior, and the score densities of Section~\ref{sec:cutoff}, and differ in their ambiguity attitudes $\phi_i$ and hence in their thresholds $\underline\mu_i$, with $p < \underline\mu_i < 1$ and each $\underline\mu_i$ in the range of $\eta$. Let $v_i(t)$ denote patient $i$'s value of testing at the cutoff $t$ and $t_i^*$ her optimal cutoff (Proposition~\ref{prop:cutoff}). We measure welfare by the total value of testing, $\sum_i w_i v_i(t)$. Each $v_i$ is the patient's own valuation before the test, which equals the expected value of her valuations after the result, so the criterion respects patients' ambiguity attitudes and coincides with the expected interim criterion; with binary outcomes and the normalization $u(x_0) = 0$ and $u(x_1) = 1$, it adds up probabilities of success.

\begin{proposition}[Common Cutoffs]
\label{prop:uniform_cutoff}
Under the assumptions above:
\begin{itemize}
\item[(i)] A cutoff that maximizes $\sum_i w_i v_i(t)$ exists, and every such cutoff lies in $[\min_i t_i^*, \max_i t_i^*]$.
\item[(ii)] Suppose there are two types, $N$ and $H$, with $\underline\mu_N < \underline\mu_H$, and let $\beta$ be the population share of type $H$, so that $w_H = \beta$ and $w_N = 1 - \beta$. Suppose that a positive result at $t_N^*$ does not move type $H$, $\mu(t_N^*) < \underline\mu_H$, and let $t_H^0$ be the cutoff with $\mu(t_H^0) = \underline\mu_H$. Let $L \equiv v_N(t_N^*) - v_N(t_H^0)$ and $\bar\beta \equiv L/(L + v_H(t_H^*))$. Then $L > 0$, and if $\beta \leq \bar\beta$, the unique maximizing cutoff is $t_N^*$ and $v_H(t_N^*) = 0$.
\end{itemize}
\end{proposition}

Part (i) says that even the best common cutoff is a compromise among the patients' own cutoffs, because each patient's value of testing rises toward her own cutoff and falls beyond it. Part (ii) says that the compromise can be lopsided: when ambiguity-averse patients are a minority, the best common cutoff serves the ambiguity-neutral majority, and if a positive result at that cutoff is too weak to move the ambiguity-averse, they receive no value from testing. At the levels of ambiguity aversion in the running example this requires a very weak biomarker. In the running example with patients N and H, a positive result of the strong score at patient N's optimal cutoff also moves patient H, who obtains 99 percent of her maximal value there, and with the weak score she obtains 78 percent. Only for a score distributed $N(0.4,1)$ for responders does part (ii) apply: $\bar\beta = 0.10$, the total value is maximized at patient N's cutoff for every share of patient H below about $0.41$, and patient H receives no value from testing. The condition $\beta \leq \bar\beta$ is sufficient, not necessary. A common cutoff that leaves ambiguity-averse patients unmoved is therefore more likely to be a lenient cutoff, set below the patients' own optimal cutoffs, than the best common cutoff.

\begin{remark}[An Outcome-Based Criterion]
\label{rem:outcome_criterion}
Health technology assessment often evaluates screening by expected health outcomes rather than by patients' own valuations. Suppose that the planner evaluates outcomes with ambiguity-neutral expected utility under the shared prior, while each patient follows a positive result if and only if $\mu(t) \geq \underline\mu_i$. In the two-type setting of Proposition~\ref{prop:uniform_cutoff}(ii) with type $N$ ambiguity neutral, the planner's objective is proportional to $J(t) = \big[(1-\beta)\,\mathbf{1}\{\mu(t) \geq \underline\mu_N\} + \beta\,\mathbf{1}\{\mu(t) \geq \underline\mu_H\}\big]\,NB(\underline\mu_N; t)$, with $NB(\cdot\,;t)$ as in Section~\ref{sec:cutoffs_sub}. Every maximizer of $J$ is $t_N^*$ or $t_H^0$, and the planner chooses $t_H^0$ if and only if $\beta \geq \beta_c \equiv 1 - NB(\underline\mu_N; t_H^0)/NB(\underline\mu_N; t_N^*)$ (proof in Appendix~\ref{app:proofs}). With the score $N(0.4,1)$ above, $\beta_c \approx 0.03$ and $t_H^0 = 1.44$: the outcome-based planner tightens the cutoff so that even a small ambiguity-averse minority follows up. These patients are then exactly indifferent between treatment and no treatment, so by their own valuation they still gain nothing from testing.
\end{remark}

\subsection{Reporting the Score}
\label{sec:report}

Under either criterion, the ambiguity-averse patients receive no value of their own from such a common cutoff, and the reason is that a binary result discards information.

\begin{corollary}[Reporting the Score]
\label{cor:report_score}
Under the assumptions of Proposition~\ref{prop:uniform_cutoff}, if the score itself is reported instead of a positive or negative result, each patient $i$ treats if and only if the post-test probability at her score is at least $\underline\mu_i$, and her value of testing is $v_i(t_i^*)$. The loss from a common cutoff $t$, $\sum_i w_i[v_i(t_i^*) - v_i(t)]$, is non-negative, and its minimum over $t$ is zero if and only if all patients have the same threshold.
\end{corollary}

With a score that satisfies Assumption~\ref{ass:two_region}, the score is worth exactly as much as the patient's own optimal cutoff, because her decision depends only on whether the post-test probability at her score exceeds her threshold. Programs that report the measured value of a biomarker, or graded results with several cutoffs, therefore let ambiguity-averse patients apply their own stricter cutoffs. With binary outcomes and shared beliefs, the gain from reporting the score is positive only if ambiguity attitudes differ (Proposition~\ref{prop:risk_drops_out}).

Low follow-up after a positive result therefore need not reflect information avoidance or a failure to act on information. It is what a lenient common cutoff delivers to patients whose thresholds lie above the post-test probability that a positive result conveys.

\section{Discussion}
\label{sec:discussion}

\subsection{Assumptions and Interpretation}
\label{sec:assumptions}

Four assumptions drive the results. First, tests update only the second-order belief, and ambiguity attitudes apply to the efficacy models rather than to the test result. In the medical setting this describes predictive information well (Section~\ref{sec:why_second_order}), and it makes testing never harmful ex ante (Corollary~\ref{cor:jensen} and Remark~\ref{rem:ex_ante_plan}); if ambiguity attitudes also applied to the test result itself, as in \citet{HPR_2014}, a costless test could be refused. It also turns the patient's problem into an expected-utility problem on the space of efficacy models, which is why the classical threshold criteria carry over (Proposition~\ref{prop:reduction}). Second, the two-region assumption describes a test by one sensitivity and one false-positive rate; Appendix~\ref{app:robustness} shows that the sign of the marginal effect in Appendix~\ref{app:improvements} survives tests that also discriminate within each set of efficacy models. Third, the consequences of not treating do not depend on the efficacy model, although they may be risky (Remark~\ref{rem:risky_status_quo}). This assumption drives the direction of Proposition~\ref{prop:ambiguity_aversion_threshold}, and through it every comparative-statics result in ambiguity aversion. Fourth, Section~\ref{sec:flags} uses binary outcomes to separate ambiguity attitudes from risk attitudes and to add up values across patients; with richer outcomes, the net-benefit and cutoff results are unchanged, but risk attitudes also move the threshold.

The interpretation of $\phi$ also matters for welfare. If $\phi$ describes a preference over the reliability of evidence, the patients' own valuations of Section~\ref{sec:best_cutoff} are the natural welfare criterion; if it instead describes a failure to reduce compound risks about a known share of responders, the outcome-based criterion of Remark~\ref{rem:outcome_criterion} is more natural. The predictions about follow-up do not depend on this choice, but the welfare cost of a common cutoff does. Magnitudes also matter: at the levels of ambiguity aversion in the running example, which are conservative (Section~\ref{sec:threshold}), the best common cutoff leaves ambiguity-averse patients with no value only when the biomarker predicts efficacy very weakly, whereas a lenient common cutoff does so for moderate biomarkers as well (Section~\ref{sec:flags}).

The non-monotonicity in Appendix~\ref{app:improvements} does not contradict Blackwell's ordering of tests. Blackwell's theorem compares entire tests through the garbling order, while Corollary~\ref{cor:non_monotonicity_conditions} studies how the value of testing changes along a path of tests; a stricter cutoff is a movement along the ROC curve, not a garbling (Appendix~\ref{app:blackwell}).

\subsection{Implications for Health Insurance and Preventive Care}
\label{sec:insurance}

Screening and the follow-up it triggers are often provided through health insurance, with a referral cutoff common to all enrollees, the insured patients of our model. In Japan's program, introduced in 2008, examinees are assigned to the specific health guidance by nationally uniform criteria, such as a waist circumference of 85 cm or more for men together with at least one cardiovascular risk factor, and the insurer contacts those assigned \citep{FIIT_2020}. The welfare criteria of Section~\ref{sec:best_cutoff} can therefore be read as those of an insurer that chooses a common referral cutoff for its enrollees, and Proposition~\ref{prop:uniform_cutoff} and Corollary~\ref{cor:report_score} describe the trade-off it faces. A common cutoff is simple to administer, but when enrollees' thresholds differ, as they do among enrollees who share beliefs about a binary outcome but differ in ambiguity attitudes, it cannot serve all enrollees at once, and a lenient cutoff leaves the most ambiguity-averse enrollees with no value from screening.

Insurance also determines what following up costs the enrollee. The next remark adds an out-of-pocket cost of following up, measured in the probability of success that the enrollee would give up to avoid paying it.

\begin{remark}[Copayments]
\label{rem:copayment}
Suppose health outcomes are binary (Definition~\ref{def:binary}), Assumptions~\ref{ass:nondegenerate} and~\ref{ass:two_region} hold, and treatment costs the patient $\tau$ under every efficacy model, so that after the result $s$ she evaluates treatment by $\int_\Pi \psi(q_\pi(f) - \tau)\,d\mu(\pi \mid s)$, where $q_\pi(f) - \tau \in [0,1]$ for every $\pi \in \Pi$; a negative $\tau$ is a payment to the patient. Keep the sets $\Pi_f$ and $\Pi \setminus \Pi_f$ of Definition~\ref{def:pi_f}, defined without the copayment, and let $V^{+}(\tau)$ and $V^{-}(\tau)$ be the expectations of $\psi(q_\pi(f) - \tau)$ under the prior conditional on these sets, so that $V^{\pm}(0) = V^{\pm}$. If $V^{+}(\tau) \geq \psi(q_0)$, the patient treats if and only if $\mu(\Pi_f \mid s) \geq \underline\mu(\tau)$, where
\begin{align*}
\underline\mu(\tau) = \frac{\psi(q_0) - V^{-}(\tau)}{V^{+}(\tau) - V^{-}(\tau)},
\end{align*}
and $\underline\mu(\tau) < 0$ means that she treats after every result. If $\tau < \tau'$, $\underline\mu(\tau) \geq 0$, and $V^{+}(\tau') \geq \psi(q_0)$, then $\underline\mu(\tau') > \underline\mu(\tau)$; the condition $\underline\mu(\tau) \geq 0$ holds whenever $\tau \geq 0$. For $\psi_\alpha$, $\underline\mu(\tau)$ is strictly increasing in $\tau$ and equals the threshold of Definition~\ref{def:mu_bar}, computed with the same sets $\Pi_f$ and $\Pi \setminus \Pi_f$, of the same patient without a copayment when not treating succeeds with probability $q_0 + \tau$ (proof in Appendix~\ref{app:proofs}).
\end{remark}

For $\psi_\alpha$, a copayment thus works like an improvement in the outcome of not treating; in general it raises every enrollee's threshold, so lowering it weakly raises follow-up. It does not, however, close the gap between thresholds that ambiguity aversion creates. In the running example, at the margin, each percentage point of copayment raises the threshold by $2.00$ percentage points for patient N and by $2.08$ points for patient H, so a change in the copayment shifts the thresholds almost in parallel. Even when follow-up is free, patient H's threshold is $0.46$; bringing it down to patient N's $0.40$ would require paying patient H the equivalent of $2.9$ percentage points of recovery probability for following up, and $4.9$ points for patient H$^*$ ($\alpha = 1.79$), whose ambiguity aversion matches the median ambiguity premium in \citet{CKM_2018} (Appendix~\ref{app:calibration}). Low follow-up after a positive result can therefore persist after insurance has removed the financial barrier to follow-up. What restores the value of screening for ambiguity-averse enrollees is the information they receive: the score rather than a positive or negative result (Corollary~\ref{cor:report_score}).

Copayments also mark a boundary of Proposition~\ref{prop:risk_drops_out}. A copayment measured in the probability of success depends on how much the enrollee values money relative to health, so enrollees who share beliefs and ambiguity attitudes but differ in income can face different thresholds at the same copayment. The separation of Proposition~\ref{prop:risk_drops_out} therefore holds among enrollees for whom the copayment has the same value, and in particular when follow-up is free. This gives insurers a practical diagnostic: if follow-up stays low among enrollees for whom it is free and who receive similar post-test probabilities, lowering prices is unlikely to raise it, and the differences in follow-up point to differences in beliefs or in ambiguity attitudes, which call for a change in how results are reported.

The model does not describe the insurance contract itself. It has no premium, no choice of coverage, and no moral hazard or adverse selection, and the insurer's objective is either the total value of testing to its enrollees or the outcome-based criterion of Remark~\ref{rem:outcome_criterion}. Combining ambiguity about efficacy with these features is a natural next step. For example, if more ambiguity-averse individuals also bought more coverage, they would be insured more but follow up less, and selection on ambiguity attitudes would interact with the choice of the referral cutoff.

\subsection{Relation to the Closest Literature}
\label{sec:closest}

Table~\ref{tab:comparison} compares the paper with the closest work. Relative to the expected-utility theory of treatment thresholds, ROC analysis, and decision curve analysis, we replace the threshold by its ambiguity-adjusted counterpart and show that it governs the value of testing, the cutoff, and the ranking of tests. Relative to existing work on ambiguity in medical decisions, which studies whether to treat, to vaccinate, or to take a test, we keep testing weakly valuable and ask how tests should be evaluated and reported for patients who differ in ambiguity attitudes.

\begin{table}[htbp]
\centering
\caption{Comparison with the Closest Literature}
\label{tab:comparison}
\footnotesize
\begin{tabular}{>{\raggedright\arraybackslash}p{3.2cm}>{\raggedright\arraybackslash}p{5.2cm}>{\raggedright\arraybackslash}p{6.0cm}}
\toprule
Paper & Question & Main conclusion \\
\midrule
\citet{PK_1975,PK_1980}; \citet{M_1978} & When to treat, and where to set a test's cutoff, under expected utility & Treat above a threshold probability; the optimal cutoff equates the post-test probability at the cutoff with that threshold \\
\citet{VE_2006} & Comparison of tests and prediction models across threshold probabilities & Net benefit: the rate of true positives minus the rate of false positives weighted by the odds of the threshold \\
\citet{BBE_2013} & Treatment choice under diagnostic and therapeutic ambiguity & Ambiguity aversion raises the propensity to treat under diagnostic ambiguity and lowers it under therapeutic ambiguity \\
\citet{SF_2022} & Testing and test-treatment thresholds under diagnostic and therapeutic ambiguity & Ambiguity aversion shifts the thresholds for testing; under therapeutic ambiguity it lowers the tolerance for treatment failure \\
\citet{HPR_2014} & Take-up of genetic tests under ambiguity & A costless test that leaves the decision unchanged is not taken \\
\citet{FS_2024} & Value of and demand for genetic tests under ambiguity & Ambiguity aversion can raise demand at low priors; information avoidance arises when ambiguity aversion applies only after the information \\
\citet{CP_2021} & Vaccination under ambiguity about the vaccine and about the disease & Ambiguity about the vaccine's efficacy or side effects lowers vaccination; ambiguity about the disease can raise or lower it \\
This paper & How ambiguity about efficacy changes the evaluation, cutoff, and reporting of tests & The value of testing is governed by the net benefit at an ambiguity-adjusted threshold; with binary outcomes, only ambiguity attitudes separate patients who share beliefs; a lenient common cutoff moves only the least ambiguity-averse patients; reporting the score restores the value of testing for every patient \\
\bottomrule
\end{tabular}
\end{table}

\section{Conclusion}
\label{sec:conclusion}

When the efficacy of treatment is ambiguous, the threshold criteria of medical decision making remain valid with an ambiguity-adjusted threshold, and the design question becomes whose threshold a test is built for. The value of a test is governed by its net benefit at that threshold, ambiguity-averse patients need stricter cutoffs and prefer more specific tests, and with binary outcomes only ambiguity attitudes separate patients who share beliefs. A lenient common cutoff therefore moves only the least ambiguity-averse patients, whereas reporting the score serves every patient at her own threshold. Where screening and follow-up are insured, lowering copayments lowers every patient's threshold but, in the running example, shifts the thresholds almost in parallel; what restores the value of screening to ambiguity-averse patients is reporting the score, which lets each patient act at her own threshold.

Our analysis assumes that the consequences of not treating do not depend on which efficacy model is correct. When the ambiguity concerns the patient's own risk type rather than the efficacy of treatment, not treating is itself exposed to ambiguity, treatment can serve as a hedge, and the effect of ambiguity aversion on the threshold can reverse, as \citet{BBE_2013} show for diagnostic ambiguity and \citet{CP_2021} for ambiguity about the disease in vaccination decisions. Extending the analysis to this case, in which this independence fails, is the main open problem the paper leaves. A second open question concerns sequential testing, in which a screening test is followed by a confirmatory test: if second-order beliefs are updated in a dynamically consistent but non-consequentialist way, the order of the tests can matter \citep{FH_2026b}.

The model also suggests empirical tests. Among patients with the same post-test probability of a binary outcome, follow-up after a positive result should fall with ambiguity aversion but not with risk aversion, and follow-up among ambiguity-averse patients should rise when programs report graded results instead of a single positive or negative result. Measuring ambiguity attitudes alongside health checkup data would test both predictions. The same logic applies wherever an ambiguous signal reported at a fixed threshold guides a binary protective action, such as evacuation decisions based on weather warnings.

\appendix
\section{Proofs}
\label{app:proofs}

\subsection{Proof of Lemma~\ref{lem:v_plus_minus}}
By Definition~\ref{def:pi_f}, every $\pi\in\Pi_f$ satisfies $\mathbb{E}_\pi[u\circ f]\geq u(c)$; since $\phi$ is strictly increasing, $\phi(\mathbb{E}_\pi[u\circ f])\geq\phi(u(c))$ for every such $\pi$. Taking the expectation over $\mu$ conditional on $\Pi_f$ (well defined since $\mu(\Pi_f)>0$ by Assumption~\ref{ass:nondegenerate}),
\begin{align*}
V^+ = \mathbb{E}_\mu\big[\phi(\mathbb{E}_\pi[u\circ f])\mid \pi\in\Pi_f\big] \geq \phi(u(c)).
\end{align*}
Symmetrically, every $\pi\notin\Pi_f$ satisfies $\mathbb{E}_\pi[u\circ f]<u(c)$, hence $\phi(\mathbb{E}_\pi[u\circ f])<\phi(u(c))$. Taking the expectation over $\mu$ conditional on $\Pi\setminus\Pi_f$ (well defined since $\mu(\Pi_f)<1$), the integrand is strictly below the constant $\phi(u(c))$ on a set of full conditional measure, so
\begin{align*}
V^- = \mathbb{E}_\mu\big[\phi(\mathbb{E}_\pi[u\circ f])\mid \pi\notin\Pi_f\big] < \phi(u(c)).
\end{align*}
Combining the two displays, $V^+ \geq \phi(u(c)) > V^-$. \qed

\subsection{Proof of Proposition~\ref{prop:ambiguity_aversion_threshold}}
For $i=1,2$, write $V^\pm_{i}$ for the conditional values computed with $\phi_i$, and let $q_i\equiv\underline\mu(\phi_i)$ solve $qV^+_{i}+(1-q)V^-_{i}=\phi_i(u(c))$. By Lemma~\ref{lem:v_plus_minus} applied to $\phi_i$, $V^+_{i}>V^-_{i}$, so $D_i(q)\equiv qV^+_{i}+(1-q)V^-_{i}-\phi_i(u(c))$ is strictly increasing in $q$ with $D_i(q_i)=0$. Hence $q_2\geq q_1$ if and only if $D_2(q_1)\leq 0$, and $q_2>q_1$ if and only if $D_2(q_1)<0$.

By Definition~\ref{def:more_concave}, $\phi_2=k\circ\phi_1$ for some strictly increasing concave $k$. Jensen's inequality, applied to $\mu$ conditional on $\Pi_f$ and conditional on $\Pi\setminus\Pi_f$ (both non-null under Assumption~\ref{ass:nondegenerate}), gives
\begin{align*}
V^+_{2} = \mathbb{E}_\mu\big[k(\phi_1(\mathbb{E}_\pi[u\circ f]))\mid\pi\in\Pi_f\big] \leq k(V^+_{1}), \qquad V^-_{2} \leq k(V^-_{1}).
\end{align*}
Using the concavity of $k$ once more, now for the two-point mixture with weights $q_1$ and $1-q_1$,
\begin{align*}
q_1V^+_{2} + (1-q_1)V^-_{2} &\leq q_1k(V^+_{1}) + (1-q_1)k(V^-_{1}) \\
&\leq k\big(q_1V^+_{1}+(1-q_1)V^-_{1}\big) = k(\phi_1(u(c))) = \phi_2(u(c)).
\end{align*}
Hence $D_2(q_1)\leq 0$, which yields $\underline\mu(\phi_2)\geq\underline\mu(\phi_1)$.

For strictness, suppose $k$ is strictly concave and $q_1<1$; then $0<q_1<1$, because $q_1>0$ by Lemma~\ref{lem:v_plus_minus}. Since $V^+_{1}\neq V^-_{1}$ (Lemma~\ref{lem:v_plus_minus}) and both weights $q_1$ and $1-q_1$ are strictly positive, the second inequality in the last display is strict by strict concavity of $k$. Hence $D_2(q_1)<0$ and $\underline\mu(\phi_2)>\underline\mu(\phi_1)$. No variation of $\mathbb{E}_\pi[u\circ f]$ within $\Pi_f$ or within $\Pi\setminus\Pi_f$ is needed; such variation only makes the first step strict as well. \qed

\subsection{Proof of Lemma~\ref{lem:vstar_convex}}
For each fixed $f\in F$, the map $\nu\mapsto \mathbb{E}_\nu[\phi(\mathbb{E}_\pi[u\circ f])] = \sum_{\pi\in\Pi}\nu(\pi)\,\phi(\mathbb{E}_\pi[u\circ f])$ (using Assumption~\ref{ass:finite_pi}) is linear, hence convex, in $\nu\in\Delta(\Pi)$. The pointwise maximum of a finite family of convex functions is convex, and $V^*(\nu)=\max_{f\in F}\mathbb{E}_\nu[\phi(\mathbb{E}_\pi[u\circ f])]$ is such a maximum over the finite set $F$. Hence $V^*$ is convex on $\Delta(\Pi)$. \qed

\subsection{Proof of Corollary~\ref{cor:jensen}}
By Bayes' rule, $\sigma(s)\mu(\pi\mid s) = \mu_0(\pi)\,\sigma(s\mid\pi)$ for every $\pi\in\Pi$ and $s\in S$; summing over $s\in S$ gives $\sum_{s}\sigma(s)\mu(\pi\mid s) = \mu_0(\pi)$, that is, $\mathbb{E}_s[\mu(\cdot\mid s)]=\mu_0$ as elements of $\Delta(\Pi)$. Since $V^*$ is convex (Lemma~\ref{lem:vstar_convex}), Jensen's inequality gives
\begin{align*}
V((S,\sigma)) = \mathbb{E}_s\big[V^*(\mu(\cdot\mid s))\big] \geq V^*\big(\mathbb{E}_s[\mu(\cdot\mid s)]\big) = V^*(\mu_0). \tag*{$\square$}
\end{align*}

\subsection{Proof of Corollary~\ref{cor:reoptimize}}
Since $f_0\in F$ is feasible under every posterior,
\begin{align*}
V^*(\mu(\cdot\mid s)) = \max_{f\in F}\mathbb{E}_{\mu(\cdot\mid s)}[\phi(\mathbb{E}_\pi[u\circ f])] \geq \mathbb{E}_{\mu(\cdot\mid s)}[\phi(\mathbb{E}_\pi[u\circ f_0])]
\end{align*}
for every $s\in S$. \qed

\subsection{Proof of Proposition~\ref{prop:reduction}}
Let $\sigma_+ \equiv \sigma(s_{\text{pos}}) = p\,a + (1-p)\,b$ be the probability of a positive result. By Bayes' rule and Assumption~\ref{ass:two_region}, the posterior probability of $\Pi_f$ after a positive result is $\mu = p\,a/\sigma_+$, and within $\Pi_f$ and within $\Pi\setminus\Pi_f$ the posterior is proportional to the prior, so the conditional values remain $V^+$ and $V^-$. After a negative result, the posterior probability of $\Pi_f$ is $\mu_b = p(1-a)/(1-\sigma_+)$; since $a \geq b$, $\mu_b \leq p < \underline\mu$, so she does not treat. Hence
\begin{align*}
V((S,\sigma)) - \phi(u(c)) = \max\big\{\sigma_+\,[\mu V^+ + (1-\mu)V^- - \phi(u(c))],\, 0\big\}.
\end{align*}
Using $\sigma_+\mu = p\,a$, $\sigma_+(1-\mu) = (1-p)\,b$, $V^+ - \phi(u(c)) = (1-\underline\mu)(V^+-V^-)$, and $\phi(u(c)) - V^- = \underline\mu\,(V^+-V^-)$, which follow from Definition~\ref{def:mu_bar},
\begin{align*}
\sigma_+\,[\mu V^+ + (1-\mu)V^- - \phi(u(c))] &= p\,a\,(V^+-\phi(u(c))) - (1-p)\,b\,(\phi(u(c))-V^-) \\
&= (V^+-\phi(u(c)))\Big[p\,a - (1-p)\,b\,\frac{\underline\mu}{1-\underline\mu}\Big],
\end{align*}
which gives Equation \eqref{eq:reduction}, since $\phi(u(c)+v) = V((S,\sigma))$ and $V^+ - \phi(u(c)) > 0$ when $\underline\mu < 1$. For the consequence, $\Pi_f$ and $p$ depend only on $(f, u, c)$ and the prior; given these, the value of each test is a strictly increasing function of $\max\{NB(\underline\mu), 0\}$ with the same factor $V^+ - \phi(u(c))$ for all tests, so the ranking of tests depends only on $\underline\mu$. \qed

\subsection{Proof of Proposition~\ref{prop:partial_derivatives}}
Define
\begin{align*}
H(\mu,\sigma,v)\equiv \phi(u(c)+v) - \sigma[\mu V^++(1-\mu)V^-] - (1-\sigma)\phi(u(c)),
\end{align*}
so that Equation \eqref{eq:implicit_v} reads $H(\mu,\sigma,v)=0$. Under Assumption~\ref{ass:smooth}, $H$ is continuously differentiable with $\partial H/\partial v = \phi'(u(c)+v) \neq 0$, so the implicit function theorem gives
\begin{align*}
\frac{\partial v}{\partial\mu} = -\frac{\partial H/\partial\mu}{\partial H/\partial v}, \qquad \frac{\partial v}{\partial \sigma} = -\frac{\partial H/\partial \sigma}{\partial H/\partial v}.
\end{align*}
Direct computation gives
\begin{align*}
\frac{\partial H}{\partial\mu} = -\sigma(V^+-V^-), \qquad \frac{\partial H}{\partial \sigma} = -\big[\mu V^++(1-\mu)V^- - \phi(u(c))\big],
\end{align*}
which yields \eqref{eq:partial_mu} and \eqref{eq:partial_sigma}. By Lemma~\ref{lem:v_plus_minus}, $V^+-V^->0$; since $\sigma>0$ and $\phi'>0$, $\partial v/\partial\mu>0$. Because the test changes the decision, the numerator of $\partial v/\partial\sigma$ is non-negative, so $\partial v/\partial\sigma\geq0$. \qed

\subsection{Proof of Lemma~\ref{lemma:total_diff}}
Totally differentiating Equation \eqref{eq:martingale} at fixed $\mu_0$ gives
\begin{align*}
0 = (\mu-\mu_b)\,d\sigma + \sigma\, d\mu + (1-\sigma)\, d\mu_b.
\end{align*}
Since $\mu>\mu_b$, solving for $d\sigma$ gives Equation \eqref{eq:d_sigma}. Setting $d\mu_b=0$ gives $d\sigma=-\sigma\,d\mu/(\mu-\mu_b)<0$ whenever $d\mu>0$. \qed

\subsection{Proof of Proposition~\ref{prop:net_effect}}
From Definition~\ref{def:mu_bar}, $\underline\mu(V^+-V^-) = \phi(u(c))-V^-$, so for any $\mu$,
\begin{equation}
\label{eq:appendix_identity}
\mu V^++(1-\mu)V^- - \phi(u(c)) = (V^+-V^-)(\mu-\underline\mu).
\end{equation}
By the chain rule, Proposition~\ref{prop:partial_derivatives}, \eqref{eq:appendix_identity}, and Lemma~\ref{lemma:total_diff},
\begin{align*}
dv\cdot\phi'(u(c)+v) &= \sigma(V^+-V^-)\,d\mu + (V^+-V^-)(\mu-\underline\mu)\,d\sigma \\
&= \sigma(V^+-V^-)\,d\mu - (V^+-V^-)(\mu-\underline\mu)\cdot\frac{\sigma\,d\mu+(1-\sigma)\,d\mu_b}{\mu-\mu_b} \\
&= \frac{V^+-V^-}{\mu-\mu_b}\Big[\sigma(\underline\mu-\mu_b)\,d\mu - (\mu-\underline\mu)(1-\sigma)\,d\mu_b\Big],
\end{align*}
which is Equation \eqref{eq:net_tradeoff}. Setting $d\mu_b=0$ gives \eqref{eq:net_tradeoff_special}; since $\mu_b<\underline\mu\leq\mu$, $V^+-V^->0$, $\sigma>0$, $\phi'>0$, and $\mu-\mu_b>0$, the right-hand side is strictly positive whenever $d\mu>0$. \qed

\subsection{Proof of Corollary~\ref{cor:non_monotonicity_conditions}}
By Proposition~\ref{prop:net_effect}, for $d\mu>0$ and $d\mu_b=\kappa\,d\mu$,
\begin{align*}
\operatorname{sign}(dv) = \operatorname{sign}\Big(\sigma(\underline\mu-\mu_b) - (\mu-\underline\mu)(1-\sigma)\kappa\Big).
\end{align*}
Since $\mu>\underline\mu$ and $\sigma<1$, $(\mu-\underline\mu)(1-\sigma)>0$, and dividing through gives $dv>0 \iff \kappa<\kappa^*$ and $dv<0 \iff \kappa>\kappa^*$. Because $\underline\mu-\mu_b>0$, $\mu-\underline\mu>0$, and $\sigma\in(0,1)$, the numerator and denominator of \eqref{eq:kappa_star} are strictly positive and finite, so $\kappa^*\in(0,\infty)$. \qed

\subsection{Proof of Corollary~\ref{cor:kappa_star_aversion}}
Write $\kappa^*(\underline\mu) = \frac{\sigma}{1-\sigma}\cdot\frac{\underline\mu-\mu_b}{\mu-\underline\mu}$ with $(\mu,\mu_b,\sigma)$ fixed. By the quotient rule,
\begin{align*}
\frac{d}{d\underline\mu}\left(\frac{\underline\mu-\mu_b}{\mu-\underline\mu}\right) = \frac{(\mu-\underline\mu)+(\underline\mu-\mu_b)}{(\mu-\underline\mu)^2} = \frac{\mu-\mu_b}{(\mu-\underline\mu)^2},
\end{align*}
which gives Equation \eqref{eq:kappa_star_dmu_bar}. Since $\sigma\in(0,1)$ and $\mu>\mu_b$, the derivative is strictly positive on $(\mu_b,\mu)$, so $\kappa^*(\cdot)$ is strictly increasing there. By Proposition~\ref{prop:ambiguity_aversion_threshold}, $\underline\mu(\phi_2)\geq\underline\mu(\phi_1)$; composing with the strictly increasing map $\kappa^*(\cdot)$ gives $\kappa^*(\phi_2)\geq\kappa^*(\phi_1)$, strictly whenever $\underline\mu(\phi_2)>\underline\mu(\phi_1)$. \qed

\subsection{Proof of Proposition~\ref{prop:cutoff}}
Let $\sigma(t)=p\,a(t)+(1-p)\,b(t)$ be the probability of a positive result, and let $\mu(t)=p\,a(t)/\sigma(t)$ and $\mu_b(t)=p\,(1-a(t))/(1-\sigma(t))$ be the post-test probabilities after a positive and a negative result.

\textit{Step 1 (monotonicity).} Because $\ell$ is strictly increasing, $a(t)=\int_t^\infty \ell\,g_0 > \ell(t)\,b(t)$ and $1-a(t)=\int_{-\infty}^t \ell\,g_0 < \ell(t)\,(1-b(t))$. Hence
\begin{align*}
\frac{d}{dt}\ln\frac{a(t)}{b(t)} &= \frac{g_0(t)}{b(t)}\Big(1-\frac{\ell(t)\,b(t)}{a(t)}\Big) > 0, \\
\frac{d}{dt}\ln\frac{1-a(t)}{1-b(t)} &= \frac{g_0(t)}{1-b(t)}\Big(\frac{\ell(t)\,(1-b(t))}{1-a(t)}-1\Big) > 0,
\end{align*}
so $\mu(t)$ and $\mu_b(t)$ are strictly increasing in $t$. The same two inequalities give $\mu(t)>\eta(t)>\mu_b(t)$, since $\eta(t)/(1-\eta(t)) = p\,\ell(t)/(1-p)$, $\mu(t)/(1-\mu(t)) = p\,a(t)/((1-p)\,b(t))$, and $\mu_b(t)/(1-\mu_b(t)) = p\,(1-a(t))/((1-p)\,(1-b(t)))$.

\textit{Step 2 (part (i)).} Let $T=\{t:\mu(t)\geq\underline\mu>\mu_b(t)\}$ be the set of cutoffs at which the test changes the decision; by Step 1 it is an interval. For $t\in T$, Assumption~\ref{ass:two_region} holds because the score distribution depends only on whether $\pi\in\Pi_f$, and $\sigma\mu=p\,a$ and $\sigma(1-\mu)=(1-p)\,b$ give
\begin{align*}
V(t) &= \sigma(t)\big[\mu(t)V^++(1-\mu(t))V^-\big]+(1-\sigma(t))\phi(u(c)) \\
&= \phi(u(c)) + p\,a(t)\big(V^+-\phi(u(c))\big) - (1-p)\,b(t)\big(\phi(u(c))-V^-\big).
\end{align*}
Since $a'=-g_1$ and $b'=-g_0$,
\begin{align*}
V'(t) &= (1-p)\,g_0(t)\big(\phi(u(c))-V^-\big) - p\,g_1(t)\big(V^+-\phi(u(c))\big) \\
&= g_0(t)\big(V^+-\phi(u(c))\big)\Big[(1-p)\frac{\underline\mu}{1-\underline\mu} - p\,\ell(t)\Big],
\end{align*}
where we used $(\phi(u(c))-V^-)/(V^+-\phi(u(c)))=\underline\mu/(1-\underline\mu)$, which follows from Definition~\ref{def:mu_bar} (and $\underline\mu<1$, since $\mu(t)<1$ and $\mu(t)\geq\underline\mu$ on $T$). Because $x\mapsto x/(1-x)$ is strictly increasing and $\eta(t)/(1-\eta(t))=p\,\ell(t)/(1-p)$, $V'(t)$ has the sign of $\underline\mu-\eta(t)$. The value of testing $v=\phi^{-1}(V)-u(c)$ is a strictly increasing transformation of $V$, which proves the first equivalence in (i). By Step 1, $d\mu/dt>0$, so Corollary~\ref{cor:non_monotonicity_conditions} applies along the path $t\mapsto(\mu(t),\mu_b(t),\sigma(t))$ with $\kappa(t)=\mu_b'(t)/\mu'(t)$, which gives the second equivalence.

\textit{Step 3 (part (ii)).} Since $g_0$ and $g_1$ are continuous and $\ell$ is strictly increasing, $\pi$ is continuous and strictly increasing; as $\underline\mu$ lies in its range, there is a unique $t^*$ with $\eta(t^*)=\underline\mu$. By Step 1, $\mu(t^*)>\underline\mu>\mu_b(t^*)$, so $t^*\in T$, and by Step 2, $V$ increases on $T$ to the left of $t^*$ and decreases to its right. Outside $T$, either $\mu(t)<\underline\mu$, in which case both results lead to no treatment and $V(t)=\phi(u(c))$, or $\mu_b(t)\geq\underline\mu$, which is impossible because then $p=\sigma\mu+(1-\sigma)\mu_b\geq\underline\mu$, contradicting $p<\underline\mu$. Since $V(t^*)>\phi(u(c))$, $t^*$ maximizes $V$, and hence $v$, over all cutoffs. The condition $\eta(t^*)=\underline\mu$ is equivalent to $p\,\ell(t^*)/(1-p)=\underline\mu/(1-\underline\mu)$.

\textit{Step 4 (part (iii)).} The functions $\ell$ and $\pi$ and the set $\Pi_f$ do not depend on $\phi$. By Proposition~\ref{prop:ambiguity_aversion_threshold}, $\underline\mu(\phi_2)\geq\underline\mu(\phi_1)$, strictly under its strictness conditions, and since $\pi$ is strictly increasing, $t^*(\phi_2)=\pi^{-1}(\underline\mu(\phi_2))\geq\pi^{-1}(\underline\mu(\phi_1))=t^*(\phi_1)$, with strict inequality in the strict case. \qed

\subsection{Proof of Proposition~\ref{prop:risk_drops_out}}
With binary outcomes, $\mathbb{E}_\pi[u\circ f] = u(x_0) + \Delta\,q_\pi(f)$ with $\Delta \equiv u(x_1) - u(x_0) > 0$, and not treating has expected utility $u(x_0) + \Delta\,q_0$ under every model. Hence $\mathbb{E}_\pi[u\circ f] \geq u(c)$ if and only if $q_\pi(f) \geq q_0$, which proves that $\Pi_f$ does not depend on $(u,\phi)$.

(i) If $\phi$ is affine, $\phi(x) = \lambda_0 + \lambda_1 x$ with $\lambda_1 > 0$, then $V^\pm = \lambda_0 + \lambda_1(u(x_0) + \Delta\,\bar q^{\pm})$ and $\phi(u(c)) = \lambda_0 + \lambda_1(u(x_0) + \Delta\,q_0)$, so Definition~\ref{def:mu_bar} gives $\underline\mu = (q_0 - \bar q^-)/(\bar q^+ - \bar q^-)$, which does not depend on $u$ or on $(\lambda_0, \lambda_1)$. By Lemma~\ref{lem:v_plus_minus}, $\bar q^- < q_0 \leq \bar q^+$, so the expression is well defined. Since $\Pi_f$, $p$, and $\underline\mu$ are common to all expected-utility patients who share $\mu_0$, so are the optimal cutoff (Proposition~\ref{prop:cutoff}) and the ranking of tests (Proposition~\ref{prop:reduction}).

(ii) The evaluations $\phi(\mathbb{E}_\pi[u\circ f]) = \psi(q_\pi(f))$ and $\phi(u(c)) = \psi(q_0)$ depend on $(u,\phi)$ only through $\psi$, and so do $V^\pm$, $\underline\mu$, and, by Propositions~\ref{prop:reduction} and~\ref{prop:cutoff}, the optimal cutoff and the ranking of tests. For the comparative statics, the proof of Proposition~\ref{prop:ambiguity_aversion_threshold} applies verbatim with $\phi_i(\mathbb{E}_\pi[u\circ f])$ replaced by $\psi_i(q_\pi(f))$ and $\phi_i(u(c))$ by $\psi_i(q_0)$, since it uses only that $\psi_2 = k\circ\psi_1$ with $k$ strictly increasing and concave. \qed

\subsection{Proof of Proposition~\ref{prop:test_ranking}}
Write $NB_j(\theta) = p\,a_j - (1-p)\,b_j\,\theta/(1-\theta)$ for $j = A, B$ and $\theta \in (p,1)$. By Proposition~\ref{prop:reduction}, the patient weakly prefers $B$ to $A$ if and only if $\max\{NB_A(\underline\mu),0\} \leq \max\{NB_B(\underline\mu),0\}$, that is, if and only if $\underline\mu \in U_1 \cup U_2$ with $U_1 \equiv \{\theta : NB_A(\theta) \leq 0\}$ and $U_2 \equiv \{\theta : NB_A(\theta) \leq NB_B(\theta)\}$. Both $NB_A$ and $NB_A - NB_B = p(a_A - a_B) - (1-p)(b_A - b_B)\,\theta/(1-\theta)$ are continuous and strictly decreasing in $\theta$, because $b_A > 0$ and $b_A > b_B$. Hence $U_1$ and $U_2$ are relatively closed upper sets of $(p,1)$, and so is their union. The union is non-empty because $NB_A(\theta) \to -\infty$ as $\theta \to 1$. Setting $\hat\mu \equiv \inf(U_1 \cup U_2) \in [p,1)$, the patient weakly prefers $B$ if and only if $\underline\mu \geq \hat\mu$. If $\phi_2$ is more concave than $\phi_1$, then $\underline\mu(\phi_2) \geq \underline\mu(\phi_1)$ by Proposition~\ref{prop:ambiguity_aversion_threshold}, which gives the last statement. \qed

\subsection{Proof of Proposition~\ref{prop:participation_rate_ambiguity}}
Since $\Pi_f$ depends only on $(f,u,c)$ and not on $\phi$, $G$ does not depend on $\phi$. By Proposition~\ref{prop:ambiguity_aversion_threshold}, $\underline\mu(\phi_2)\geq\underline\mu(\phi_1)$. Since $q\mapsto 1-G(q^-)$ is weakly decreasing,
\begin{align*}
\Phi(\phi_2) = 1-G(\underline\mu(\phi_2)^-) \leq 1-G(\underline\mu(\phi_1)^-) = \Phi(\phi_1),
\end{align*}
with strict inequality exactly when $G(\underline\mu(\phi_2)^-) > G(\underline\mu(\phi_1)^-)$, that is, when $G$ places positive probability on $[\underline\mu(\phi_1),\underline\mu(\phi_2))$. \qed

\subsection{Proof of Corollary~\ref{cor:who_follows}}
By Step 1 of the proof of Proposition~\ref{prop:cutoff}, $\mu(t) > \mu_b(t)$, and $p = \sigma(t)\mu(t) + (1-\sigma(t))\mu_b(t)$ with $\sigma(t) \in (0,1)$, so $\mu_b(t) < p < \underline\mu_i$: a negative result never leads to treatment, and a positive result leads to treatment if and only if $\mu(t) \geq \underline\mu_i$. By Proposition~\ref{prop:reduction}, $v_i(t) = 0$ if and only if $NB(\underline\mu_i; t) \equiv p\,a(t) - (1-p)\,b(t)\,\underline\mu_i/(1-\underline\mu_i) \leq 0$, that is, if and only if $\mu(t)/(1-\mu(t)) = p\,a(t)/((1-p)\,b(t)) \leq \underline\mu_i/(1-\underline\mu_i)$, which holds if and only if $\mu(t) \leq \underline\mu_i$. Every patient faces the same probability $\sigma(t)$ of a positive result, so the share of tested patients who are treated is $\sigma(t)$ times the population share of patients with $\underline\mu_i \leq \mu(t)$. \qed

\subsection{Proof of Proposition~\ref{prop:uniform_cutoff}}
\textit{Step 1 (shape of $v_i$).} Fix patient $i$ and write $NB(\underline\mu_i; t) \equiv p\,a(t) - (1-p)\,b(t)\,\underline\mu_i/(1-\underline\mu_i)$. By Proposition~\ref{prop:reduction}, $v_i(t) = \phi_i^{-1}\big(\phi_i(u(c)) + (V_i^+ - \phi_i(u(c)))\max\{NB(\underline\mu_i; t),0\}\big) - u(c)$ is a strictly increasing function of $\max\{NB(\underline\mu_i; t),0\}$, and $v_i(t) = 0$ if and only if $NB(\underline\mu_i; t) \leq 0$. Since $a' = -g_1$ and $b' = -g_0$, $\frac{d}{dt}NB(\underline\mu_i; t) = g_0(t)\,[(1-p)\,\underline\mu_i/(1-\underline\mu_i) - p\,\ell(t)]$, which is positive for $t < t_i^*$ and negative for $t > t_i^*$ because $\eta$ is strictly increasing and $\eta(t_i^*) = \underline\mu_i$. Moreover, $NB(\underline\mu_i; t) \to 0$ as $t \to \infty$, so $NB(\underline\mu_i; \cdot) > 0$ on $[t_i^*, \infty)$, and $NB(\underline\mu_i; t) \to p - (1-p)\,\underline\mu_i/(1-\underline\mu_i) < 0$ as $t \to -\infty$ because $p < \underline\mu_i$. Hence there is $t_i^0 < t_i^*$ such that $v_i = 0$ on $(-\infty, t_i^0]$, $v_i$ is strictly increasing on $[t_i^0, t_i^*]$, and $v_i$ is strictly decreasing on $[t_i^*, \infty)$. Since $NB(\underline\mu_i; t) > 0$ exactly when $\mu(t) > \underline\mu_i$, $t_i^0$ is the cutoff at which $\mu(t_i^0) = \underline\mu_i$.

\textit{Step 2 (part (i)).} Let $\underline t = \min_i t_i^*$ and $\bar t = \max_i t_i^*$. For $t < \underline t$, every $v_i$ is weakly increasing on $[t, \underline t]$ and the patient with $t_i^* = \underline t$ has $v_i(t) < v_i(\underline t)$ if $t \geq t_i^0$, and $v_i(t) = 0 < v_i(\underline t)$ otherwise; hence $\sum_i w_i v_i(t) < \sum_i w_i v_i(\underline t)$. Symmetrically, $\sum_i w_i v_i(t) < \sum_i w_i v_i(\bar t)$ for $t > \bar t$. The total value is continuous, so it attains its maximum on the compact interval $[\underline t, \bar t]$, and every maximizer lies in this interval.

\textit{Step 3 (part (ii)).} Since $\mu$ is strictly increasing (proof of Proposition~\ref{prop:cutoff}, Step 1) and $\mu(t_N^*) < \underline\mu_H$, $t_H^0 > t_N^*$, and $t_H^0$ exists because $\mu$ is continuous with $\mu(t)\to p$ as $t\to-\infty$ and $\mu(t)\to\sup_t\eta(t)$ as $t\to\infty$, while $p<\underline\mu_H<\sup_t\eta(t)$ because $\underline\mu_H$ lies in the range of $\eta$. By Step 1, $v_N$ is strictly decreasing on $[t_N^*, \infty)$, so $L > 0$, and $v_H(t) = 0$ for $t \leq t_H^0$, in particular $v_H(t_N^*) = 0$. For $t < t_H^0$, the total value is $(1-\beta)\,v_N(t) \leq (1-\beta)\,v_N(t_N^*)$, with equality only at $t = t_N^*$. For $t \geq t_H^0$, $v_N(t) \leq v_N(t_H^0) = v_N(t_N^*) - L$ and $v_H(t) \leq v_H(t_H^*)$, so the total value is at most $(1-\beta)(v_N(t_N^*) - L) + \beta\,v_H(t_H^*)$, which is at most $(1-\beta)\,v_N(t_N^*)$ if and only if $\beta\,v_H(t_H^*) \leq (1-\beta)\,L$, that is, if and only if $\beta \leq \bar\beta$; moreover this bound is never attained, because equality would require $v_N(t) = v_N(t_H^0)$ and $v_H(t) = v_H(t_H^*)$, that is, $t = t_H^0$ and $t = t_H^*$, while $v_H(t_H^0) = 0 < v_H(t_H^*)$ by Step 1. Hence $t_N^*$ is the unique maximizer when $\beta \leq \bar\beta$. \qed

\subsection{Proof of the Claims in Remark~\ref{rem:outcome_criterion}}
With $\phi_N$ affine, the planner's expected-utility gain from treating a patient who follows a positive result is $(V_N^+ - \phi_N(u(c)))\,NB(\underline\mu_N; t)$ by the computation in the proof of Proposition~\ref{prop:reduction}, so the objective is proportional to $J(t)$. By Step 1 of the proof of Proposition~\ref{prop:uniform_cutoff}, $\mathbf{1}\{\mu(t) \geq \underline\mu_N\} = \mathbf{1}\{t \geq t_N^0\}$ and $\mathbf{1}\{\mu(t) \geq \underline\mu_H\} = \mathbf{1}\{t \geq t_H^0\}$, with $t_N^0 < t_N^* < t_H^0$. On $[t_N^0, t_H^0)$, $J = (1-\beta)\,NB(\underline\mu_N; t)$ is maximized at $t_N^*$; on $[t_H^0, \infty)$, $J = NB(\underline\mu_N; t)$ is strictly decreasing because $t_H^0 > t_N^*$, so it is maximized at $t_H^0$; and $J = 0$ for $t < t_N^0$. Comparing $(1-\beta)\,NB(\underline\mu_N; t_N^*)$ with $NB(\underline\mu_N; t_H^0)$ gives the threshold $\beta_c$. The maximum on $[t_H^0, \infty)$ is attained because a patient who is indifferent follows a positive result; under a strict rule the supremum would not be attained. At $t_H^0$, $\mu(t_H^0) = \underline\mu_H$, so type $H$ is indifferent after a positive result and $v_H(t_H^0) = 0$. \qed

\subsection{Proof of Corollary~\ref{cor:report_score}}
Under Assumption~\ref{ass:two_region} for every cutoff, the score $z$ changes only the probability of $\Pi_f$, to $\eta(z)$, and leaves $V_i^\pm$ unchanged, so patient $i$ treats after observing $z$ if and only if $\eta(z) \geq \underline\mu_i$, that is, if and only if $z \geq t_i^*$, because $\eta$ is strictly increasing. Her decision rule is therefore the cutoff rule at $t_i^*$, and her value of testing is $v_i(t_i^*)$. Since $v_i(t_i^*) \geq v_i(t)$ for every $t$, the loss is non-negative. By Step 1 of the proof of Proposition~\ref{prop:uniform_cutoff}, $t_i^*$ is the unique maximizer of $v_i$, so the loss at $t$ is zero if and only if $t = t_i^*$ for all $i$, which is possible if and only if all $t_i^*$ coincide, that is, if and only if all $\underline\mu_i$ are equal. \qed

\subsection{Proof of the Claims in Remark~\ref{rem:copayment}}

Write $m = \mu(\Pi_f \mid s)$. Under Assumption~\ref{ass:two_region}, the result changes only the probability of $\Pi_f$ and leaves the conditional distributions within $\Pi_f$ and $\Pi \setminus \Pi_f$ unchanged, so the patient's evaluation of treatment after the result $s$ is $\mathcal{W}_\tau(m) \equiv m V^{+}(\tau) + (1-m) V^{-}(\tau)$; both conditional expectations are well defined by Assumption~\ref{ass:nondegenerate}. Every model in $\Pi_f$ satisfies $q_\pi(f) \geq q_0$ and every model outside it satisfies $q_\pi(f) < q_0$, so, because $\psi$ is strictly increasing, $V^{+}(\tau) \geq \psi(q_0 - \tau) > V^{-}(\tau)$. Hence $\mathcal{W}_\tau$ is strictly increasing in $m$, and when $V^{+}(\tau) \geq \psi(q_0)$, the patient treats if and only if $m \geq \underline\mu(\tau)$, where $\underline\mu(\tau) \leq 1$ solves $\mathcal{W}_\tau(\underline\mu(\tau)) = \psi(q_0)$. If $\tau \geq 0$, then $V^{-}(\tau) < \psi(q_0 - \tau) \leq \psi(q_0)$, so $\underline\mu(\tau) > 0$. Now let $\tau < \tau'$ with $\underline\mu(\tau) \geq 0$ and $V^{+}(\tau') \geq \psi(q_0)$. Each $V^{\pm}$ is strictly decreasing in $\tau$ and $m = \underline\mu(\tau)$ lies in $[0,1]$, so $\mathcal{W}_{\tau'}(m) < \mathcal{W}_\tau(m) = \psi(q_0)$; since $\mathcal{W}_{\tau'}$ is strictly increasing, $\underline\mu(\tau') > \underline\mu(\tau)$.

For $\psi_\alpha$ with $\alpha > 0$, $\psi_\alpha(q - \tau) = (1 - e^{\alpha\tau} e^{-\alpha q})/\alpha$. Let $E^{+} = \mathbb{E}_{\mu_0}[e^{-\alpha q_\pi(f)} \mid \pi \in \Pi_f]$ and $E^{-} = \mathbb{E}_{\mu_0}[e^{-\alpha q_\pi(f)} \mid \pi \notin \Pi_f]$, so that $E^{-} > E^{+}$. Then
\begin{align*}
\underline\mu(\tau) = \frac{e^{\alpha\tau} E^{-} - e^{-\alpha q_0}}{e^{\alpha\tau}(E^{-} - E^{+})} = \frac{E^{-} - e^{-\alpha(q_0 + \tau)}}{E^{-} - E^{+}},
\end{align*}
which is strictly increasing in $\tau$ and equals the threshold of Definition~\ref{def:mu_bar}, computed with the same sets, of the patient without a copayment when not treating succeeds with probability $q_0 + \tau$. For $\alpha = 0$, $\underline\mu(\tau) = (q_0 + \tau - \bar q^{-})/(\bar q^{+} - \bar q^{-})$, which has the same properties. \qed

\subsection{Proof of Corollary~\ref{cor:participation_rate_refinement}}
By Lemma~\ref{lemma:total_diff} with $d\mu_b=\kappa\,d\mu$,
\begin{align*}
d\sigma = -\frac{\sigma+(1-\sigma)\kappa}{\mu-\mu_b}\,d\mu.
\end{align*}
Since $d\mu>0$ and $\mu-\mu_b>0$, $d\sigma$ has the sign of $-(\sigma+(1-\sigma)\kappa)$, which is negative whenever $\kappa>-\sigma/(1-\sigma)$, in particular whenever $\kappa\geq0$, and positive only if $\kappa<-\sigma/(1-\sigma)$. \qed

\section{Which Test Changes Raise the Value of Testing}
\label{app:improvements}
\label{sec:improvements}

Proposition~\ref{prop:reduction} compares tests; we now ask how the value of testing responds to a small change in a test. Write $\mu \equiv \mu(\Pi_f \mid s_{\text{pos}})$ and $\mu_b \equiv \mu(\Pi_f \mid s_{\text{neg}})$ for the post-test probabilities and $\sigma \equiv \sigma(s_{\text{pos}})$ for the probability of a positive result, and suppose that the test changes the decision, $\mu \geq \underline{\mu} > \mu_b$. Under Assumption~\ref{ass:two_region}, the value of testing $v = v(\mu, \sigma)$ is defined by
\begin{equation}
\label{eq:implicit_v}
\phi(u(c) + v) = \sigma \left[ \mu V^+ + (1 - \mu) V^- \right] + (1 - \sigma) \phi(u(c)).
\end{equation}

\paragraph*{\textsf{Marginal Effects}}
\begin{assumption}[Smoothness]
\label{ass:smooth}
$u$ and $\phi$ are continuously differentiable, with $u' > 0$ and $\phi' > 0$.
\end{assumption}

\begin{proposition}[Partial Effects of a Test]
\label{prop:partial_derivatives}
Suppose Assumptions~\ref{ass:nondegenerate}, \ref{ass:two_region}, and~\ref{ass:smooth} hold and the test changes the decision. Then
\begin{align}
\frac{\partial v}{\partial \mu} &= \frac{\sigma(V^+ - V^-)}{\phi'(u(c)+v)} > 0, \label{eq:partial_mu} \\[6pt]
\frac{\partial v}{\partial \sigma} &= \frac{\mu V^+ + (1-\mu)V^- - \phi(u(c))}{\phi'(u(c)+v)} \geq 0. \label{eq:partial_sigma}
\end{align}
\end{proposition}

Holding the probability of a positive result fixed, a more conclusive positive result raises the value of testing; holding conclusiveness fixed, a more frequent positive result does too, since each positive result triggers a treatment the patient values.

\paragraph*{\textsf{The Martingale Constraint and the Net Effect}}

The two partial effects cannot be varied independently. Bayes' rule requires the prior to equal the average posterior:
\begin{equation}
\label{eq:martingale}
\mu_0 = \sigma \mu + (1 - \sigma)\mu_b.
\end{equation}

\begin{lemma}[The Martingale Restriction]
\label{lemma:total_diff}
Differentiating \eqref{eq:martingale} at fixed $\mu_0$ gives
\begin{equation}
\label{eq:d_sigma}
d\sigma = -\frac{\sigma\, d\mu + (1-\sigma)\,d\mu_b}{\mu - \mu_b}.
\end{equation}
In particular, if the post-test probability after a negative result is held fixed ($d\mu_b = 0$), a more conclusive positive result ($d\mu>0$) requires a less frequent one ($d\sigma<0$).
\end{lemma}

Substituting \eqref{eq:d_sigma} into $dv = \frac{\partial v}{\partial \mu}\,d\mu + \frac{\partial v}{\partial \sigma}\,d\sigma$ gives the net effect of any change in the test that respects \eqref{eq:martingale}.

\begin{proposition}[Net Effect of a Test Improvement]
\label{prop:net_effect}
Suppose Assumptions~\ref{ass:nondegenerate}, \ref{ass:two_region}, and~\ref{ass:smooth} hold and the test changes the decision. Then
\begin{equation}
\label{eq:net_tradeoff}
dv = \frac{V^+-V^-}{\phi'(u(c)+v)\,(\mu-\mu_b)}\Big[\, \sigma(\underline\mu-\mu_b)\, d\mu \; - \; (\mu-\underline\mu)(1-\sigma)\, d\mu_b \,\Big].
\end{equation}
In particular, if $d\mu_b=0$,
\begin{equation}
\label{eq:net_tradeoff_special}
dv = \frac{\sigma(V^+-V^-)(\underline\mu-\mu_b)}{\phi'(u(c)+v)\,(\mu-\mu_b)}\, d\mu,
\end{equation}
which is strictly positive whenever $d\mu>0$.
\end{proposition}

The first term in the bracket is the \textit{Conclusiveness} effect: a more conclusive positive result raises the expected value of treating the patients who test positive. The second term is the \textit{Frequency} effect: when the post-test probability after a negative result rises, the martingale constraint makes positive results rarer, so treatment is triggered less often. Each term is weighted by how far the corresponding post-test probability lies from the treatment threshold.

\begin{remark}
\label{rem:dmub_zero_monotone}
If the post-test probability after a negative result is held fixed, the value of testing always rises with the conclusiveness of a positive result (Equation \eqref{eq:net_tradeoff_special}). Non-monotonicity therefore requires the negative result to become less reassuring at the same time ($d\mu_b \neq 0$).
\end{remark}

\begin{corollary}[When an Improvement Lowers the Value of Testing]
\label{cor:non_monotonicity_conditions}
Suppose $d\mu>0$, and let $\kappa \equiv d\mu_b/d\mu$ be the rate at which the post-test probability after a negative result moves with the post-test probability after a positive result. Define the critical rate
\begin{equation}
\label{eq:kappa_star}
\kappa^{*} \equiv \frac{\sigma(\underline\mu-\mu_b)}{(\mu-\underline\mu)(1-\sigma)}.
\end{equation}
If $\mu>\underline\mu$ and $\sigma\in(0,1)$, then $\kappa^{*}\in(0,\infty)$ and
\begin{align*}
dv > 0 \iff \kappa < \kappa^{*} &\qquad \text{(Conclusiveness effect dominates),}\\
dv < 0 \iff \kappa > \kappa^{*} &\qquad \text{(Frequency effect dominates).}
\end{align*}
\end{corollary}

\begin{figure}[htbp]
\centering
\begin{tikzpicture}
\begin{axis}[width=0.72\textwidth, height=0.62\textwidth, xmin=0.5, xmax=1, ymin=0, ymax=1, xlabel={Post-test probability after a positive result, $\mu$}, ylabel={Post-test probability after a negative result, $\mu_b$}, label style={font=\small}, tick label style={font=\footnotesize}, legend style={font=\scriptsize, at={(0.02,0.98)}, anchor=north west, fill=white, fill opacity=0.9, text opacity=1}, legend cell align=left, grid=major, grid style={gray!20}]
\addplot[fill=blue!15, draw=none, forget plot] coordinates {(0.5,0) (0.5,0.5) (1,0.1666667) (1,0)} -- cycle;
\addplot[fill=orange!25, draw=none, forget plot] coordinates {(0.5,0.5) (1,1) (1,0.1666667)} -- cycle;
\addplot[black, dotted, thick, domain=0.5:1, samples=2] {x};
\addlegendentry{Equal post-test probabilities (uninformative test)}
\addplot[black, very thick, domain=0.5:1, samples=2] {0.5 - (2/3)*(x-0.5)};
\addlegendentry{Critical boundary, co-movement rate $\kappa=1$ (shaded case)}
\addplot[gray!70!black, densely dotted, thick, domain=0.5:1, samples=2] {0.5};
\addlegendentry{Critical boundary, $\kappa=0$}
\addplot[gray!70!black, dashed, domain=0.5:1, samples=2] {0.5 - (1/3)*(x-0.5)};
\addlegendentry{Critical boundary, $\kappa=0.5$}
\addplot[gray!70!black, dashdotted, domain=0.5:0.875, samples=2] {0.5 - (4/3)*(x-0.5)};
\addlegendentry{Critical boundary, $\kappa=2$}
\node[font=\footnotesize, text=blue!60!black, align=center] at (axis cs:0.84,0.08) {The change raises\\ the value of testing};
\node[font=\footnotesize, text=orange!75!black, align=center] at (axis cs:0.78,0.66) {The change lowers\\ the value of testing};
\addplot[only marks, mark=*, mark size=1.5pt, forget plot] coordinates {(0.5,0.5)};
\end{axis}
\end{tikzpicture}
\caption{Which Test Changes Raise the Value of Testing}
\label{fig:phase_diagram}
\begin{minipage}{\textwidth}
\vspace{0.2cm}
\footnotesize \textit{Notes:} The horizontal axis is the post-test probability that treatment works after a positive result ($\mu$), and the vertical axis is the same probability after a negative result ($\mu_b$), with treatment threshold $\underline\mu = 0.5$ and probability of a positive result $\sigma = 0.6$. For a given co-movement rate $\kappa$, the set of points at which $\kappa = \kappa^*$ (Corollary~\ref{cor:non_monotonicity_conditions}) is a line through $(\underline\mu, \underline\mu)$ with slope $-\kappa(1-\sigma)/\sigma$. For $\kappa=1$ (solid line), the change raises the value of testing at points in the blue region and lowers it at points in the orange region. The dashed and dotted lines show the boundary for other co-movement rates; only for $\kappa = 0$ is it horizontal.
\end{minipage}
\end{figure}
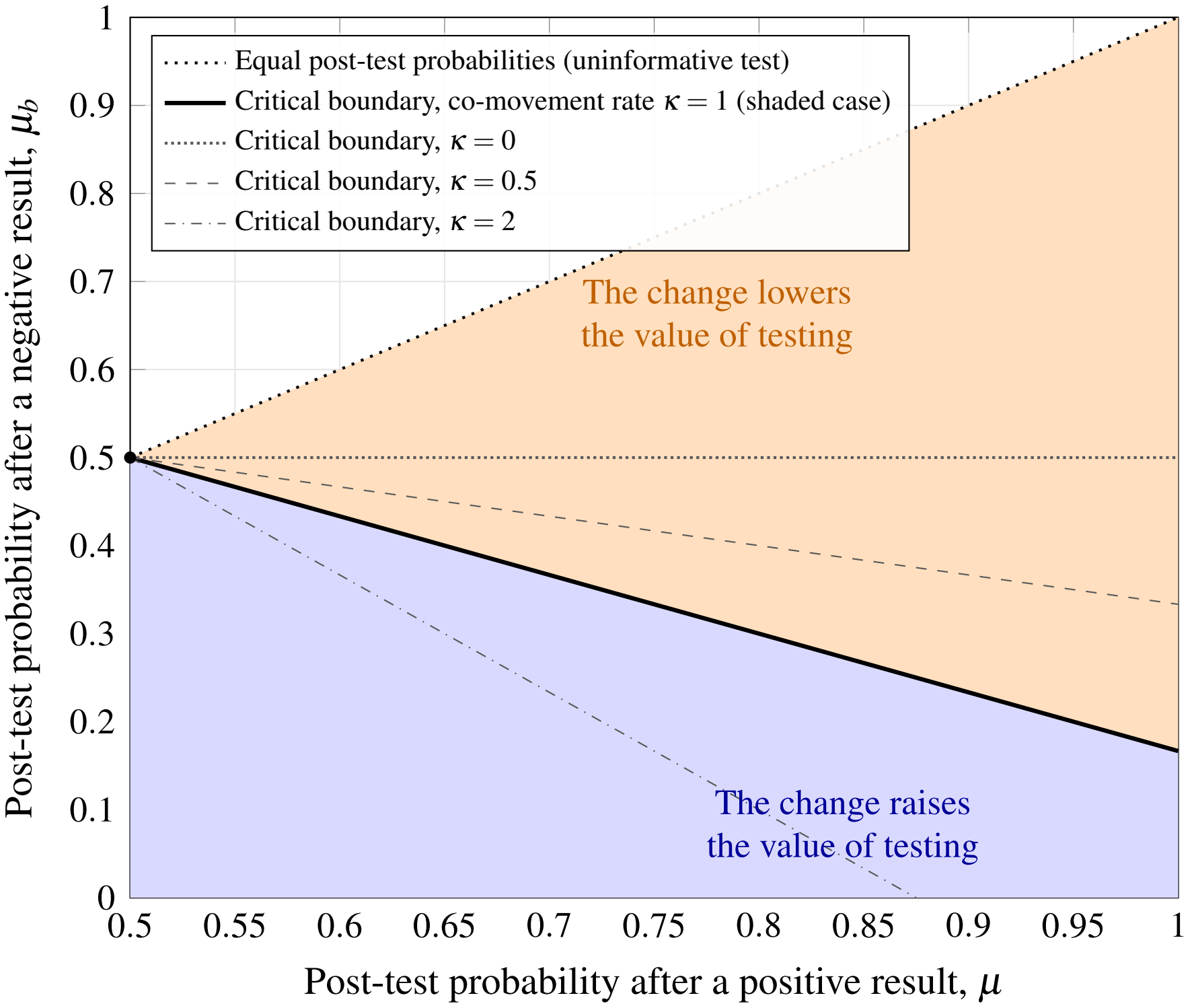

Both regimes arise. Changes that raise sensitivity or specificity while leaving the other fixed pull the two post-test probabilities apart ($\kappa < 0$) and always raise the value of testing. Changes that make positive results more conclusive by giving up sensitivity, such as a confirmatory second test applied to positives, typically raise both post-test probabilities ($\kappa > 0$), and a stricter cutoff always does (Section~\ref{sec:cutoff}); such changes lower the value of testing once $\kappa$ exceeds $\kappa^*$. Figure~\ref{fig:phase_diagram} shows the boundary.

Corollary~\ref{cor:non_monotonicity_conditions} does not require ambiguity aversion: for an ambiguity-neutral patient it describes the same trade-off around the expected-utility threshold, and along a family of cutoffs it is the first-order condition of the classical cutoff problem (Section~\ref{sec:cutoff}). Its use is to evaluate changes in a test that are not movements of a cutoff, such as adding a confirmatory test or combining two biomarkers. Ambiguity enters only through the threshold $\underline\mu$, and Corollary~\ref{cor:kappa_star_aversion} below shows how.

\paragraph*{\textsf{Interpreting the Critical Rate}}
\label{sec:kappa_star_interpretation}

The rate $\kappa$ answers the question: when a test is changed so that a positive result becomes more conclusive, how much less reassuring does a negative result become? If $\kappa \leq 0$, a negative result becomes at least as reassuring as before, the two results pull apart, and the test becomes more diagnostic in both directions. If $\kappa > 0$, both post-test probabilities rise. This is the typical consequence of making a test stricter: fewer non-responders test positive, but more responders test negative. The critical rate $\kappa^*$ is the break-even point of this trade-off. Below it, the gain from a more conclusive positive result outweighs the loss from treating fewer patients; above it, the improvement's main effect is to make positive results rarer, so that responders who would have benefited from treatment are sent home, and the value of testing falls even though each positive result is now more reliable.

In the running example, test A has $\mu = 0.635$, $\mu_b = 0.095$, and $\sigma = 0.379$, so at patient N's threshold of $0.40$,
\begin{equation*}
\kappa^* = \frac{\sigma(\underline\mu-\mu_b)}{(\mu-\underline\mu)(1-\sigma)} = \frac{0.379\times(0.40-0.095)}{(0.635-0.40)\times 0.621} \approx 0.79.
\end{equation*}
A change in test A that raises the post-test probability after a positive result by one percentage point raises patient N's value of testing if the post-test probability after a negative result rises by less than $0.79$ points, and lowers it otherwise.

The critical rate depends on the treatment threshold and hence, through Proposition~\ref{prop:ambiguity_aversion_threshold}, on ambiguity aversion.

\begin{corollary}[Ambiguity Aversion and the Critical Rate]
\label{cor:kappa_star_aversion}
Fix $(\mu,\mu_b,\sigma)$ with $\sigma\in(0,1)$ and $\mu>\mu_b$. As a function of $\underline\mu\in(\mu_b,\mu)$, the critical rate \eqref{eq:kappa_star} is strictly increasing:
\begin{equation}
\label{eq:kappa_star_dmu_bar}
\frac{\partial \kappa^*}{\partial \underline\mu} = \frac{\sigma(\mu-\mu_b)}{(1-\sigma)(\mu-\underline\mu)^2} > 0.
\end{equation}
Consequently, if $\phi_2$ is more concave than $\phi_1$ and both thresholds lie in $(\mu_b,\mu)$, then $\kappa^*(\phi_2)\geq\kappa^*(\phi_1)$, strictly whenever $\underline\mu(\phi_2)>\underline\mu(\phi_1)$.
\end{corollary}

For a given test, a more ambiguity-averse patient tolerates a wider range of co-movement rates before a stricter test lowers her value of testing. This is a statement about the intensive margin, conditional on a test that changes the decision of both patients. On the extensive margin, a higher threshold shrinks the set of tests whose positive result is strong enough to change the decision at all. Section~\ref{sec:cutoff} combines the two margins in the choice of a cutoff. Appendix~\ref{app:robustness} shows that the marginal results of this appendix do not depend on Assumption~\ref{ass:two_region}: the sign of the marginal effect survives the introduction of tests that also discriminate among efficacy models within each set.

\paragraph*{\textsf{Test Changes and the Treatment Rate}}

For a binary test that changes the decision, the treatment rate is the probability of a positive result, $\sigma$, and Lemma~\ref{lemma:total_diff} determines how it responds to an improvement.

\begin{corollary}[Treatment Rate along Test Improvements]
\label{cor:participation_rate_refinement}
Suppose $d\mu > 0$ and let $\kappa \equiv d\mu_b / d\mu$. Then
\begin{equation}
d\sigma = - \frac{\sigma + (1-\sigma)\kappa}{\mu - \mu_b}\,d\mu,
\end{equation}
so $d\sigma < 0$ whenever $\kappa \geq 0$, and $d\sigma > 0$ if and only if $\kappa < -\sigma/(1-\sigma)$.
\end{corollary}

When $\kappa > \kappa^*$, a stricter test lowers both the value of testing and the treatment rate. The two effects compound: patients value the test less, and fewer of those tested are treated. Raising the amount of information patients receive without controlling how it moves their post-test beliefs therefore need not raise follow-up.

\section{Robustness to General Information Structures} \label{app:robustness}

This appendix demonstrates that the non-monotonic value of information (Corollary~\ref{cor:non_monotonicity_conditions}) is not an artifact of the two-region restriction (Assumption~\ref{ass:two_region}): the sign of the marginal effect survives the introduction of tests that also discriminate among efficacy models within each region.

\subsection{The Role of Assumption~\ref{ass:two_region}}
In general environments, a signal triggers two simultaneous learning channels: (i) \emph{between-region learning}, which shifts probability mass between the favorable set $\Pi_f$ and the unfavorable set $\Pi \setminus \Pi_f$; and (ii) \emph{within-region learning}, which shifts probability mass within $\Pi_f$ and within $\Pi \setminus \Pi_f$.

Assumption~\ref{ass:two_region} isolates the between-region learning channel by shutting down within-region updating. This restriction is an analytical lens designed to cleanly extract the core mechanism of this paper: the trade-off between the Conclusiveness and Frequency effects. It is not the source of the non-monotonicity.

\subsection{Perturbation and Local Robustness}
We formalize this robustness via an exact perturbation argument. Because information is always weakly valuable ex ante (Corollary~\ref{cor:jensen}), the object to be protected is not the level of the value of information but the sign of its \emph{marginal} response to a refinement, which is what Corollary~\ref{cor:non_monotonicity_conditions} characterizes. Fix a differentiable path $t\mapsto\mathcal I_0(t)=(S_0,\sigma_0^t)$ of information structures satisfying Assumption~\ref{ass:two_region}, and suppose that at $t=t_0$ the path is in the regime $\kappa>\kappa^*$, so that $D_0\equiv \frac{d}{dt}V(\mathcal I_0(t))\big|_{t=t_0}<0$.

Let $t\mapsto\mathcal I_{\mathrm{gen}}(t)=(S_{\mathrm{gen}},\sigma_{\mathrm{gen}}^t)$ be any other differentiable path of information structures, possibly violating Assumption~\ref{ass:two_region} by inducing arbitrary within-region learning (a constant path is allowed), let $D_{\mathrm{gen}}\equiv\frac{d}{dt}V(\mathcal I_{\mathrm{gen}}(t))\big|_{t=t_0}$, and suppose without loss of generality that $S_0 \cap S_{\mathrm{gen}} = \emptyset$ (relabel signals if necessary). For $\epsilon\in[0,1]$ and each $t$, we construct $\mathcal{I}_\epsilon(t)$ as the \emph{independent-randomization mixture} of $\mathcal I_0(t)$ and $\mathcal I_{\mathrm{gen}}(t)$: nature first draws $\mathcal I_{\mathrm{gen}}(t)$ with probability $\epsilon$ and $\mathcal I_0(t)$ with probability $1-\epsilon$, via a coin flip that is statistically independent of $\pi$, and then the signal $s$ is drawn from whichever structure was selected. Because $S_0$ and $S_{\mathrm{gen}}$ are disjoint, the realized signal $s\in S_0\sqcup S_{\mathrm{gen}}$ reveals which coin outcome occurred, so $\mathcal I_\epsilon(t)=(S_0\sqcup S_{\mathrm{gen}}, \sigma_\epsilon^t)$ with $\sigma_\epsilon^t(s) = (1-\epsilon)\sigma_0^t(s)$ for $s\in S_0$ and $\sigma_\epsilon^t(s)=\epsilon\,\sigma_{\mathrm{gen}}^t(s)$ for $s\in S_{\mathrm{gen}}$.

\begin{lemma}[Exact Linearity of the Independent-Randomization Mixture]
\label{lem:mixture_linear}
For every $\epsilon\in[0,1]$ and every $t$, $V(\mathcal I_\epsilon(t)) = (1-\epsilon)\,V(\mathcal I_0(t)) + \epsilon\,V(\mathcal I_{\mathrm{gen}}(t))$, where $V(\cdot)$ denotes the ex-ante value $\mathbb E_s[V^*(\mu(\cdot\mid s))]$ of Section~\ref{sec:never_harmful}.
\end{lemma}

\emph{Proof.} Fix $t$ and suppress it from the notation. Since the randomizing coin is independent of $\pi$, Bayes' rule gives, for $s\in S_0$, $\mu_\epsilon(\pi\mid s) \propto \mu_0(\pi)\,(1-\epsilon)\sigma_0(s\mid\pi)$; the factor $(1-\epsilon)$ does not depend on $\pi$ and cancels upon normalization, so $\mu_\epsilon(\cdot\mid s) = \mu_{\mathcal I_0}(\cdot \mid s)$, the same posterior induced by $\mathcal I_0$ alone. Symmetrically $\mu_\epsilon(\cdot\mid s)=\mu_{\mathcal I_{\mathrm{gen}}}(\cdot\mid s)$ for $s\in S_{\mathrm{gen}}$. At $\epsilon = 0$ (respectively $\epsilon = 1$) every result in $S_{\mathrm{gen}}$ (respectively $S_0$) has $\sigma_\epsilon(s) = 0$ and contributes zero, so the identity below holds at the endpoints as well. Hence
\begin{align*}
V(\mathcal I_\epsilon) &= \sum_{s\in S_0}\sigma_\epsilon(s)\,V^*(\mu_\epsilon(\cdot\mid s)) + \sum_{s\in S_{\mathrm{gen}}}\sigma_\epsilon(s)\,V^*(\mu_\epsilon(\cdot\mid s))\\
&= (1-\epsilon)\sum_{s\in S_0}\sigma_0(s)\,V^*(\mu_{\mathcal I_0}(\cdot\mid s)) + \epsilon\sum_{s\in S_{\mathrm{gen}}}\sigma_{\mathrm{gen}}(s)\,V^*(\mu_{\mathcal I_{\mathrm{gen}}}(\cdot\mid s))\\
&= (1-\epsilon)\,V(\mathcal I_0) + \epsilon\,V(\mathcal I_{\mathrm{gen}}). \tag*{$\square$}
\end{align*}

Lemma~\ref{lem:mixture_linear} uses only the disjointness of $S_0$ and $S_{\mathrm{gen}}$ and the independence of the randomizing coin from $\pi$; no smoothness of $u$ or $\phi$ is needed, and the identity is exact for every $\epsilon\in[0,1]$, not merely in a neighborhood of $\epsilon=0$.

\begin{proposition}[Sharp Robustness Threshold]
\label{prop:robustness_threshold}
Suppose Assumption~\ref{ass:smooth} holds and let
\begin{align*}
D_\epsilon\equiv\frac{d}{dt}V(\mathcal I_\epsilon(t))\Big|_{t=t_0}.
\end{align*}
Then $D_\epsilon=(1-\epsilon)D_0+\epsilon D_{\mathrm{gen}}$, and the marginal value of the refinement, $\frac{d}{dt}v(\mathcal I_\epsilon(t))\big|_{t=t_0}$, has the same sign as $D_\epsilon$. Consequently, given $D_0<0$:
\begin{itemize}
\item[(a)] If $D_{\mathrm{gen}}\leq 0$ (in particular, if the general structure is held fixed along the path), the refinement lowers the value of information for every $\epsilon\in[0,1)$.
\item[(b)] If $D_{\mathrm{gen}}>0$, the refinement lowers the value of information if and only if
\begin{equation}
\label{eq:eps_bar}
\epsilon < \bar\epsilon \equiv \frac{-D_0}{D_{\mathrm{gen}} - D_0},
\end{equation}
and $\bar\epsilon\in(0,1)$.
\end{itemize}
\end{proposition}

\emph{Proof.} Differentiating the identity of Lemma~\ref{lem:mixture_linear} in $t$ at $t_0$ gives $D_\epsilon=(1-\epsilon)D_0+\epsilon D_{\mathrm{gen}}$. Since $v(\mathcal I)=\phi^{-1}(V(\mathcal I))-u(c)$ and, under Assumption~\ref{ass:smooth}, $\phi^{-1}$ is differentiable with derivative $1/\phi'(\phi^{-1}(\cdot))>0$, the chain rule gives $\frac{d}{dt}v(\mathcal I_\epsilon(t))\big|_{t=t_0}=D_\epsilon/\phi'(u(c)+v(\mathcal I_\epsilon(t_0)))$, which has the sign of $D_\epsilon$. For part (a), $D_\epsilon\leq(1-\epsilon)D_0<0$ for every $\epsilon\in[0,1)$. For part (b), $D_\epsilon<0 \iff \epsilon(D_{\mathrm{gen}}-D_0)<-D_0$; since $D_{\mathrm{gen}}-D_0>-D_0>0$, dividing gives \eqref{eq:eps_bar} and $0<\bar\epsilon<1$. \qed

\subsection{Economic Interpretation}
Proposition~\ref{prop:robustness_threshold} makes precise the sense in which the non-monotonicity of Corollary~\ref{cor:non_monotonicity_conditions} is not an artifact of Assumption~\ref{ass:two_region}. The level of the value of information is never negative (Corollary~\ref{cor:jensen}); what survives the perturbation is the sign of its marginal response to a refinement. If the within-region component of the information environment is held fixed while the between-region component is refined (case (a)), any amount of within-region learning leaves the sign intact: mixing in a fixed structure only scales the marginal effect by $1-\epsilon$. If the within-region component is itself improving along the same path (case (b)), the two marginal effects trade off linearly, and the refinement continues to lower the value of information exactly as long as the weight on the general structure stays below $\bar\epsilon$, a threshold pinned down by the relative strength of the two marginal effects. The mechanism therefore survives the introduction of within-region learning on a precisely quantified, non-degenerate range of perturbations.

\begin{figure}[htbp]
    \centering
\begin{tikzpicture}
\begin{axis}[width=0.66\textwidth, height=0.46\textwidth, xmin=0, xmax=1, ymin=-1.6, ymax=2.2, xlabel={Mixing weight on the general structure, $\epsilon$}, ylabel={Marginal effect $D_\epsilon$}, label style={font=\small}, tick label style={font=\footnotesize}, legend style={font=\scriptsize, at={(0.02,0.98)}, anchor=north west, fill=white, fill opacity=0.9, text opacity=1}, legend cell align=left, grid=major, grid style={gray!20}]
\addplot[fill=orange!15, draw=none, forget plot] coordinates {(0,-1.6) (0,0) (1,0) (1,-1.6)} -- cycle;
\addplot[black, dotted, forget plot, domain=0:1, samples=2] {0};
\addplot[gray!80!black, very thick, domain=0:1, samples=2] {-1 + x};
\addlegendentry{Case (a): $D_{\mathrm{gen}}=0$ (general structure held fixed)}
\addplot[orange!85!black, very thick, dashdotted, domain=0:1, samples=2] {-1 + 3*x};
\addlegendentry{Case (b): $D_{\mathrm{gen}}=2$ (general structure also improves)}
\addplot[orange!85!black, dashed, forget plot] coordinates {(0.3333,-1.6) (0.3333,2.2)};
\node[font=\footnotesize, text=orange!85!black, anchor=west] at (axis cs:0.35,1.2) {$\bar\epsilon=1/3$};
\node[font=\footnotesize, text=orange!75!black, align=center] at (axis cs:0.68,-1.25) {value-reducing change ($D_\epsilon<0$)};
\end{axis}
\end{tikzpicture}
    \caption{Robustness of a Value-Reducing Refinement}
    \label{fig:robustness}
    \vspace{0.2cm}
    \begin{minipage}{0.9\textwidth}
        \footnotesize
        \textit{Notes:} This stylized figure plots the marginal effect $D_\epsilon=(1-\epsilon)D_0+\epsilon D_{\mathrm{gen}}$ of Proposition~\ref{prop:robustness_threshold} against the mixing weight $\epsilon$, for $D_0=-1$. When the general structure is held fixed ($D_{\mathrm{gen}}=0$, case (a)), the refinement remains value-reducing for every $\epsilon<1$. When the general structure improves along the same path ($D_{\mathrm{gen}}=2$, case (b)), the refinement remains value-reducing for $\epsilon<\bar\epsilon=1/3$, the closed form in Equation \eqref{eq:eps_bar}. In both cases the level of the value of information stays non-negative (Corollary~\ref{cor:jensen}); only its marginal response changes sign.
    \end{minipage}
\end{figure}
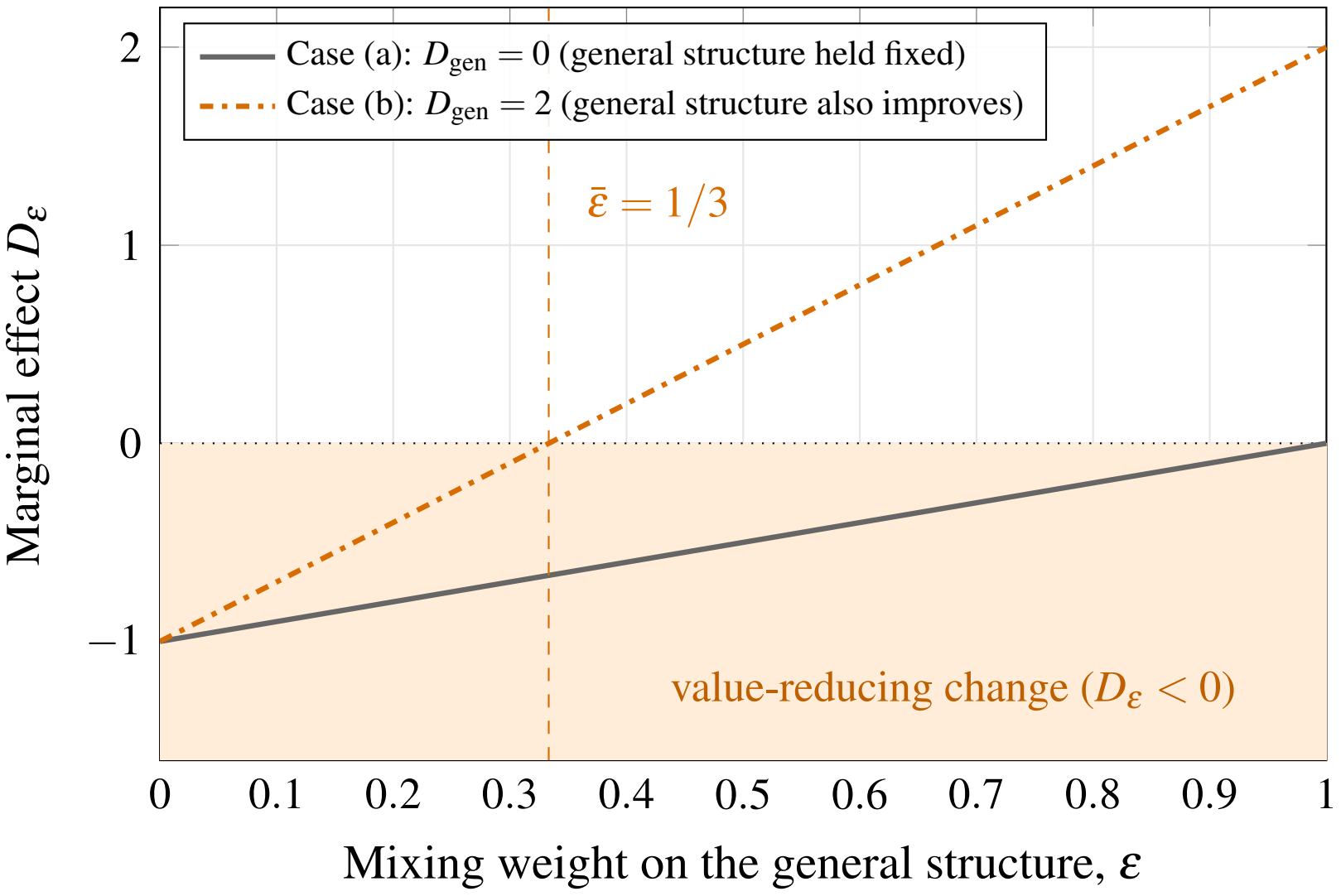

\section{Consistency with Blackwell's Ordering}
\label{app:blackwell}

This appendix shows that the value of testing in our model respects Blackwell's ordering of experiments, and explains why this is consistent with the marginal results of Appendix~\ref{app:improvements}.

\begin{definition}[Garbling]
Let $\sigma_1 : \Pi \to \Delta(S_1)$ and $\sigma_2 : \Pi \to \Delta(S_2)$ be two tests on the same $\Pi$. We say that $\sigma_2$ is a garbling of $\sigma_1$ if there exists a stochastic transformation $\gamma : S_1 \to \Delta(S_2)$ such that $\sigma_2 = \gamma \circ \sigma_1$.
\end{definition}

Because both tests are maps out of the same $\Pi$, the comparison holds $\Pi$ fixed; only the decision problem $(F,u,\phi)$ of Definition~\ref{def:decision_problem} varies. Assumption~\ref{ass:finite_pi} lets us apply Blackwell's classical theorem \citep{B_1951,B_1953} by treating $\Pi$ as the state space and $\pi \mapsto \phi(\mathbb{E}_\pi[u\circ f])$ as the state-contingent payoff of act $f$; see \citet{dO_2018} for a modern proof of the finite-state equivalence. When $\Pi$ is a continuum, an analogous equivalence requires additional regularity conditions \citep[see][]{LZ_2020}, which we do not pursue.

\begin{proposition}[Garbling Lowers the Value of Testing]
\label{prop_Blackwell}
Suppose $W$ is a Bayesian smooth ambiguity model and Assumption~\ref{ass:finite_pi} holds. Let $(S_1,\sigma_1)$ and $(S_2,\sigma_2)$ be two tests on $\Pi$. If $\sigma_2$ is a garbling of $\sigma_1$, then $V((S_1,\sigma_1) \mid F,u,\phi) \geq V((S_2,\sigma_2) \mid F,u,\phi)$ for every decision problem $(F,u,\phi)$ relative to $\Pi$.
\end{proposition}

\paragraph*{\textsf{Proof.}}
Fix $\Pi$ finite. For a decision problem $(F,u,\phi)$ and an act $f\in F$, define $w_f:\Pi\to\mathbb R$ by $w_f(\pi)\equiv\phi(\mathbb{E}_\pi[u\circ f])$, a bounded payoff on the finite ``state space'' $\Pi$. For any test $(S,\sigma)$,
\begin{align*}
V((S,\sigma)\mid F,u,\phi) = \sum_{s\in S}\max_{f\in F}\mathbb{E}_{\mu(\cdot\mid s)}[w_f(\pi)]\,\sigma(s),
\end{align*}
which is the expected payoff of a Bayesian agent with finite action set $F$, state space $\Pi$, and payoff $w(f,\pi)=w_f(\pi)$ facing the experiment $\sigma:\Pi\to\Delta(S)$. If $\sigma_2=\gamma\circ\sigma_1$, an agent facing $\sigma_1$ can replicate any $\sigma_2$-contingent strategy by privately randomizing according to $\gamma$, so the maximized expected payoff under $\sigma_1$ is at least as large for every $(F,u,\phi)$. \qed

\paragraph*{\textsf{The Converse.}}
By Blackwell's theorem on the finite state space $\Pi$, if $\sigma_1$ is weakly more valuable than $\sigma_2$ for every finite action set and every payoff function on $\Pi$, then $\sigma_2$ is a garbling of $\sigma_1$ \citep{B_1951,B_1953,dO_2018}. The decision problems of Definition~\ref{def:decision_problem} generate only payoffs of the form $\pi\mapsto\phi(\mathbb{E}_\pi[u\circ f])$, so the converse holds in our setting whenever this class of payoff vectors is rich enough for the separating-hyperplane argument behind Blackwell's theorem, for example when it contains a neighborhood of a point of $\mathbb{R}^\Pi$. We do not need the converse and do not pursue it.

\paragraph*{\textsf{Consistency with the Marginal Results.}}
Proposition~\ref{prop_Blackwell} and Corollary~\ref{cor:non_monotonicity_conditions} operate at different levels. Blackwell's theorem compares two entire tests on a fixed $\Pi$ through the garbling order. Corollary~\ref{cor:non_monotonicity_conditions} studies how the value of testing changes along a path of two-region tests. A garbling ranking need not correspond to any one-parameter path in $(\mu,\mu_b,\sigma)$, and a small change in $(\mu,\mu_b)$ need not correspond to a garbling relation. In particular, raising a positivity cutoff (Section~\ref{sec:cutoff}) moves the test along its ROC curve, trading sensitivity for specificity; neither test is a garbling of the other, so Blackwell's theorem is silent on the comparison, and the value of testing can fall.

\section{The Running Example at Other Levels of Ambiguity Aversion}
\label{app:calibration}

\begin{figure}[htbp]
\centering
\begin{tikzpicture}
\begin{groupplot}[group style={group size=2 by 1, horizontal sep=1.8cm}, height=6cm, width=0.5\textwidth, xmin=0, xmax=4.5, xlabel={Ambiguity aversion $\alpha$}, label style={font=\small}, tick label style={font=\footnotesize}, title style={font=\small}, legend style={font=\tiny, fill=white, fill opacity=0.9, text opacity=1}, legend cell align=left, grid=major, grid style={gray!20}]
\nextgroupplot[title={(a) Treatment threshold}, ymin=0.38, ymax=0.78, ylabel={Threshold $\underline\mu(\alpha)$}, legend style={at={(0.98,0.02)}, anchor=south east}, yticklabel style={/pgf/number format/fixed, /pgf/number format/precision=2}]
\addplot[black, very thick] coordinates {(0.000,0.4000) (0.020,0.4012) (0.040,0.4024) (0.060,0.4036) (0.080,0.4048) (0.100,0.4060) (0.120,0.4072) (0.140,0.4084) (0.160,0.4096) (0.180,0.4108) (0.200,0.4120) (0.220,0.4132) (0.240,0.4145) (0.260,0.4157) (0.280,0.4169) (0.300,0.4181) (0.320,0.4193) (0.340,0.4205) (0.360,0.4217) (0.380,0.4229) (0.400,0.4241) (0.420,0.4254) (0.440,0.4266) (0.460,0.4278) (0.480,0.4290) (0.500,0.4302) (0.520,0.4314) (0.540,0.4326) (0.560,0.4339) (0.580,0.4351) (0.600,0.4363) (0.620,0.4375) (0.640,0.4387) (0.660,0.4399) (0.680,0.4412) (0.700,0.4424) (0.720,0.4436) (0.740,0.4448) (0.760,0.4460) (0.780,0.4473) (0.800,0.4485) (0.820,0.4497) (0.840,0.4509) (0.860,0.4521) (0.880,0.4534) (0.900,0.4546) (0.920,0.4558) (0.940,0.4570) (0.960,0.4583) (0.980,0.4595) (1.000,0.4607) (1.020,0.4619) (1.040,0.4631) (1.060,0.4644) (1.080,0.4656) (1.100,0.4668) (1.120,0.4680) (1.140,0.4692) (1.160,0.4705) (1.180,0.4717) (1.200,0.4729) (1.220,0.4741) (1.240,0.4754) (1.260,0.4766) (1.280,0.4778) (1.300,0.4790) (1.320,0.4802) (1.340,0.4815) (1.360,0.4827) (1.380,0.4839) (1.400,0.4851) (1.420,0.4863) (1.440,0.4876) (1.460,0.4888) (1.480,0.4900) (1.500,0.4912) (1.520,0.4924) (1.540,0.4937) (1.560,0.4949) (1.580,0.4961) (1.600,0.4973) (1.620,0.4985) (1.640,0.4997) (1.660,0.5010) (1.680,0.5022) (1.700,0.5034) (1.720,0.5046) (1.740,0.5058) (1.760,0.5070) (1.780,0.5082) (1.800,0.5095) (1.820,0.5107) (1.840,0.5119) (1.860,0.5131) (1.880,0.5143) (1.900,0.5155) (1.920,0.5167) (1.940,0.5179) (1.960,0.5191) (1.980,0.5203) (2.000,0.5215) (2.020,0.5228) (2.040,0.5240) (2.060,0.5252) (2.080,0.5264) (2.100,0.5276) (2.120,0.5288) (2.140,0.5300) (2.160,0.5312) (2.180,0.5324) (2.200,0.5336) (2.220,0.5348) (2.240,0.5360) (2.260,0.5372) (2.280,0.5384) (2.300,0.5396) (2.320,0.5408) (2.340,0.5419) (2.360,0.5431) (2.380,0.5443) (2.400,0.5455) (2.420,0.5467) (2.440,0.5479) (2.460,0.5491) (2.480,0.5503) (2.500,0.5515) (2.520,0.5527) (2.540,0.5538) (2.560,0.5550) (2.580,0.5562) (2.600,0.5574) (2.620,0.5586) (2.640,0.5597) (2.660,0.5609) (2.680,0.5621) (2.700,0.5633) (2.720,0.5645) (2.740,0.5656) (2.760,0.5668) (2.780,0.5680) (2.800,0.5691) (2.820,0.5703) (2.840,0.5715) (2.860,0.5726) (2.880,0.5738) (2.900,0.5750) (2.920,0.5761) (2.940,0.5773) (2.960,0.5785) (2.980,0.5796) (3.000,0.5808) (3.020,0.5819) (3.040,0.5831) (3.060,0.5842) (3.080,0.5854) (3.100,0.5865) (3.120,0.5877) (3.140,0.5888) (3.160,0.5900) (3.180,0.5911) (3.200,0.5923) (3.220,0.5934) (3.240,0.5946) (3.260,0.5957) (3.280,0.5969) (3.300,0.5980) (3.320,0.5991) (3.340,0.6003) (3.360,0.6014) (3.380,0.6025) (3.400,0.6037) (3.420,0.6048) (3.440,0.6059) (3.460,0.6070) (3.480,0.6082) (3.500,0.6093) (3.520,0.6104) (3.540,0.6115) (3.560,0.6127) (3.580,0.6138) (3.600,0.6149) (3.620,0.6160) (3.640,0.6171) (3.660,0.6182) (3.680,0.6193) (3.700,0.6204) (3.720,0.6215) (3.740,0.6227) (3.760,0.6238) (3.780,0.6249) (3.800,0.6260) (3.820,0.6271) (3.840,0.6282) (3.860,0.6292) (3.880,0.6303) (3.900,0.6314) (3.920,0.6325) (3.940,0.6336) (3.960,0.6347) (3.980,0.6358) (4.000,0.6369) (4.020,0.6379) (4.040,0.6390) (4.060,0.6401) (4.080,0.6412) (4.100,0.6422) (4.120,0.6433) (4.140,0.6444) (4.160,0.6455) (4.180,0.6465) (4.200,0.6476) (4.220,0.6487) (4.240,0.6497) (4.260,0.6508) (4.280,0.6518) (4.300,0.6529) (4.320,0.6539) (4.340,0.6550) (4.360,0.6560) (4.380,0.6571) (4.400,0.6581) (4.420,0.6592) (4.440,0.6602) (4.460,0.6613) (4.480,0.6623) (4.500,0.6633)}; \addlegendentry{Threshold}
\addplot[gray!60!black, dashdotted, thick, domain=0:4.5, samples=2] {0.4402}; \addlegendentry{Positive result of test W (0.44)}
\addplot[blue!70!black, dashed, thick, domain=0:4.5, samples=2] {0.6350}; \addlegendentry{Positive result of test A (0.63)}
\addplot[gray, densely dotted, forget plot] coordinates {(0.280,0.38) (0.280,0.78)};
\node[font=\scriptsize, anchor=north, fill=white, inner sep=1pt] at (axis cs:0.280,0.775) {M};
\addplot[gray, densely dotted, forget plot] coordinates {(1.000,0.38) (1.000,0.78)};
\node[font=\scriptsize, anchor=north, fill=white, inner sep=1pt] at (axis cs:1.000,0.775) {H};
\addplot[gray, densely dotted, forget plot] coordinates {(1.787,0.38) (1.787,0.78)};
\node[font=\scriptsize, anchor=north, fill=white, inner sep=1pt] at (axis cs:1.787,0.775) {H$^*$};
\nextgroupplot[title={(b) Value of testing}, ymin=0, ymax=5.5, ylabel={Value of testing (points)}, legend style={at={(0.98,0.98)}, anchor=north east}]
\addplot[blue!70!black, solid, very thick] coordinates {(0.000,4.4538) (0.020,4.4286) (0.040,4.4034) (0.060,4.3782) (0.080,4.3531) (0.100,4.3280) (0.120,4.3029) (0.140,4.2779) (0.160,4.2529) (0.180,4.2279) (0.200,4.2029) (0.220,4.1780) (0.240,4.1531) (0.260,4.1282) (0.280,4.1033) (0.300,4.0785) (0.320,4.0537) (0.340,4.0289) (0.360,4.0042) (0.380,3.9794) (0.400,3.9547) (0.420,3.9301) (0.440,3.9054) (0.460,3.8808) (0.480,3.8562) (0.500,3.8317) (0.520,3.8071) (0.540,3.7826) (0.560,3.7581) (0.580,3.7337) (0.600,3.7093) (0.620,3.6849) (0.640,3.6605) (0.660,3.6362) (0.680,3.6118) (0.700,3.5876) (0.720,3.5633) (0.740,3.5391) (0.760,3.5149) (0.780,3.4907) (0.800,3.4665) (0.820,3.4424) (0.840,3.4183) (0.860,3.3943) (0.880,3.3702) (0.900,3.3462) (0.920,3.3223) (0.940,3.2983) (0.960,3.2744) (0.980,3.2505) (1.000,3.2266) (1.020,3.2028) (1.040,3.1790) (1.060,3.1552) (1.080,3.1315) (1.100,3.1077) (1.120,3.0840) (1.140,3.0604) (1.160,3.0367) (1.180,3.0131) (1.200,2.9895) (1.220,2.9660) (1.240,2.9425) (1.260,2.9190) (1.280,2.8955) (1.300,2.8721) (1.320,2.8487) (1.340,2.8253) (1.360,2.8019) (1.380,2.7786) (1.400,2.7553) (1.420,2.7320) (1.440,2.7088) (1.460,2.6856) (1.480,2.6624) (1.500,2.6393) (1.520,2.6161) (1.540,2.5930) (1.560,2.5700) (1.580,2.5469) (1.600,2.5239) (1.620,2.5010) (1.640,2.4780) (1.660,2.4551) (1.680,2.4322) (1.700,2.4093) (1.720,2.3865) (1.740,2.3637) (1.760,2.3409) (1.780,2.3182) (1.800,2.2954) (1.820,2.2727) (1.840,2.2501) (1.860,2.2274) (1.880,2.2048) (1.900,2.1823) (1.920,2.1597) (1.940,2.1372) (1.960,2.1147) (1.980,2.0922) (2.000,2.0698) (2.020,2.0474) (2.040,2.0250) (2.060,2.0027) (2.080,1.9803) (2.100,1.9581) (2.120,1.9358) (2.140,1.9136) (2.160,1.8913) (2.180,1.8692) (2.200,1.8470) (2.220,1.8249) (2.240,1.8028) (2.260,1.7807) (2.280,1.7587) (2.300,1.7367) (2.320,1.7147) (2.340,1.6928) (2.360,1.6708) (2.380,1.6489) (2.400,1.6271) (2.420,1.6052) (2.440,1.5834) (2.460,1.5616) (2.480,1.5399) (2.500,1.5181) (2.520,1.4964) (2.540,1.4748) (2.560,1.4531) (2.580,1.4315) (2.600,1.4099) (2.620,1.3884) (2.640,1.3668) (2.660,1.3453) (2.680,1.3239) (2.700,1.3024) (2.720,1.2810) (2.740,1.2596) (2.760,1.2382) (2.780,1.2169) (2.800,1.1956) (2.820,1.1743) (2.840,1.1530) (2.860,1.1318) (2.880,1.1106) (2.900,1.0894) (2.920,1.0683) (2.940,1.0472) (2.960,1.0261) (2.980,1.0050) (3.000,0.9840) (3.020,0.9630) (3.040,0.9420) (3.060,0.9210) (3.080,0.9001) (3.100,0.8792) (3.120,0.8583) (3.140,0.8375) (3.160,0.8167) (3.180,0.7959) (3.200,0.7751) (3.220,0.7544) (3.240,0.7336) (3.260,0.7130) (3.280,0.6923) (3.300,0.6717) (3.320,0.6510) (3.340,0.6305) (3.360,0.6099) (3.380,0.5894) (3.400,0.5689) (3.420,0.5484) (3.440,0.5280) (3.460,0.5075) (3.480,0.4871) (3.500,0.4668) (3.520,0.4464) (3.540,0.4261) (3.560,0.4058) (3.580,0.3855) (3.600,0.3653) (3.620,0.3451) (3.640,0.3249) (3.660,0.3047) (3.680,0.2846) (3.700,0.2645) (3.720,0.2444) (3.740,0.2243) (3.760,0.2043) (3.780,0.1843) (3.800,0.1643) (3.820,0.1443) (3.840,0.1244) (3.860,0.1045) (3.880,0.0846) (3.900,0.0648) (3.920,0.0449) (3.940,0.0251) (3.960,0.0053) (3.980,0.0000) (4.000,0.0000) (4.020,-0.0000) (4.040,0.0000) (4.060,0.0000) (4.080,0.0000) (4.100,0.0000) (4.120,-0.0000) (4.140,-0.0000) (4.160,0.0000) (4.180,0.0000) (4.200,0.0000) (4.220,0.0000) (4.240,0.0000) (4.260,0.0000) (4.280,0.0000) (4.300,-0.0000) (4.320,0.0000) (4.340,0.0000) (4.360,0.0000) (4.380,-0.0000) (4.400,0.0000) (4.420,0.0000) (4.440,0.0000) (4.460,0.0000) (4.480,-0.0000) (4.500,-0.0000)}; \addlegendentry{Test A}
\addplot[orange!85!black, dashed, very thick] coordinates {(0.000,3.9868) (0.020,3.9730) (0.040,3.9592) (0.060,3.9455) (0.080,3.9317) (0.100,3.9180) (0.120,3.9044) (0.140,3.8907) (0.160,3.8771) (0.180,3.8635) (0.200,3.8500) (0.220,3.8365) (0.240,3.8230) (0.260,3.8095) (0.280,3.7960) (0.300,3.7826) (0.320,3.7693) (0.340,3.7559) (0.360,3.7426) (0.380,3.7293) (0.400,3.7160) (0.420,3.7028) (0.440,3.6896) (0.460,3.6764) (0.480,3.6632) (0.500,3.6501) (0.520,3.6370) (0.540,3.6239) (0.560,3.6109) (0.580,3.5979) (0.600,3.5849) (0.620,3.5719) (0.640,3.5590) (0.660,3.5461) (0.680,3.5332) (0.700,3.5204) (0.720,3.5075) (0.740,3.4947) (0.760,3.4820) (0.780,3.4692) (0.800,3.4565) (0.820,3.4439) (0.840,3.4312) (0.860,3.4186) (0.880,3.4060) (0.900,3.3934) (0.920,3.3808) (0.940,3.3683) (0.960,3.3558) (0.980,3.3433) (1.000,3.3309) (1.020,3.3185) (1.040,3.3061) (1.060,3.2937) (1.080,3.2814) (1.100,3.2691) (1.120,3.2568) (1.140,3.2445) (1.160,3.2323) (1.180,3.2201) (1.200,3.2079) (1.220,3.1958) (1.240,3.1836) (1.260,3.1715) (1.280,3.1595) (1.300,3.1474) (1.320,3.1354) (1.340,3.1234) (1.360,3.1114) (1.380,3.0994) (1.400,3.0875) (1.420,3.0756) (1.440,3.0637) (1.460,3.0519) (1.480,3.0401) (1.500,3.0283) (1.520,3.0165) (1.540,3.0047) (1.560,2.9930) (1.580,2.9813) (1.600,2.9696) (1.620,2.9580) (1.640,2.9463) (1.660,2.9347) (1.680,2.9231) (1.700,2.9116) (1.720,2.9001) (1.740,2.8885) (1.760,2.8771) (1.780,2.8656) (1.800,2.8542) (1.820,2.8427) (1.840,2.8313) (1.860,2.8200) (1.880,2.8086) (1.900,2.7973) (1.920,2.7860) (1.940,2.7747) (1.960,2.7635) (1.980,2.7522) (2.000,2.7410) (2.020,2.7299) (2.040,2.7187) (2.060,2.7076) (2.080,2.6964) (2.100,2.6853) (2.120,2.6743) (2.140,2.6632) (2.160,2.6522) (2.180,2.6412) (2.200,2.6302) (2.220,2.6192) (2.240,2.6083) (2.260,2.5974) (2.280,2.5865) (2.300,2.5756) (2.320,2.5648) (2.340,2.5539) (2.360,2.5431) (2.380,2.5323) (2.400,2.5216) (2.420,2.5108) (2.440,2.5001) (2.460,2.4894) (2.480,2.4787) (2.500,2.4680) (2.520,2.4574) (2.540,2.4468) (2.560,2.4362) (2.580,2.4256) (2.600,2.4150) (2.620,2.4045) (2.640,2.3940) (2.660,2.3835) (2.680,2.3730) (2.700,2.3625) (2.720,2.3521) (2.740,2.3417) (2.760,2.3313) (2.780,2.3209) (2.800,2.3105) (2.820,2.3002) (2.840,2.2899) (2.860,2.2796) (2.880,2.2693) (2.900,2.2590) (2.920,2.2488) (2.940,2.2386) (2.960,2.2284) (2.980,2.2182) (3.000,2.2080) (3.020,2.1979) (3.040,2.1877) (3.060,2.1776) (3.080,2.1675) (3.100,2.1575) (3.120,2.1474) (3.140,2.1374) (3.160,2.1274) (3.180,2.1173) (3.200,2.1074) (3.220,2.0974) (3.240,2.0875) (3.260,2.0775) (3.280,2.0676) (3.300,2.0577) (3.320,2.0478) (3.340,2.0380) (3.360,2.0281) (3.380,2.0183) (3.400,2.0085) (3.420,1.9987) (3.440,1.9890) (3.460,1.9792) (3.480,1.9695) (3.500,1.9597) (3.520,1.9500) (3.540,1.9404) (3.560,1.9307) (3.580,1.9210) (3.600,1.9114) (3.620,1.9018) (3.640,1.8922) (3.660,1.8826) (3.680,1.8730) (3.700,1.8634) (3.720,1.8539) (3.740,1.8444) (3.760,1.8349) (3.780,1.8254) (3.800,1.8159) (3.820,1.8064) (3.840,1.7970) (3.860,1.7876) (3.880,1.7781) (3.900,1.7687) (3.920,1.7594) (3.940,1.7500) (3.960,1.7406) (3.980,1.7313) (4.000,1.7220) (4.020,1.7127) (4.040,1.7034) (4.060,1.6941) (4.080,1.6848) (4.100,1.6756) (4.120,1.6663) (4.140,1.6571) (4.160,1.6479) (4.180,1.6387) (4.200,1.6295) (4.220,1.6204) (4.240,1.6112) (4.260,1.6021) (4.280,1.5930) (4.300,1.5839) (4.320,1.5748) (4.340,1.5657) (4.360,1.5566) (4.380,1.5475) (4.400,1.5385) (4.420,1.5295) (4.440,1.5205) (4.460,1.5115) (4.480,1.5025) (4.500,1.4935)}; \addlegendentry{Test B}
\addplot[gray!60!black, dashdotted, very thick] coordinates {(0.000,0.8194) (0.020,0.7942) (0.040,0.7690) (0.060,0.7438) (0.080,0.7187) (0.100,0.6936) (0.120,0.6685) (0.140,0.6435) (0.160,0.6185) (0.180,0.5936) (0.200,0.5686) (0.220,0.5437) (0.240,0.5189) (0.260,0.4940) (0.280,0.4692) (0.300,0.4445) (0.320,0.4197) (0.340,0.3950) (0.360,0.3704) (0.380,0.3457) (0.400,0.3211) (0.420,0.2965) (0.440,0.2720) (0.460,0.2475) (0.480,0.2230) (0.500,0.1986) (0.520,0.1742) (0.540,0.1498) (0.560,0.1254) (0.580,0.1011) (0.600,0.0768) (0.620,0.0526) (0.640,0.0284) (0.660,0.0042) (0.680,0.0000) (0.700,-0.0000) (0.720,0.0000) (0.740,-0.0000) (0.760,0.0000) (0.780,0.0000) (0.800,-0.0000) (0.820,-0.0000) (0.840,0.0000) (0.860,0.0000) (0.880,0.0000) (0.900,-0.0000) (0.920,0.0000) (0.940,0.0000) (0.960,0.0000) (0.980,-0.0000) (1.000,0.0000) (1.020,0.0000) (1.040,0.0000) (1.060,0.0000) (1.080,0.0000) (1.100,0.0000) (1.120,0.0000) (1.140,0.0000) (1.160,-0.0000) (1.180,-0.0000) (1.200,0.0000) (1.220,0.0000) (1.240,0.0000) (1.260,-0.0000) (1.280,0.0000) (1.300,0.0000) (1.320,0.0000) (1.340,0.0000) (1.360,-0.0000) (1.380,0.0000) (1.400,0.0000) (1.420,-0.0000) (1.440,-0.0000) (1.460,-0.0000) (1.480,-0.0000) (1.500,0.0000) (1.520,0.0000) (1.540,-0.0000) (1.560,0.0000) (1.580,-0.0000) (1.600,0.0000) (1.620,0.0000) (1.640,0.0000) (1.660,0.0000) (1.680,0.0000) (1.700,0.0000) (1.720,-0.0000) (1.740,0.0000) (1.760,0.0000) (1.780,-0.0000) (1.800,0.0000) (1.820,0.0000) (1.840,0.0000) (1.860,0.0000) (1.880,0.0000) (1.900,-0.0000) (1.920,-0.0000) (1.940,0.0000) (1.960,0.0000) (1.980,0.0000) (2.000,0.0000) (2.020,-0.0000) (2.040,-0.0000) (2.060,-0.0000) (2.080,0.0000) (2.100,0.0000) (2.120,-0.0000) (2.140,0.0000) (2.160,0.0000) (2.180,-0.0000) (2.200,0.0000) (2.220,0.0000) (2.240,-0.0000) (2.260,0.0000) (2.280,0.0000) (2.300,0.0000) (2.320,0.0000) (2.340,0.0000) (2.360,-0.0000) (2.380,-0.0000) (2.400,0.0000) (2.420,0.0000) (2.440,-0.0000) (2.460,0.0000) (2.480,0.0000) (2.500,-0.0000) (2.520,-0.0000) (2.540,-0.0000) (2.560,-0.0000) (2.580,0.0000) (2.600,0.0000) (2.620,0.0000) (2.640,0.0000) (2.660,0.0000) (2.680,0.0000) (2.700,-0.0000) (2.720,0.0000) (2.740,-0.0000) (2.760,-0.0000) (2.780,0.0000) (2.800,-0.0000) (2.820,0.0000) (2.840,0.0000) (2.860,0.0000) (2.880,-0.0000) (2.900,-0.0000) (2.920,-0.0000) (2.940,-0.0000) (2.960,0.0000) (2.980,0.0000) (3.000,-0.0000) (3.020,0.0000) (3.040,0.0000) (3.060,0.0000) (3.080,-0.0000) (3.100,-0.0000) (3.120,0.0000) (3.140,-0.0000) (3.160,0.0000) (3.180,0.0000) (3.200,-0.0000) (3.220,-0.0000) (3.240,-0.0000) (3.260,-0.0000) (3.280,-0.0000) (3.300,-0.0000) (3.320,-0.0000) (3.340,-0.0000) (3.360,-0.0000) (3.380,-0.0000) (3.400,-0.0000) (3.420,0.0000) (3.440,-0.0000) (3.460,-0.0000) (3.480,0.0000) (3.500,-0.0000) (3.520,0.0000) (3.540,-0.0000) (3.560,0.0000) (3.580,0.0000) (3.600,-0.0000) (3.620,-0.0000) (3.640,0.0000) (3.660,-0.0000) (3.680,-0.0000) (3.700,0.0000) (3.720,0.0000) (3.740,0.0000) (3.760,0.0000) (3.780,0.0000) (3.800,-0.0000) (3.820,-0.0000) (3.840,-0.0000) (3.860,0.0000) (3.880,-0.0000) (3.900,-0.0000) (3.920,-0.0000) (3.940,0.0000) (3.960,0.0000) (3.980,-0.0000) (4.000,-0.0000) (4.020,-0.0000) (4.040,0.0000) (4.060,0.0000) (4.080,0.0000) (4.100,-0.0000) (4.120,-0.0000) (4.140,-0.0000) (4.160,-0.0000) (4.180,0.0000) (4.200,-0.0000) (4.220,0.0000) (4.240,-0.0000) (4.260,0.0000) (4.280,-0.0000) (4.300,-0.0000) (4.320,-0.0000) (4.340,-0.0000) (4.360,-0.0000) (4.380,-0.0000) (4.400,-0.0000) (4.420,0.0000) (4.440,-0.0000) (4.460,-0.0000) (4.480,-0.0000) (4.500,-0.0000)}; \addlegendentry{Test W}
\addplot[gray, densely dotted, forget plot] coordinates {(0.280,0) (0.280,5.5)};
\node[font=\scriptsize, anchor=north, fill=white, inner sep=1pt] at (axis cs:0.280,4.6) {M};
\addplot[gray, densely dotted, forget plot] coordinates {(1.000,0) (1.000,5.5)};
\node[font=\scriptsize, anchor=north, fill=white, inner sep=1pt] at (axis cs:1.000,4.6) {H};
\addplot[gray, densely dotted, forget plot] coordinates {(1.787,0) (1.787,5.5)};
\node[font=\scriptsize, anchor=north, fill=white, inner sep=1pt] at (axis cs:1.787,4.6) {H$^*$};
\end{groupplot}
\end{tikzpicture}
\caption{The Running Example as a Function of Ambiguity Aversion}
\label{fig:calibration}
\begin{minipage}{\textwidth}
\vspace{0.2cm}
\footnotesize \textit{Notes:} Running example (Example~\ref{ex:running}) with $\psi_\alpha(q) = (1 - e^{-\alpha q})/\alpha$. Panel (a): treatment threshold $\underline\mu(\alpha)$ and the post-test probabilities after a positive result of tests W and A; a positive result moves a patient if and only if it lies at or above her threshold. Panel (b): value of testing for tests A, B, and W, in percentage points of the probability of recovery. The vertical lines mark patients M ($\alpha = 0.28$), H ($\alpha = 1$), and H$^*$ ($\alpha = 1.79$, the median premium of \citet{CKM_2018} on their bet). On that bet, the ambiguity premia at the three values are $1.1$, $4.0$, and $7.0$ percent of the expected probability of winning.
\end{minipage}
\end{figure}
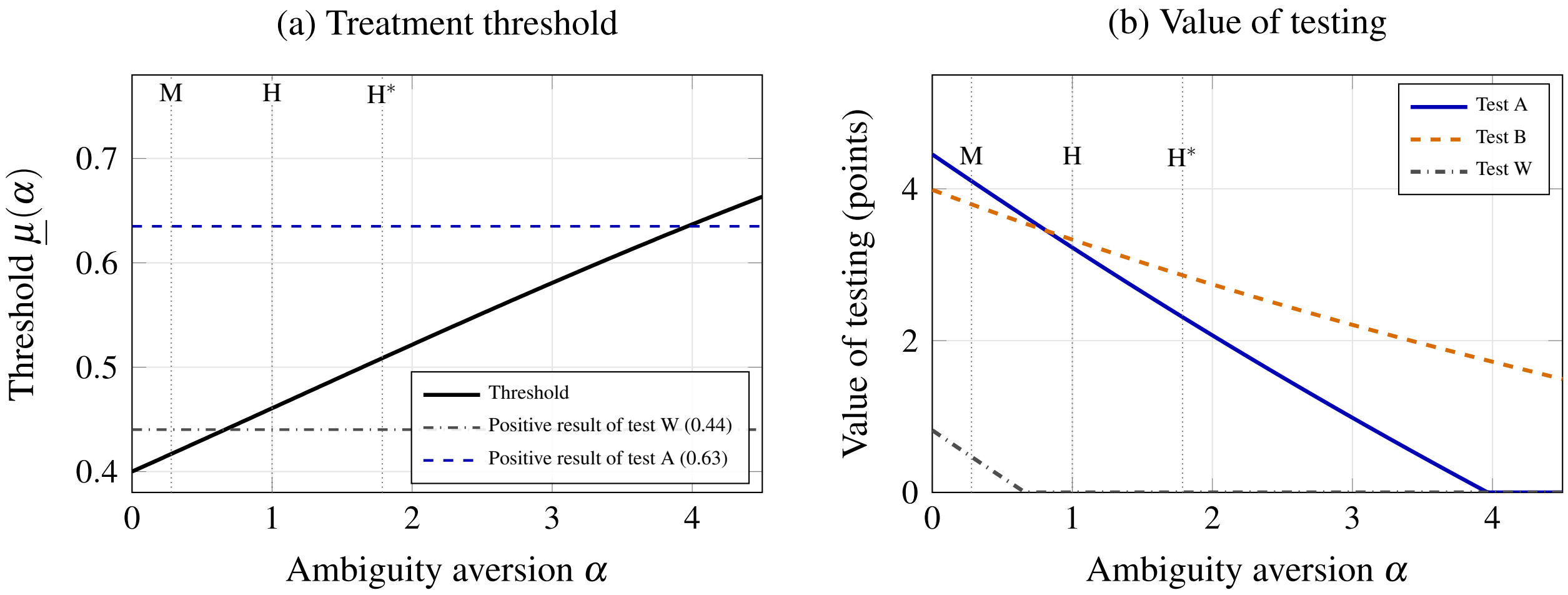

The running example uses $\alpha = 0.28$ and $\alpha = 1$. Section~\ref{sec:threshold} explains that, measured on the bet of \citet{CKM_2018}, which wins with probability $0.7$ or $0.3$, the median ambiguity premium of 7 percent corresponds to $\alpha = 1.79$. Table~\ref{tab:median_calibration} adds a patient H$^*$ with this value, and Figure~\ref{fig:calibration} varies $\alpha$ continuously.

The direction of every result is unchanged, and the magnitudes grow with $\alpha$. The threshold rises from $0.40$ for patient N to $0.51$ for patient H$^*$, and the optimal cutoff on the strong score rises from $1.11$ to $1.37$, so that the treatment rate at the patient's own cutoff falls from $0.31$ to $0.25$. A positive result of test W, which conveys a post-test probability of $0.44$, moves only patients with $\alpha$ below $0.66$, whereas a positive result of test A, which conveys $0.635$, moves every patient with $\alpha$ below $3.97$; this is the interval of \citet{FH_2026a} read across patients. Patients whose threshold exceeds $\hat\mu = 0.45$, that is, those with $\alpha$ above $0.82$, prefer the more specific test B (Proposition~\ref{prop:test_ranking}); for patient H$^*$, test B is worth $2.86$ points and test A $2.31$. At patient N's optimal cutoff on the strong score, patient H$^*$ obtains 94 percent of her maximal value. With the weak score, a positive result at patient N's optimal cutoff on that score conveys $0.505$, just below her threshold of $0.509$, so she obtains nothing; because the margin is small, the best common cutoff moves to serve her once her share of the population reaches about 8 percent. The case of Proposition~\ref{prop:uniform_cutoff}(ii) therefore remains a boundary case at the experimental median, while a lenient common cutoff such as that of test W leaves every patient above $\alpha = 0.66$ with no value from testing.

\begin{table}[htbp]
\centering
\caption{The Running Example at the Experimental Median}
\label{tab:median_calibration}
\footnotesize
\setlength{\tabcolsep}{4pt}
\begin{tabular}{lcccccccc}
\toprule
& & \multicolumn{2}{c}{Premium on the bet} & & \multicolumn{3}{c}{Value of test} & Optimal \\
\cmidrule(lr){3-4}\cmidrule(lr){6-8}
Patient & $\alpha$ & 0/1 & 0.3/0.7 & Threshold & A & B & W & cutoff \\
\midrule
N & 0 & 0 & 0 & 0.400 & 4.45 & 3.99 & 0.82 & 1.11 \\
M & 0.28 & 7.0\% & 1.1\% & 0.417 & 4.10 & 3.80 & 0.47 & 1.15 \\
H & 1 & 24.0\% & 4.0\% & 0.461 & 3.23 & 3.33 & 0 & 1.26 \\
H$^*$ & 1.79 & 39.8\% & 7.0\% & 0.509 & 2.31 & 2.86 & 0 & 1.37 \\
\bottomrule
\end{tabular}
\begin{minipage}{\textwidth}
\vspace{0.2cm}
\footnotesize \textit{Notes:} Premia are percentages of the expected probability of cure for an even chance between the two cure probabilities shown. The values of tests A, B, and W are in percentage points of the probability of recovery; the optimal cutoff is on the strong score (Proposition~\ref{prop:cutoff}). Patient H$^*$ has the median ambiguity premium of \citet{CKM_2018} on their bet, which wins with probability 0.7 or 0.3.
\end{minipage}
\end{table}

\bibliographystyle{plainnat}
\bibliography{literature}

\begin{thebibliography}{40}
\providecommand{\natexlab}[1]{#1}
\providecommand{\url}[1]{\texttt{#1}}
\expandafter\ifx\csname urlstyle\endcsname\relax
  \providecommand{\doi}[1]{doi: #1}\else
  \providecommand{\doi}{doi: \begingroup \urlstyle{rm}\Url}\fi

\bibitem[Abdellaoui et~al.(2015)Abdellaoui, Klibanoff, and Placido]{AKP_2015}
Mohammed Abdellaoui, Peter Klibanoff, and L{\ae}titia Placido.
\newblock Experiments on compound risk in relation to simple risk and to
  ambiguity.
\newblock \emph{Management Science}, 61\penalty0 (6):\penalty0 1306--1322,
  2015.
\newblock \doi{10.1287/mnsc.2014.1953}.

\bibitem[Attema et~al.(2018)Attema, Bleichrodt, and L'Haridon]{ABL_2018}
Arthur~E. Attema, Han Bleichrodt, and Olivier L'Haridon.
\newblock Ambiguity preferences for health.
\newblock \emph{Health Economics}, 27\penalty0 (11):\penalty0 1699--1716, 2018.
\newblock \doi{10.1002/hec.3795}.

\bibitem[Berger et~al.(2013)Berger, Bleichrodt, and Eeckhoudt]{BBE_2013}
Lo{\"\i}c Berger, Han Bleichrodt, and Louis Eeckhoudt.
\newblock Treatment decisions under ambiguity.
\newblock \emph{Journal of Health Economics}, 32\penalty0 (3):\penalty0
  559--569, 2013.
\newblock \doi{10.1016/j.jhealeco.2013.02.001}.

\bibitem[Blackwell(1951)]{B_1951}
David Blackwell.
\newblock Comparison of experiments.
\newblock In Jerzy Neyman, editor, \emph{Proceedings of the Second {Berkeley}
  Symposium on Mathematical Statistics and Probability}, pages 93--102,
  Berkeley, CA, 1951. University of California Press.

\bibitem[Blackwell(1953)]{B_1953}
David Blackwell.
\newblock Equivalent {Comparisons} of {Experiments}.
\newblock \emph{Annals of Mathematical Statistics}, 24\penalty0 (2):\penalty0
  265--272, 1953.
\newblock \doi{10.1214/aoms/1177729032}.

\bibitem[Cao et~al.(2005)Cao, Wang, and Zhang]{CWZ_2005}
H.~Henry Cao, Tan Wang, and Harold~H. Zhang.
\newblock Model {Uncertainty}, {Limited} {Market} {Participation}, and {Asset}
  {Prices}.
\newblock \emph{Review of Financial Studies}, 18\penalty0 (4):\penalty0
  1219--1251, 2005.
\newblock \doi{10.1093/rfs/hhi034}.

\bibitem[Courbage and Peter(2021)]{CP_2021}
Christophe Courbage and Richard Peter.
\newblock On the effect of uncertainty on personal vaccination decisions.
\newblock \emph{Health Economics}, 30\penalty0 (11):\penalty0 2937--2942, 2021.
\newblock \doi{10.1002/hec.4405}.

\bibitem[Cubitt et~al.(2018)Cubitt, van~de Kuilen, and Mukerji]{CKM_2018}
Robin Cubitt, Gijs van~de Kuilen, and Sujoy Mukerji.
\newblock The strength of sensitivity to ambiguity.
\newblock \emph{Theory and Decision}, 85\penalty0 (3):\penalty0 275--302, 2018.
\newblock \doi{10.1007/s11238-018-9657-9}.

\bibitem[de~Oliveira(2018)]{dO_2018}
Henrique de~Oliveira.
\newblock Blackwell's informativeness theorem using diagrams.
\newblock \emph{Games and Economic Behavior}, 109:\penalty0 126--131, 2018.
\newblock \doi{10.1016/j.geb.2017.12.008}.

\bibitem[Denti and Pomatto(2022)]{DP_2022}
Tommaso Denti and Luciano Pomatto.
\newblock Model and {Predictive} {Uncertainty}: {A} {Foundation} for {Smooth}
  {Ambiguity} {Preferences}.
\newblock \emph{Econometrica}, 90\penalty0 (2):\penalty0 551--584, 2022.
\newblock \doi{10.3982/ECTA18009}.

\bibitem[Djulbegovic et~al.(2019)Djulbegovic, Hozo, Mayrhofer, van~den Ende,
  and Guyatt]{DHMEG_2019}
Benjamin Djulbegovic, Iztok Hozo, Thomas Mayrhofer, Jef van~den Ende, and
  Gordon Guyatt.
\newblock The threshold model revisited.
\newblock \emph{Journal of Evaluation in Clinical Practice}, 25:\penalty0
  186--195, 2019.
\newblock \doi{10.1111/jep.13091}.

\bibitem[Easley and O'Hara(2009)]{EO_2009}
David Easley and Maureen O'Hara.
\newblock Ambiguity and {Nonparticipation}: {The} {Role} of {Regulation}.
\newblock \emph{Review of Financial Studies}, 22\penalty0 (5):\penalty0
  1817--1843, 2009.
\newblock \doi{10.1093/rfs/hhn100}.

\bibitem[Felder and Sevim(2024)]{FS_2024}
Stefan Felder and Dilek Sevim.
\newblock Value and demand for genetic information and ambiguity aversion
  revisited.
\newblock \emph{Risk Management and Insurance Review}, 27\penalty0
  (2):\penalty0 161--181, 2024.
\newblock \doi{10.1111/rmir.12277}.

\bibitem[Fujii and Hashidate(2026{\natexlab{a}})]{FH_2026a}
Yoichiro Fujii and Yosuke Hashidate.
\newblock The value of information under risk and ambiguity.
\newblock Working paper, 2026{\natexlab{a}}.

\bibitem[Fujii and Hashidate(2026{\natexlab{b}})]{FH_2026b}
Yoichiro Fujii and Yosuke Hashidate.
\newblock Non-consequentialist belief updating and information
  order-dependence.
\newblock Working paper, 2026{\natexlab{b}}.

\bibitem[Fujii and Osaki(2019)]{FO_2019}
Yoichiro Fujii and Yusuke Osaki.
\newblock The willingness to pay for health improvement under comorbidity
  ambiguity.
\newblock \emph{Journal of Health Economics}, 66:\penalty0 91--100, 2019.
\newblock \doi{10.1016/j.jhealeco.2019.04.002}.

\bibitem[Fukuma et~al.(2020)Fukuma, Iizuka, Ikenoue, and Tsugawa]{FIIT_2020}
Shingo Fukuma, Toshiaki Iizuka, Tatsuyoshi Ikenoue, and Yusuke Tsugawa.
\newblock Association of the national health guidance intervention for obesity
  and cardiovascular risks with health outcomes among {Japanese} men.
\newblock \emph{JAMA Internal Medicine}, 180\penalty0 (12):\penalty0
  1630--1637, 2020.
\newblock \doi{10.1001/jamainternmed.2020.4334}.

\bibitem[Gilboa and Marinacci(2016)]{GM_2016}
Itzhak Gilboa and Massimo Marinacci.
\newblock Ambiguity and the bayesian paradigm.
\newblock In \emph{Readings in Formal Epistemology}, pages 385--439. Springer,
  2016.
\newblock \doi{10.1007/978-3-319-20451-2_21}.

\bibitem[Halevy(2007)]{H_2007}
Yoram Halevy.
\newblock Ellsberg revisited: An experimental study.
\newblock \emph{Econometrica}, 75\penalty0 (2):\penalty0 503--536, 2007.
\newblock \doi{10.1111/j.1468-0262.2006.00755.x}.

\bibitem[Han et~al.(2009)Han, Reeve, Moser, and Klein]{HRMK_2009}
Paul K.~J. Han, Bryce~B. Reeve, Richard~P. Moser, and William M.~P. Klein.
\newblock Aversion to ambiguity regarding medical tests and treatments:
  Measurement, prevalence, and relationship to sociodemographic factors.
\newblock \emph{Journal of Health Communication}, 14\penalty0 (6):\penalty0
  556--572, 2009.
\newblock \doi{10.1080/10810730903089630}.

\bibitem[Hanany and Klibanoff(2009)]{HK_2009}
Eran Hanany and Peter Klibanoff.
\newblock Updating ambiguity averse preferences.
\newblock \emph{{B.E.} Journal of Theoretical Economics}, 9\penalty0
  (1):\penalty0 Article 37, 2009.
\newblock \doi{10.2202/1935-1704.1547}.

\bibitem[Hilton(1981)]{H_1981}
Ronald~W. Hilton.
\newblock The determinants of information value: Synthesizing some general
  results.
\newblock \emph{Management Science}, 27\penalty0 (1):\penalty0 57--64, 1981.
\newblock \doi{10.1287/mnsc.27.1.57}.

\bibitem[Hoy et~al.(2014)Hoy, Peter, and Richter]{HPR_2014}
Michael Hoy, Richard Peter, and Andreas Richter.
\newblock Take-up for genetic tests and ambiguity.
\newblock \emph{Journal of Risk and Uncertainty}, 48\penalty0 (2):\penalty0
  111--133, 2014.
\newblock \doi{10.1007/s11166-014-9186-z}.

\bibitem[Iizuka et~al.(2021)Iizuka, Nishiyama, Chen, and Eggleston]{INCE_2021}
Toshiaki Iizuka, Katsuhiko Nishiyama, Brian Chen, and Karen Eggleston.
\newblock False alarm? {Estimating} the marginal value of health signals.
\newblock \emph{Journal of Public Economics}, 195:\penalty0 104368, 2021.
\newblock \doi{10.1016/j.jpubeco.2021.104368}.

\bibitem[Klibanoff et~al.(2005)Klibanoff, Marinacci, and Mukerji]{KMM_2005}
Peter Klibanoff, Massimo Marinacci, and Sujoy Mukerji.
\newblock A {Smooth} {Model} of {Decision} {Making} under {Ambiguity}.
\newblock \emph{Econometrica}, 73\penalty0 (6):\penalty0 1849--1892, 2005.
\newblock \doi{10.1111/j.1468-0262.2005.00640.x}.

\bibitem[Li and Zhou(2016)]{LZ_2016}
Jian Li and Junjie Zhou.
\newblock Blackwell's {Informativeness} {Ranking} with {Uncertainty}-{Averse}
  {Preferences}.
\newblock \emph{Games and Economic Behavior}, 96:\penalty0 18--29, 2016.
\newblock \doi{10.1016/j.geb.2016.01.009}.

\bibitem[Li and Zhou(2020)]{LZ_2020}
Jian Li and Junjie Zhou.
\newblock Information {Order} in {Monotone} {Decision} {Problems} under
  {Uncertainty}.
\newblock \emph{Journal of Economic Theory}, 187:\penalty0 105012, 2020.
\newblock \doi{10.1016/j.jet.2020.105012}.

\bibitem[Manski(2013)]{M_2013}
Charles~F. Manski.
\newblock Diagnostic testing and treatment under ambiguity: Using decision
  analysis to inform clinical practice.
\newblock \emph{Proceedings of the National Academy of Sciences}, 110\penalty0
  (6):\penalty0 2064--2069, 2013.
\newblock \doi{10.1073/pnas.1221405110}.

\bibitem[Manski(2018)]{M_2018}
Charles~F. Manski.
\newblock Reasonable patient care under uncertainty.
\newblock \emph{Health Economics}, 27\penalty0 (10):\penalty0 1397--1421, 2018.
\newblock \doi{10.1002/hec.3803}.

\bibitem[Metz(1978)]{M_1978}
Charles~E. Metz.
\newblock Basic principles of {ROC} analysis.
\newblock \emph{Seminars in Nuclear Medicine}, 8\penalty0 (4):\penalty0
  283--298, 1978.

\bibitem[Milgrom(1981)]{M_1981}
Paul~R. Milgrom.
\newblock Good news and bad news: Representation theorems and applications.
\newblock \emph{The Bell Journal of Economics}, 12\penalty0 (2):\penalty0
  380--391, 1981.

\bibitem[{Ministry of Health, Labour and Welfare}(2026)]{MHLW_2024}
{Ministry of Health, Labour and Welfare}.
\newblock Implementation status of specific health checkups and specific health
  guidance, fiscal year 2024 (in {Japanese}).
\newblock \url{https://www.mhlw.go.jp/content/12400000/001764336.pdf}, 2026.
\newblock Corrected version following the correction notice of October 29,
  2026. Accessed November 2, 2026.

\bibitem[Neilson(2010)]{N_2010}
William~S. Neilson.
\newblock A simplified axiomatic approach to ambiguity aversion.
\newblock \emph{Journal of Risk and Uncertainty}, 41:\penalty0 113--124, 2010.
\newblock \doi{10.1007/s11166-010-9099-4}.

\bibitem[Nocetti(2018)]{N_2018}
Diego~C. Nocetti.
\newblock Ambiguity and the value of information revisited.
\newblock \emph{The Geneva Risk and Insurance Review}, 43:\penalty0 25--38,
  2018.
\newblock \doi{10.1057/s10713-018-0025-z}.

\bibitem[Oster et~al.(2013)Oster, Shoulson, and Dorsey]{OSD_2013}
Emily Oster, Ira Shoulson, and E.~Ray Dorsey.
\newblock Optimal expectations and limited medical testing: Evidence from
  {Huntington} disease.
\newblock \emph{American Economic Review}, 103\penalty0 (2):\penalty0 804--830,
  2013.
\newblock \doi{10.1257/aer.103.2.804}.

\bibitem[Pauker and Kassirer(1975)]{PK_1975}
Stephen~G. Pauker and Jerome~P. Kassirer.
\newblock Therapeutic decision making: A cost-benefit analysis.
\newblock \emph{New England Journal of Medicine}, 293\penalty0 (5):\penalty0
  229--234, 1975.
\newblock \doi{10.1056/NEJM197507312930505}.

\bibitem[Pauker and Kassirer(1980)]{PK_1980}
Stephen~G. Pauker and Jerome~P. Kassirer.
\newblock The threshold approach to clinical decision making.
\newblock \emph{New England Journal of Medicine}, 302:\penalty0 1109--1117,
  1980.

\bibitem[Sevim and Felder(2022)]{SF_2022}
Dilek Sevim and Stefan Felder.
\newblock Decision thresholds for medical tests under ambiguity aversion.
\newblock \emph{Frontiers in Health Services}, 2:\penalty0 825315, 2022.
\newblock \doi{10.3389/frhs.2022.825315}.

\bibitem[Snow(2010)]{S_2010}
Arthur Snow.
\newblock Ambiguity and the {Value} of {Information}.
\newblock \emph{Journal of Risk and Uncertainty}, 40\penalty0 (2):\penalty0
  133--145, 2010.
\newblock \doi{10.1007/s11166-010-9088-7}.

\bibitem[Vickers and Elkin(2006)]{VE_2006}
Andrew~J. Vickers and Elena~B. Elkin.
\newblock Decision curve analysis: A novel method for evaluating prediction
  models.
\newblock \emph{Medical Decision Making}, 26\penalty0 (6):\penalty0 565--574,
  2006.
\newblock \doi{10.1177/0272989X06295361}.

\end{thebibliography}

\end{document}